\documentclass[%
 aip,
 cha,
 amsmath,amssymb,
 reprint,
 floatfix,
]{revtex4-2}

\usepackage{graphicx}
\usepackage{dcolumn}
\usepackage{bm}

\usepackage[utf8]{inputenc}
\usepackage[T1]{fontenc}
\usepackage{mathptmx}
\usepackage{etoolbox}
\usepackage{enumitem}
\usepackage{amssymb}
\usepackage{mathtools}
\usepackage{bm}
\usepackage{booktabs}
\usepackage{multirow}
\usepackage{xcolor}
\usepackage{array}
\usepackage{tabularx}
\usepackage{placeins}
\usepackage{tikz}
\usetikzlibrary{arrows.meta,decorations.pathreplacing,calc}
\definecolor{mpcol}{RGB}{31,78,121}
\definecolor{rpcol}{RGB}{176,64,22}
\definecolor{worse}{RGB}{0,0,0}
\let\origtextcolor\textcolor
\renewcommand{\textcolor}[2]{\origtextcolor{#1}{#2}\ifstrequal{#1}{worse}{\textsuperscript{$\dagger$}}{}}

\renewcommand{\selectlanguage}[1]{}

\newcommand{\ablMPDuffingDWReduced}{1.43}

\newcommand{\ablParamsDuffingDWBase}{2904}

\newcommand{\ablParamsDuffingDWNoSecond}{704}

\newcommand{\ablRPDuffingDWNoExp}{0.92}
\newcommand{\ablRPDuffingDWNoSecond}{1.48}

\newcommand{\ablRPRosslerReduced}{5.90}
\newcommand{\ablRPThomasNoSecond}{3.63}

\newcommand{\ablRPVdPNoSecond}{3.25}
\newcommand{\ablRPVdPReduced}{1.69}

\newcommand{\anAblationMPFactorMedian}{9.0}

\newcommand{\anErankLearnedMax}{12.4}
\newcommand{\anErankLearnedMedian}{5.1}
\newcommand{\anErankLearnedMin}{3.7}

\newcommand{\anExpArgMaxKS}{0.013}
\newcommand{\anExpArgMaxLorenz}{2.7}
\newcommand{\anExpArgMaxPlanarThomas}{0.0015}
\newcommand{\anExpArgMaxRossler}{0.22}

\newcommand{\anLimitMPNeitherMax}{96}
\newcommand{\anLimitMPNeitherMin}{59}
\newcommand{\anLimitRPCorrectMax}{99.9}
\newcommand{\anLimitRPCorrectMin}{95.6}
\newcommand{\anLyapLorenz}{0.904}
\newcommand{\anLyapRossler}{0.0716}
\newcommand{\anLyapThomas}{0.00613}

\newcommand{\anMixFunnClosureHigherMP}{5}
\newcommand{\anMixFunnClosureHigherRP}{5}
\newcommand{\anMixFunnOneStepLowerMP}{7}
\newcommand{\anMixFunnOneStepLowerRP}{6}
\newcommand{\anOneStepRatioHermiteMixFunnLorenz}{1.4}
\newcommand{\anOneStepRatioHermiteMixFunnPlanarMax}{23}
\newcommand{\anOneStepRatioHermiteMixFunnPlanarMin}{9.1}
\newcommand{\anOneStepRatioHermiteMixFunnRossler}{0.33}

\newcommand{\anRhoMPClosure}{0.31}

\newcommand{\anRhoRPClosure}{0.60}
\newcommand{\anRhoRPOneStepWithin}{0.96}
\newcommand{\anRhoRPOneStep}{0.80}
\newcommand{\anVdpEigDistMax}{0.016}

\newcommand{\anVdpEigModMax}{1.007}
\newcommand{\anVdpEigModMin}{0.996}
\newcommand{\anVdpSettledMPMax}{31}
\newcommand{\anVdpSettledMPMin}{8}
\newcommand{\anVdpSettledRPMin}{100}
\newcommand{\anVptKSMPMax}{55}
\newcommand{\anVptKSRPLearnedMin}{89}
\newcommand{\anVptMPMaxLyap}{0.64}
\newcommand{\anVptRPMaxLyap}{5.2}
\newcommand{\anVptThomasMPMax}{8.6}
\newcommand{\anVptThomasRPMax}{137}
\newcommand{\paramMLPKS}{288\,818}

\newcommand{\paramMLPRangeMax}{36\,246}
\newcommand{\paramMLPRangeMin}{18\,198}
\newcommand{\paramMLPRosslerRP}{2934}
\newcommand{\paramMixFunnAttractors}{4136}
\newcommand{\paramMixFunnKSSecond}{1\,043\,400}
\newcommand{\paramMixFunnKS}{20\,800}

\newcommand{\paramMixFunnPlanar}{2904}

\newcommand{\spPrincipalJacMPMax}{0.096}

\newcommand{\spPrincipalJacRPMin}{0.00054}

\newcommand{\spPrincipalKMPMin}{0.026}
\newcommand{\spPrincipalKRPMax}{0.13}

\newcommand{\testRPLorenzHermite}{0.341}

\newcommand{\testRPLorenzMixFunn}{0.219}

\newcommand{\testRPRosslerHermite}{0.00140}

\newcommand{\testRPRosslerMixFunn}{0.00201}

\newcommand{\testgapLearnedMax}{312}
\newcommand{\testgapLearnedMin}{2.42}

\newcommand{\testgapMedian}{9.01}

\newcommand{\testratioMPFixedLearnedGeoMean}{1.17}
\newcommand{\testratioMPFixedLearnedMax}{1.90}
\newcommand{\testratioMPFixedLearnedMin}{0.81}

\newcommand{\testratioMPMixFunnMLPGeoMean}{1.03}

\newcommand{\testratioRPFixedLearnedMax}{169}
\newcommand{\testratioRPFixedLearnedMin}{0.70}

\newcommand{\testratioRPHermiteMixFunnPlanarMax}{32}
\newcommand{\testratioRPHermiteMixFunnPlanarMin}{10}

\newcommand{\testratioRPMixFunnMLPGeoMean}{0.40}

\newcommand{\valUniformCells}{69}
\newcommand{\valUniformDiffN}{9}
\newcommand{\valUniformRatioMax}{7.78}
\newcommand{\valUniformRatioMin}{1.05}

\newcommand{\genRMSERPVdPNoHoleGaussian}{0.053}

\newcommand{\genRMSERPVdPNoHoleMixFunn}{0.0050}

\newcommand{\genRMSEMPVdPArcHermite}{1158}

\newcommand{\genSettledRPVdPArcTPS}{77}
\newcommand{\genRMSERPVdPArcGaussian}{35}
\newcommand{\genSettledRPVdPArcGaussian}{2}

\newcommand{\genRMSERPVdPArcMixFunn}{0.31}

\newcommand{\genHoleFactorMPMax}{2.17}
\newcommand{\genRadialWorseMP}{one}
\newcommand{\genRatioHoleMPMin}{0.90}
\newcommand{\genRatioHoleMPMax}{1.8}
\newcommand{\genHoleFactorRPMax}{2.98}
\newcommand{\genRadialWorseRP}{none}
\newcommand{\genRatioHoleRPMin}{3.87}
\newcommand{\genRatioHoleRPMax}{18}

\newcommand{\genSettledTransientMPMax}{3}
\newcommand{\genGrowthTransientMin}{3.96}
\newcommand{\genSkillTransientRPLearnedMax}{0.89}
\newcommand{\genDivergedTransientRPFixedMax}{80}
\newcommand{\genDivergedTransientRPLearnedMax}{2}

\makeatletter
\def\@email#1#2{%
 \endgroup
 \patchcmd{\titleblock@produce}
  {\frontmatter@RRAPformat}
  {\frontmatter@RRAPformat{\produce@RRAP{*#1\href{mailto:#2}{#2}}}\frontmatter@RRAPformat}
  {}{}
}%
\makeatother
\begin{document}

\preprint{Submitted to Chaos}

\title[Revisiting Machine Learning for Koopman Operator Methods]{Revisiting Machine Learning for Koopman Operator Methods}
\author{J. Böger}
\email{jpade@dtu.dk}
\author{O. Bohn Lassen}%
\affiliation{Department of Technology, Management and Economics, Technical University of Denmark, 2800 Kongens Lyngby, Denmark}%
\author{N. Zagli}%
\affiliation{School of Computing and Mathematical Sciences, University of Leicester, Leicester LE1 7LE, United Kingdom}%
\author{S. Driscoll}%
\affiliation{Department of Applied Mathematics and Theoretical Physics, University of Cambridge, Wilberforce Road, Cambridge CB3 0WA, United Kingdom}%
\author{F. C. Pereira}%
\affiliation{Department of Technology, Management and Economics, Technical University of Denmark, 2800 Kongens Lyngby, Denmark}%

\date{\today; submitted to \textit{Chaos} (if published, it will be found at \url{https://pubs.aip.org/aip/cha})}

\begin{abstract}
Koopman operator methods describe nonlinear dynamics through linear evolution in a space of observables, increasingly learned from data. 
Yet low prediction error alone does not establish a useful finite-dimensional Koopman representation. 
In particular, propagating observables with the Koopman matrix and reprojecting each predicted state back into observable space define different predictors: the latter iterates a nonlinear state-update map and does not use the full matrix. 
Accurate reprojected predictions can therefore arise without an approximately invariant observable space, while the spectrum of the learned matrix may not characterize the predictor actually used.
We formalize this distinction by deriving how the two protocols diverge and separating the roles of state-map regression and observable-space closure in the standard training objective. 
We compare fixed polynomial and radial-basis dictionaries with learned multilayer-perceptron and mixed-function dictionaries at matched dimensions, with a common validation-based selection on seven dynamical systems.
Under matrix-power prediction, the best learned dictionaries (trained with the one-step closure loss) and the best fixed ones perform similarly, with errors differing by less than a factor of two and no family consistently dominant. 
Under reprojection, rankings vary across systems: learned dictionaries lead in several cases, while a tensor-product polynomial dictionary (up to coordinate degree two) matches the best learned models for the Lorenz and Rössler systems. 
Where Koopman eigenvalues are known independently, no dictionary family reproduces them consistently better, emphasizing that prediction errors should be reported alongside the prediction protocol, closure residuals and spectral tests in a stated function space.
\end{abstract}

\maketitle

\begin{quotation}
Nonlinear dynamical systems, from damped oscillators to chaotic flows, cannot be decomposed into independent linear modes directly in state space. 
Koopman operator methods trade this nonlinearity for linear evolution of observables, functions of the state from which oscillation frequencies, decay rates, and coherent modes can be extracted by linear algebra. 
Machine learning is now widely used to discover finite sets of such observables from trajectory data, and the resulting models are usually judged by forecast accuracy. 
Here we show that two standard ways of forecasting with the same fitted model test different objects: advancing linearly in observable space evaluates the linear Koopman model, whereas recomputing the observables from the predicted state at every step turns the predictor into a nonlinear state-space emulator and discards the linear evolution of the learned observables. 
Across planar oscillators, three-dimensional chaotic attractors, and a spatially extended partial differential equation, generic neural networks and networks built from elementary functions improve substantially on tuned classical bases in this step-by-step nonlinear mode, yet offer little gain under linear propagation or in recovering known Koopman eigenvalues.
\end{quotation}

\section{Introduction}

Koopman operator theory represents a nonlinear dynamical system as a linear evolution on a space of observables\cite{mezicSpectralPropertiesDynamical2005,bruntonKoopmanInvariantSubspaces2016}.
Unlike a black-box neural predictor, which can forecast $x_{t+1}$ from $x_t$ through a linear output layer but reveals little about global dynamics, a finite-dimensional Koopman matrix $K$ lets linear algebra extract oscillation frequencies, decay rates, coherent modes, basin structure, and linear control laws, while advancing states by matrix powers $K^k$\cite{mezicSpectralPropertiesDynamical2005,mauroyGlobalStabilityAnalysis2016,luschDeepLearningUniversal2018}.
Because the true Koopman operator is infinite-dimensional, practical implementations restrict it to a finite dictionary of observables whose span should be approximately invariant under the dynamics\cite{williams2015data,takeishiLearningKoopmanInvariant2017,kordaConvergenceExtendedDynamic2018}. 
Once a dictionary is fixed, estimating $K$ reduces to linear least squares, so both the linear forecasts and the spectral diagnostics hinge primarily on the choice of observables\cite{williams2015data,bruntonKoopmanInvariantSubspaces2016}.

Classical approaches typically address this problem by prescribing a structured family of observables before the Koopman approximation is performed.
Polynomial, Fourier, radial-basis, kernel, and other analytically motivated dictionaries have all been used to construct finite-dimensional approximations of the Koopman operator \cite{williams2015data,williams2015kernelbased,bruntonKoopmanInvariantSubspaces2016,arbabiErgodicTheoryDynamic2017}.
These approaches have the important advantage that their functional structure is explicit, making the resulting representation relatively transparent and allowing prior mathematical knowledge about the system to be incorporated directly into the observable space.
At the same time, increasing the richness of a prescribed dictionary makes the finite-dimensional approximation increasingly expensive and numerically delicate, in particular for polynomial dictionaries, whose number of monomials grows combinatorially with the polynomial degree and the state dimension \cite{williams2015data}, while kernel formulations move this cost to the number of data points rather than removing it \cite{williams2015kernelbased}.

Existing convergence results provide a useful guarantee, but not a practical recipe. 
For a fixed dictionary, extended dynamic mode decomposition (EDMD), which uses least squares to learn how the dictionary features evolve from one time step to the next, converges as more data become available to the best approximation that the chosen dictionary allows. 
As the dictionary becomes richer, this approximation and its finite-horizon predictions can, under suitable conditions, converge to the true dynamics \cite{kordaConvergenceExtendedDynamic2018}. 
This is similar to universal approximation theorems for neural networks: they show that sufficiently rich sets of features can work in principle, but do not tell us how large the dictionary needs to be, how quickly accuracy improves as it grows, or which observables are most useful for a given dataset and prediction task. 
These are precisely the choices that must be made in practice.

Recent approaches, instead, use machine learning to learn the observable functions directly from data, thus replacing part of the dictionary-design problem by an optimization problem \cite{liExtendedDynamicMode2017}.
Neural networks are particularly attractive in this setting because they can represent highly nonlinear functions without requiring the functional form of the observables to be specified explicitly beforehand, and several works have demonstrated that neural networks can discover low-dimensional coordinates in which nonlinear dynamics become approximately linear \cite{takeishiLearningKoopmanInvariant2017,luschDeepLearningUniversal2018}.
However, a highly expressive neural architecture can learn very different sets of observables with essentially identical training error. 
The key question is whether these observables span an approximately Koopman-invariant subspace: one in which the evolved observables can still be expressed as combinations of the same set\cite{ottoLinearlyRecurrentAutoencoder2019,kaiserDatadrivenDiscoveryKoopman2021,panSparsitypromotingAlgorithmsDiscovery2021}. 
Without this property, the learned linear model must approximate parts of the evolution that fall outside its representation, potentially compromising its predictions and the physical interpretation of its modes.

\begin{figure*}[t]
\centering
\begin{tikzpicture}[
  font=\footnotesize,
  >={Stealth[length=1.6mm,width=1.2mm]},
  band/.style={fill=black!5, draw=none, rounded corners=2pt},
  pt/.style={circle, inner sep=0pt, minimum size=3.4pt},
  mpS/.style={pt, fill=mpcol},
  mpR/.style={pt, draw=mpcol, fill=white, line width=0.6pt},
  rpS/.style={pt, fill=rpcol},
  rpR/.style={pt, draw=rpcol, fill=white, line width=0.6pt},
  mpA/.style={->, mpcol, line width=0.7pt},
  rpA/.style={->, rpcol, line width=0.7pt},
  ro/.style={->, mpcol!70, densely dotted, line width=0.6pt},
  lab/.style={font=\scriptsize, inner sep=1.5pt},
  title/.style={font=\footnotesize\bfseries, anchor=south west, inner sep=0pt},
  txt/.style={anchor=north, inner sep=0pt, align=center, font=\footnotesize, execute at begin node=\setlength{\baselineskip}{12pt}},
]
\def\yS{0}\def\yL{1.55}\def\W{5.3}

\begin{scope}
  \fill[band] (0,\yL-0.38) rectangle (\W,\yL+0.38);
  \fill[band] (0,\yS-0.38) rectangle (\W,\yS+0.38);
  \node[anchor=east, text=black!60, lab] at (-0.05,\yL) {$\mathbb{R}^{N}$};
  \node[anchor=east, text=black!60, lab] at (-0.05,\yS) {$\mathbb{R}^{n}$};
  \node[title] at (0,\yL+0.55) {(a) Matrix power};

  \node[mpS] (x0) at (0.35,\yS) {};
  \node[mpS] (z0) at (0.75,\yL) {};
  \node[mpS] (z1) at (1.75,\yL) {};
  \node[mpS] (z2) at (2.75,\yL) {};
  \node (zd) at (3.75,\yL) {$\cdots$};
  \node[mpS] (zL) at (4.8,\yL) {};
  \node[mpR] (x1) at (1.75,\yS) {};
  \node[mpR] (x2) at (2.75,\yS) {};
  \node (xd) at (3.75,\yS) {$\cdots$};
  \node[mpR] (xL) at (4.8,\yS) {};

  \draw[mpA] (x0) -- node[lab, left] {$\bar{\psi}$} (z0);
  \draw[mpA] (z0) -- node[lab, below] {$K$} (z1);
  \draw[mpA] (z1) -- node[lab, below] {$K$} (z2);
  \draw[mpA] (z2) -- (zd);
  \draw[mpA] (zd) -- node[lab, below] {$K$} (zL);
  \draw[ro] (z1) -- node[lab, right] {$B$} (x1);
  \draw[ro] (z2) -- (x2);
  \draw[ro] (zL) -- (xL);

  \node[lab, above] at (z0.north) {$\bar{\psi}(x_0)$};
  \node[lab, above] at (z1.north) {$K\bar{\psi}(x_0)$};
  \node[lab, above] at (zL.north) {$K^{L}\bar{\psi}(x_0)$};
  \node[lab, below] at (x0.south) {$x_0$};
  \node[lab, below] at (x1.south) {$\hat{x}_1$};
  \node[lab, below] at (x2.south) {$\hat{x}_2$};
  \node[lab, below] at (xL.south) {$\hat{x}_L$};

  \node[txt] at (\W/2,\yS-0.62) {%
    $\hat{x}_k=BK^{k}\bar{\psi}(x_0)$\\
    $\min_K\|\bar{\Psi}_Y-K\bar{\Psi}_X\|_F^2$};
\end{scope}

\begin{scope}[xshift=6.25cm]
  \fill[band] (0,\yL-0.38) rectangle (\W,\yL+0.38);
  \fill[band] (0,\yS-0.38) rectangle (\W,\yS+0.38);
  \node[title] at (0,\yL+0.55) {(b) Coordinate reprojection};

  \node[rpS] (s0) at (0.3,\yS) {};
  \node[rpS] (l0) at (0.65,\yL) {};
  \node[rpR] (k0) at (1.45,\yL) {};
  \node[rpS] (s1) at (1.45,\yS) {};
  \node[rpS] (l1) at (1.8,\yL) {};
  \node[rpR] (k1) at (2.6,\yL) {};
  \node[rpS] (s2) at (2.6,\yS) {};
  \node (sd) at (3.25,\yS) {$\cdots$};
  \node (ld) at (3.25,\yL) {$\cdots$};
  \node[rpS] (sm) at (3.8,\yS) {};
  \node[rpS] (lm) at (4.15,\yL) {};
  \node[rpR] (km) at (4.95,\yL) {};
  \node[rpS] (sL) at (4.95,\yS) {};

  \draw[rpA] (s0) -- node[lab, left] {$\bar{\psi}$} (l0);
  \draw[rpA] (l0) -- node[lab, below] {$K$} (k0);
  \draw[rpA] (k0) -- node[lab, left] {$B$} (s1);
  \draw[rpA] (s1) -- (l1);
  \draw[rpA] (l1) -- (k1);
  \draw[rpA] (k1) -- (s2);
  \draw[rpA] (sm) -- (lm);
  \draw[rpA] (lm) -- (km);
  \draw[rpA] (km) -- (sL);

  \node[lab, below] at (s0.south) {$x_0$};
  \node[lab, below] at (s1.south) {$\hat{x}_1$};
  \node[lab, below] at (s2.south) {$\hat{x}_2$};
  \node[lab, below] at (sm.south) {$\hat{x}_{L-1}$};
  \node[lab, below] at (sL.south) {$\hat{x}_L$};
  \node[lab, above] at (l0.north) {$\bar{\psi}(x_0)$};
  \node[lab, above] at (l1.north) {$\bar{\psi}(\hat{x}_1)$};

  \node[txt] at (\W/2,\yS-0.62) {%
    $\hat{x}_{k+1}=BK\bar{\psi}(\hat{x}_k)$\\
    $\min_{C}\|Y-C\bar{\Psi}_X\|_F^2$};
\end{scope}

\begin{scope}[xshift=12.55cm]
  \def\m{2.3}\def\r{0.62}\def\c{0.62}
  \node[title] at (0,\yL+0.55) {(c) Rows of $K$};
  \coordinate (o) at (0,\yS-0.38);
  \fill[rpcol!16] ($(o)+(0,\m-\r)$) rectangle ($(o)+(\m,\m)$);
  \fill[mpcol!10] (o) rectangle ($(o)+(\m,\m-\r)$);
  \draw[black!70, line width=0.5pt] (o) rectangle ($(o)+(\m,\m)$);
  \draw[black!45, line width=0.4pt] ($(o)+(0,\m-\r)$) -- ($(o)+(\m,\m-\r)$);
  \draw[black!45, line width=0.4pt] ($(o)+(\c,0)$) -- ($(o)+(\c,\m)$);
  \node at ($(o)+(\c/2,\m-\r/2)$) {$K_{xx}$};
  \node at ($(o)+({(\m+\c)/2},\m-\r/2)$) {$K_{x\psi}$};
  \node at ($(o)+(\c/2,{(\m-\r)/2})$) {$K_{\psi x}$};
  \node at ($(o)+({(\m+\c)/2},{(\m-\r)/2})$) {$K_{\psi\psi}$};
  \draw[decorate, decoration={brace, amplitude=3pt}, black!70]
    ($(o)+(\m+0.08,\m)$) -- node[right=3pt, lab, align=left] {$BK$\\(a), (b)} ($(o)+(\m+0.08,\m-\r)$);
  \draw[decorate, decoration={brace, amplitude=3pt}, black!70]
    ($(o)+(\m+0.08,\m-\r-0.02)$) -- node[right=3pt, lab, align=left] {$K_{\psi\bullet}$\\(a) only} ($(o)+(\m+0.08,0)$);

  \node[txt] at (\m/2,\yS-0.62) {%
    $\mathcal{L}_{\mathrm{cl}}=\underbrace{\mathcal{L}_x}_{BK}+\underbrace{\mathcal{L}_\psi}_{K_{\psi\bullet}}$};
\end{scope}
\end{tikzpicture}
\caption{Two prediction protocols for a state-inclusive dictionary $\bar{\psi}=\begin{bmatrix}x^{\mathsf T}&\psi^{\mathsf T}\end{bmatrix}^{\mathsf T}$ and its Koopman matrix $K$ (upper band: lifted space; lower band: state space).
(a) Matrix power lifts once and propagates linearly; the state is read out but never fed back (dotted), so the prediction is governed by the spectrum of $K$ and fits the closure of all observables.
(b) Coordinate reprojection extracts and re-lifts the state at every step, discarding the propagated observables (open circles); it iterates the nonlinear surrogate $\hat{F}=BK\bar{\psi}$ of the flow map, fitted by a one-step regression.
(c) The closure loss splits by rows of $K$ into this regression and the closure of the nonlinear observables, which only (a) uses (Sec.~\ref{sec:koopman_prediction}).}
\label{fig:protocols}
\end{figure*}
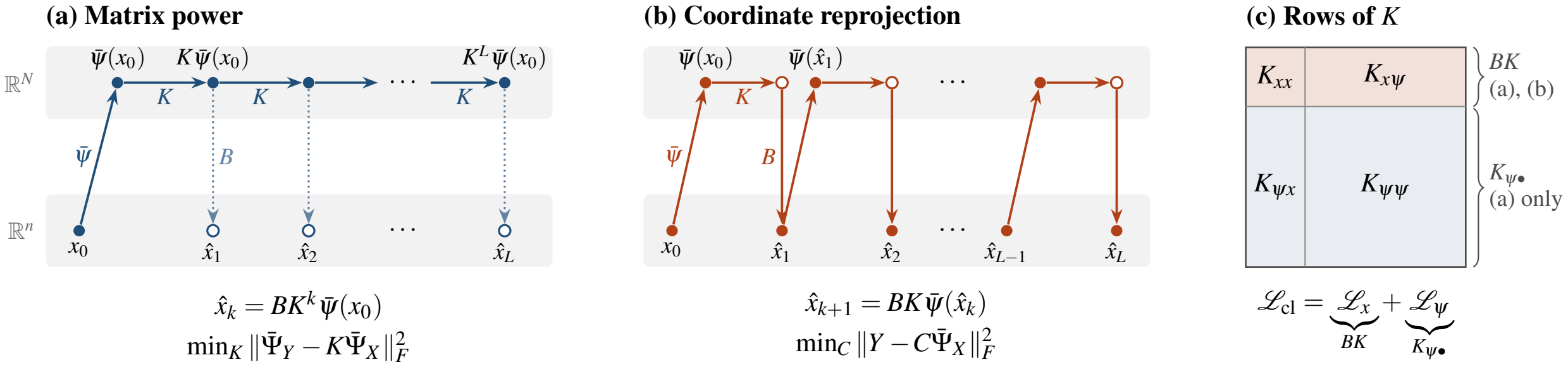

Accurate predictions, however, leave open what has actually been learned.
Once a dictionary and its Koopman matrix $K$ have been learned, two prediction rules are in common use (Fig.~\ref{fig:protocols}).

In matrix-power prediction, the initial state is lifted to the dictionary space once, and propagated forward in time by powers of $K$.
Equivalently, the forecast can be rewritten as a finite sum of components evolving with powers of the eigenvalues of $K$, which approximate Koopman eigenvalues only under additional conditions \cite{kordaConvergenceExtendedDynamic2018}.
The accuracy of these predictions depends, in part, on how close the span of the dictionary is to an invariant subspace \cite{williams2015data,teraoExtendedDynamicMode2021}.

In reprojection, the predicted physical state is lifted again after each step: the dictionary features are recomputed from that state before making the next prediction. 
This keeps the lifted state consistent with an actual physical state, whereas repeated applications of $K$ can produce feature combinations that do not correspond to any state \cite{vangoorReprojectionMethodsKoopmanBased2023}.
In coordinate reprojection, only the rows of $K$ that predict the physical state are used; its predictions for the nonlinear observables are discarded and recomputed from the new state.
Consequently, good predictive accuracy under reprojection does not establish that the dictionary spans a Koopman-invariant subspace, in which the evolution of the chosen observables can be represented using those same observables. 
The distinction has been noted before: alternating between state and observable space improves the predictions of EDMD with dictionary learning, whose original implementation re-lifted at every step although the method was described with matrix powers \cite{ricardoconstante-amores2024enhancing}, and the reprojected model has been identified as a neural-network representation of the flow map, equivalent to a neural ordinary differential equation \cite{buzhardt2025relationship}.

Comparisons of learned and classical dictionaries that leave the protocol implicit, or that select a model under one protocol and interpret it through the spectrum of $K$, can thus credit the Koopman representation with what is in fact nonlinear regression.
We therefore ask what each protocol measures and, once this is accounted for, whether learned dictionaries improve on classical dictionaries of the same dimension tuned under the same validation-based selection protocol, including on the two benchmarks with which EDMD with dictionary learning was introduced \cite{liExtendedDynamicMode2017}.

Without these spectral and linear-evolution properties, coordinate reprojection offers no structural advantage over direct one-step nonlinear regression with a standard neural network: it discards the lifted linear dynamics of $K$ and uses only a nonlinear map with a linear output layer and a skip connection, so practitioners who evaluate only under reprojection risk inadvertently building a black-box emulator under a Koopman label.
The eigenvalues, eigenfunctions, and Koopman modes that motivate the framework\cite{mezicSpectralPropertiesDynamical2005,mauroyGlobalStabilityAnalysis2016,williams2015data} are properties of $K$ and of the matrix-power model, so they can be credited to a dictionary only when tested directly rather than inferred from reprojected forecasts.
They must also be certified in a stated function space, since accurate predictions do not imply accurate eigenfunctions\cite{teraoExtendedDynamicMode2021,colbrookResidualDynamicMode2023}: on a mixing attractor the Koopman operator on $L_2$ has no eigenvalue other than one, so decay rates inside the unit disc are meaningful only in spaces of smoother functions\cite{kordaConvergenceExtendedDynamic2018}.

A learned dictionary also depends on the function class used to build its observables. 
Standard networks build observables from generic nonlinearities such as ReLU or $\tanh$, which can approximate trigonometric, exponential, and multiplicative structure but may do so inefficiently \cite{sitzmannImplicitNeuralRepresentations2020,jagtapAdaptiveActivationFunctions2020}. 
If the learned observables fail to capture structure relevant to the dynamics, their span may not be invariant under the Koopman operator. 
To investigate whether a more structured function class helps, we consider MixFunn \cite{fariasMixFunnNeuralNetwork2025}. Originally developed for solving differential equations in a physics-informed neural networks (PINNs) setting\cite{raissi2019physicsinformed}, it combines mixed-function neurons built from parameterized trigonometric and exponential-type functions with second-order neurons that represent products of input variables. 
We use it as a middle ground between fixed dictionaries and generic networks, testing whether these built-in functions yield a more useful dictionary for Koopman prediction.

Finally, we examine the theoretical limits of finite-dimensional Koopman representations. 
Exact closure means that evolving any observable in the dictionary under the Koopman operator produces a function that lies exactly in the span of the same dictionary, with no component outside that space. 
This raises a further question: when the dictionary includes the state variables, what kinds of dynamics can satisfy this condition?

In this work, we separate the effects of dictionary design and prediction protocol by comparing classical dictionaries with generic neural and MixFunn-based dictionaries at matched dictionary sizes under a common validation-based selection protocol, and by analyzing the theoretical restrictions imposed by exact closure.
Our contributions are as follows:
\begin{enumerate}
\item Building on the reprojection framework\cite{vangoorReprojectionMethodsKoopmanBased2023} and recent analyses identifying reprojected EDMD with dictionary learning as a flow-map surrogate\cite{ricardoconstante-amores2024enhancing,buzhardt2025relationship}, we clarify why matrix-power prediction and coordinate reprojection can lead to different conclusions about a learned dictionary. 
We derive an exact multi-step divergence identity relating their difference to the closure residual of the learned observables, and show that in the decoupled closure loss the minimizing matrix of the nonlinear-observable term is discarded at prediction time. 
Together, these results explain why accurate reprojected predictions do not necessarily imply that the learned observables span an approximately invariant Koopman subspace (Sec.~\ref{sec:koopman_prediction}).
\item We give a short self-contained derivation of the restrictions that exact closure at a single sampling step imposes on finite-dimensional Koopman dictionaries that include the state variables, the discrete-time counterpart of results on continuous-time linear immersions \cite{liu2025properties}. 
Exact closure requires every state trajectory to be an exponential polynomial with a spectrum shared across initial conditions, excluding exact representations of chaotic dynamics and, under continuity assumptions, of multistable dynamics.
\item We compare five dictionary families, including MixFunn as a middle ground between fixed dictionaries and generic neural networks, across seven systems ranging from planar oscillators to the Kuramoto--Sivashinsky equation, to assess whether our findings hold across diverse dynamics. 
All families are evaluated at matched dictionary dimensions, with systematic validation-based hyperparameter tuning performed separately for each prediction protocol. 
For the planar systems, we additionally test generalization to initial conditions outside the training region and to state-space regions withheld from training.
\item We show that dictionary rankings depend on the prediction protocol: learned dictionaries offer an advantage mainly under coordinate reprojection, and this advantage vanishes for Lorenz-63 and Rössler, whose quadratic vector fields lie in the degree-two tensor-product Hermite dictionary and which are sampled at a small time step.
We complement prediction accuracy with baseline comparisons and with spectral tests against independently known Koopman eigenvalues.
\end{enumerate}


\section{Formalizing Learning-Based Koopman Dictionaries}
\label{sec:formalization}

\subsection{Koopman Operator and Extended Dynamic Mode Decomposition}

Consider a discrete-time autonomous dynamical system
\begin{equation}
x_{k+1}=F(x_k),
\qquad
x_k\in\mathcal{X}\subseteq\mathbb{R}^{n}.
\end{equation}
The associated Koopman operator\cite{koopmanHamiltonianSystemsTransformation1931} $\mathcal{K}$ acts on scalar-valued observables
$\psi:\mathcal{X}\rightarrow\mathbb{C}$ as
\begin{equation}
(\mathcal{K}\psi)(x)=\psi(F(x)).
\end{equation}
Although $F$ may be nonlinear, $\mathcal{K}$ is linear in the observable,
$\mathcal{K}(a\psi_a+b\psi_b)=a\mathcal{K}\psi_a+b\mathcal{K}\psi_b$ for scalar coefficients
$a,b$ and observables $\psi_a,\psi_b$\cite{mezicSpectralPropertiesDynamical2005}.
This linearity provides a framework for analyzing nonlinear dynamics, but the Koopman operator acts on an infinite-dimensional space of observables.
In practice, a finite-dimensional approximation is obtained by projecting the operator's action onto the span of a dictionary of observables, making the resulting calculations tractable\cite{williams2015data}.

For a dictionary $\psi=[\psi_1,\ldots,\psi_d]^{\mathsf T}$ with $\mathcal{V}_{\psi}=\operatorname{span}\{\psi_1,\ldots,\psi_d\}$, finite-dimensional closure requires the evolved observables to remain in the same span. 
Equivalently, there must exist a matrix $K\in\mathbb{C}^{d\times d}$ such that
\begin{equation}
\label{eq:finite-koopman-def}
\psi(F(x))=K\psi(x)
\end{equation}
throughout the domain of interest. 
Finite collections of Koopman eigenfunctions span invariant subspaces because each eigenfunction evolves by scalar multiplication $\mathcal{K}\phi_i=\lambda_i\phi_i$\cite{mezicSpectralPropertiesDynamical2005}.
However, for general nonlinear systems, a finite-dimensional invariant subspace containing the state observables might not exist globally\cite{bruntonKoopmanInvariantSubspaces2016}. 
In practice, the goal is therefore to find a dictionary whose span is approximately invariant over the domain relevant to the task.

Given $M$ snapshot pairs $(x_m,y_m)$, with $y_m=F(x_m)$, define
\begin{equation*}
\begin{gathered}
X=[x_1,\ldots,x_M],\qquad
Y=[y_1,\ldots,y_M],\\
\Psi_X=[\psi(x_1),\ldots,\psi(x_M)],\qquad
\Psi_Y=[\psi(y_1),\ldots,\psi(y_M)].
\end{gathered}
\end{equation*}
The pairs may come from several trajectories; for a single trajectory,
$y_m=x_{m+1}$ \cite{mauroyLinearIdentificationNonlinear2016}.
For a prescribed dictionary, extended dynamic mode decomposition (EDMD) estimates the finite-dimensional operator by solving
\begin{equation}
K_\psi^\star = \underset{K}{\operatorname{arg\,min}}\, \left\|\Psi_Y-K\Psi_X\right\|_F^2.
\end{equation}
When $\Psi_X$ has full row rank, $K_\psi^\star=\Psi_Y\Psi_X^\dagger$. This reduces to dynamic mode decomposition (DMD) when the observables are the state coordinates \cite{tuDynamicModeDecompositionMonDec0100:00:00UTC2014}; EDMD extends the same procedure to nonlinear dictionaries\cite{williams2015data}.
Thus, for a fixed dictionary, the choice of observable space and the estimation of $K$ are separate problems. Convergence results establish consistency for a given space, but do not determine which dictionary is most effective at a finite data budget \cite{kordaConvergenceExtendedDynamic2018}.

\subsection{Learned Dictionaries and Functional Inductive Bias}

Neural-network-based approaches make the observable space itself
trainable \cite{liExtendedDynamicMode2017,takeishiLearningKoopmanInvariant2017,luschDeepLearningUniversal2018}.
Given a network $\psi_\theta:\mathcal{X}\rightarrow\mathbb{R}^{d}$,
the observables and their linear evolution are learned jointly:
\begin{equation}
(\theta^\star,K^\star)
=
\underset{\theta,K}{\operatorname{arg\,min}}\,
\left\|\Psi_Y(\theta)-K\Psi_X(\theta)\right\|_F^2,
\label{eq:nn_koopman_joint}
\end{equation}
where $\Psi_X(\theta)$ and $\Psi_Y(\theta)$ are the snapshot matrices
evaluated using $\psi_\theta$. For any fixed $\theta$, the optimal $K$
is obtained by linear least squares, so the network effectively minimizes
the closure loss
\begin{equation}
\mathcal{L}_{\mathrm{cl}}(\theta)
=
\min_K
\left\|\Psi_Y(\theta)-K\Psi_X(\theta)\right\|_F^2.
\label{eq:closure_loss}
\end{equation}
A normalized measure of the resulting closure error is
\begin{equation}
\varepsilon_{\mathrm{cl}}
=
\frac{
\left\|\Psi_Y(\theta)-K_\theta^\star\Psi_X(\theta)\right\|_F
}{
\left\|\Psi_Y(\theta)\right\|_F
},
\label{eq:closure_residual}
\end{equation}
where $K_\theta^\star$ minimizes the loss for the learned dictionary.
The residual vanishes when the observables close exactly under the
dynamics. On finite data, however, a small residual indicates good
closure on the sampled transitions, not necessarily global invariance.

Learning the dictionary removes the need to prescribe its functions
in advance, but introduces a non-convex optimization problem with
potentially many observables and parameters. Moreover, different
observable spaces can achieve similar training errors, and individual
observables are identifiable only up to an invertible linear
transformation ($\widetilde{\psi}=T\psi$, $\widetilde{K}=TKT^{-1}$). Neither a low closure loss nor accurate state
predictions alone therefore establish that the learned observables
form an invariant subspace or approximate Koopman eigenfunctions
\cite{takeishiLearningKoopmanInvariant2017,ottoLinearlyRecurrentAutoencoder2019,kaiserDatadrivenDiscoveryKoopman2021}.

The choice of function class provides one way to constrain this flexibility.
A multilayer perceptron (MLP), $h^{(\ell+1)}=\sigma_\ell(W_\ell h^{(\ell)}+b_\ell)$, uses generic nonlinearities, $\sigma_\ell$, such as ReLU or $\tanh$.
Although these networks can approximate trigonometric, exponential, and multiplicative structure, they may require many parameters to represent such functions efficiently\cite{sitzmannImplicitNeuralRepresentations2020,jagtapAdaptiveActivationFunctions2020}; in particular, products $x_ix_j$ that polynomial dictionaries include directly must be constructed indirectly.

To test whether building those elementary structures into the architecture helps, we also consider a more specialized, structured neural dictionary that restricts its units to combinations of a prescribed bank $\mathcal{F}=\{f_1,\ldots,f_q\}$ of elementary functions while keeping trainable parameters to mix them.
Specifically, we use MixFunn\cite{fariasMixFunnNeuralNetwork2025}, which combines mixed-function neurons of the form
\begin{equation}
m(z)=\sum_{r=1}^{q}\alpha_r f_r(a_r z+b_r),
\label{eq:mixed_function}
\end{equation}
with trainable coefficients $\alpha_r,a_r,b_r$, together with second-order neurons that form products of their inputs.
For example, a single mixed-function neuron can combine parameterized sine and cosine functions directly, retaining trainable flexibility while incorporating functional structure explicitly.

We test whether this inductive bias improves the learned observable space relative to a generic MLP of the same dictionary dimension $d$, in terms of prediction error, closure error, and reproduction of known Koopman eigenvalues.
We therefore hold $d$ fixed across dictionary families and report the number of trainable parameters and the effective rank of the feature matrix separately.

The closure objective assesses the evolution of all observables, but
the consequences for state prediction depend on how the fitted model
is propagated. Section~\ref{sec:koopman_prediction} distinguishes matrix-power prediction from
coordinate reprojection and shows how the training objective separates
into state-map regression and observable-space closure.

\section{Koopman Prediction}
\label{sec:koopman_prediction}
Once a dictionary and its Koopman matrix $K$ have been fitted, trajectories are predicted in one of two ways (Fig.~\ref{fig:protocols}).
Matrix-power prediction advances the lifted state linearly by powers of $K$\cite{williams2015data,teraoExtendedDynamicMode2021}, preserving the linear Koopman model and its spectral analysis toolkit.
Coordinate reprojection instead extracts the physical state and re-evaluates the dictionary at every step\cite{vangoorReprojectionMethodsKoopmanBased2023}; this often improves forecast accuracy, but it replaces the linear lifted evolution with a nonlinear state-space map and breaks the connection to the spectrum of $K$.
Building on the analysis of reprojection for fixed dictionaries\cite{vangoorReprojectionMethodsKoopmanBased2023} and related lifted linear identification\cite{mauroyLinearIdentificationNonlinear2016}, we show which entries of $K$ each protocol uses, how far the two diverge, and which optimization problem each solves when the dictionary is learned (derivations and extensions are in App.~\ref{app:extensions}).

\subsection{Matrix-Power Prediction}
Matrix-power prediction is the strictly linear Koopman protocol: it lifts the initial state once and propagates it solely through powers of $K$, so every forecast is governed directly by the eigenvalues and eigenfunctions of $K$.
To read out the state linearly, the coordinate functions are included in the dictionary, giving the state-inclusive dictionary
\begin{equation}
\bar{\psi}(x) \coloneqq \begin{bmatrix} x \\ \psi(x) \end{bmatrix} \in \mathbb{R}^{N}, \qquad N=n+d.
\label{eq:state_inclusive_dictionary}
\end{equation}
Following standard EDMD with dictionary learning (where the nonlinear observables are learned jointly with $K$)\cite{liExtendedDynamicMode2017,teraoExtendedDynamicMode2021}, the first element of $\psi$ is the constant $\psi_1\equiv1$ and the remaining elements are trainable; these fixed elements prevent the trivial collapse $\bar{\psi}\equiv0$ of the closure loss.
The state is recovered by $B\coloneqq\begin{bmatrix}I_n&0_{n\times d}\end{bmatrix}$, with $B\bar{\psi}(x)=x$, and $K=\bar{\Psi}_Y\bar{\Psi}_X^{\dagger}\in\mathbb{R}^{N\times N}$ is estimated from the augmented snapshot matrices $\bar{\Psi}_X=\begin{bmatrix}X^{\mathsf T}&\Psi_X^{\mathsf T}\end{bmatrix}^{\mathsf T}$ and $\bar{\Psi}_Y=\begin{bmatrix}Y^{\mathsf T}&\Psi_Y^{\mathsf T}\end{bmatrix}^{\mathsf T}$.
Matrix-power prediction then reads
\begin{align}
\hat{x}_k^{\mathrm{lin}} &= BK^{k}\bar{\psi}(x_0) \label{eq:pred_linear}\\
&= \sum_{j=1}^{N}(Bv_j)\,\lambda_j^{k}\,\varphi_j(x_0), \qquad \varphi_j\coloneqq w_j^{*}\bar{\psi}, \label{eq:kmd_prediction}
\end{align}
where, for diagonalizable $K=V\Lambda V^{-1}$, $v_j$ and $w_j^{*}$ are the right and left eigenvectors; Eq.~\eqref{eq:kmd_prediction} simply rewrites Eq.~\eqref{eq:pred_linear} in the eigenbasis of $K$ and shows how the forecast is built from its eigenpairs.
In this strict Koopman setting, $K$ acts on $\mathcal{V}_{\bar{\psi}}$ as the empirical projection $P_{\mathcal{V}}\mathcal{K}$\cite{vangoorReprojectionMethodsKoopmanBased2023}, and each $\varphi_j$ is an approximate eigenfunction whose residual vanishes under exact closure\cite{williams2015data}.
As a fixed dictionary grows, these predictions converge at each fixed horizon, whereas the eigenvalues $\lambda_j$ converge to Koopman eigenvalues only along subsequences and under additional conditions\cite{kordaConvergenceExtendedDynamic2018}.
This is the formal linear prediction rule of EDMD with dictionary learning\cite{teraoExtendedDynamicMode2021}, although the original implementation re-lifted at every step\cite{ricardoconstante-amores2024enhancing}.

This strict linear structure also imposes fundamental limits on what an exactly closed, state-inclusive dictionary can represent.
If $\bar{\psi}(F(x))=K\bar{\psi}(x)$ for all $x\in\mathcal{X}$, applying $B$ yields
\begin{equation}
F(x) = BK\bar{\psi}(x) \qquad \forall x\in\mathcal{X},
\label{eq:flow_in_span}
\end{equation}
so every component of the flow map lies in $\mathcal{V}_{\bar{\psi}}$, and once any zero-eigenvalue modes decay ($k\geq N$), every trajectory is an exponential polynomial,
\begin{equation}
x_k = \sum_{j=1}^{s}\sum_{m=0}^{\nu_j-1} c_{j,m}(x_0)\,k^{m}\lambda_j^{k},
\label{eq:exponential_polynomial}
\end{equation}
where $\lambda_1,\ldots,\lambda_s$ are the distinct nonzero eigenvalues of $K$, $\nu_j$ is the largest Jordan-block size of $\lambda_j$, and $c_{j,m}(x_0)\in\mathbb{C}^{n}$ depends linearly on $\bar{\psi}(x_0)$.
Because the frequencies and decay rates $\lambda_j$ are shared across all initial conditions, any bounded trajectory of this form approaches a quasi-periodic sequence.
Consequently, no finite state-inclusive dictionary can represent chaotic dynamics exactly, nor (under continuity and connectedness assumptions) multistable dynamics with distinct basins of attraction\cite{liu2025properties}; matrix-power predictions of such systems are necessarily approximate over a finite region and a finite horizon\cite{bruntonKoopmanInvariantSubspaces2016}.

\subsection{Coordinate Reprojection}
Coordinate reprojection extracts the state after every one-step prediction and lifts it again \cite{vangoorReprojectionMethodsKoopmanBased2023}.
With the partition of $K$ according to the state-inclusive dictionary,
\begin{equation*}
K = \begin{bmatrix} K_{xx} & K_{x\psi} \\ K_{\psi x} & K_{\psi\psi} \end{bmatrix},
\end{equation*}
this defines the surrogate map
\begin{equation}
\hat{F}(x) \coloneqq BK\bar{\psi}(x) = K_{xx}x + K_{x\psi}\psi(x),
\label{eq:surrogate_map}
\end{equation}
and the reprojected prediction is its iteration,
\begin{equation}
\hat{x}_0^{\mathrm{cp}} = x_0, \qquad \hat{x}_{k+1}^{\mathrm{cp}} = \hat{F}(\hat{x}_k^{\mathrm{cp}}),
\label{eq:pred_reproj}
\end{equation}
which requires $\bar{\psi}$ to be defined at predicted states that may leave $\mathcal{X}$.
The lower block row $K_{\psi\bullet}\coloneqq\begin{bmatrix}K_{\psi x}&K_{\psi\psi}\end{bmatrix}$, which describes how the nonlinear observables evolve, never enters the prediction: reprojection uses $nN$ of the $N^2$ entries of $K$ (Fig.~\ref{fig:protocols})\cite{vangoorReprojectionMethodsKoopmanBased2023, buzhardt2025relationship}.
In the lifted space, the recursion reads
\begin{equation}
\hat{z}_{k+1}^{\mathrm{cp}} = K\,\Pi\!\left(\hat{z}_k^{\mathrm{cp}}\right), \qquad \Pi(z) \coloneqq \bar{\psi}(Bz),
\label{eq:reproj_lifted}
\end{equation}
where $\Pi$ is a nonlinear projection onto the manifold $\mathcal{M}_{\bar{\psi}}=\bar{\psi}(\mathbb{R}^{n})$ of lifted states that are consistent with some state, the coordinate member of the closest-point projections\cite{vangoorReprojectionMethodsKoopmanBased2023}.
Since $\Pi$ is nonlinear unless $\psi$ is affine, the reprojected prediction is the exact evolution of a different, nonlinear system $x_{k+1}=\hat{F}(x_k)$, whose Koopman operator $\mathcal{K}_{\hat{F}}g\coloneqq g\circ\hat{F}$ in general does not leave $\mathcal{V}_{\bar{\psi}}$ invariant, rather than a finite-dimensional linear Koopman prediction of the original system.

\subsection{Divergence between the Protocols}
Matrix-power prediction and coordinate reprojection agree whenever the dictionary is exactly closed under the dynamics, and begin to separate at step $k=2$ precisely because matrix power propagates the nonlinear-observable closure error that reprojection discards at every step.
Formally, under exact closure with $F(\mathcal{X})\subseteq\mathcal{X}$, Eq.~\eqref{eq:flow_in_span} gives $\hat{F}=F$, so both protocols reproduce the true trajectory.
Otherwise, define the lifted consistency residual
\begin{equation}
r(x) \coloneqq K\bar{\psi}(x) - \bar{\psi}(\hat{F}(x)) = \begin{bmatrix} 0 \\ r_\psi(x) \end{bmatrix},
\label{eq:consistency_residual}
\end{equation}
where the state block vanishes because $BK\bar{\psi}(x)=\hat{F}(x)$, and $r_\psi(x) = K_{\psi x}x + K_{\psi\psi}\psi(x) - \psi(\hat{F}(x))$.
Propagating the lifted discrepancy between the two predictions gives
\begin{equation}
\hat{x}_k^{\mathrm{lin}} - \hat{x}_k^{\mathrm{cp}} = \sum_{j=0}^{k-2} BK^{k-1-j}\,r(\hat{x}_j^{\mathrm{cp}}),
\label{eq:protocol_divergence}
\end{equation}
confirming that the protocols match at $k=1$ and first differ at $k=2$, by $K_{x\psi}\,r_\psi(x_0)$.
The residual driving this divergence splits as
\begin{equation}
\begin{aligned}
r_\psi(x) &= \underbrace{K_{\psi x}x + K_{\psi\psi}\psi(x) - \psi(F(x))}_{\text{closure residual}} \\
&\quad + \underbrace{\psi(F(x)) - \psi(\hat{F}(x))}_{\text{one-step state error}}.
\end{aligned}
\label{eq:residual_decomposition}
\end{equation}
On the data, the first term is the closure residual of the nonlinear observables (the part of Eq.~\eqref{eq:closure_residual} that reprojection ignores), and the second is the surrogate's one-step state error mapped through $\psi$.
This complements Prop.~7 from Ref.~\onlinecite{vangoorReprojectionMethodsKoopmanBased2023}, which bounds the one-step error of a closest-point projection against the true lifted state, whereas Eq.~\eqref{eq:protocol_divergence} compares the two prediction rules directly.

\subsection{The Optimization Problems Solved by the Two Protocols}
Matrix-power prediction iterates the projected Koopman operator, whereas coordinate reprojection iterates the projected flow map: the former requires the entire observable space to remain approximately invariant under $K$ (preserving linear spectral analysis), while the latter needs only an accurate one-step regression of the state update and can be built without ever forming the full matrix $K$.
To see why, note that for a fixed dictionary the Frobenius norm separates over rows, so the least-squares problem for $K$ splits into two independent regressions,
\begin{equation}
\begin{aligned}
\left\|\bar{\Psi}_Y - K\bar{\Psi}_X\right\|_F^2 &= \left\|Y - \begin{bmatrix}K_{xx}&K_{x\psi}\end{bmatrix}\bar{\Psi}_X\right\|_F^2 \\
&\quad + \left\|\Psi_Y - \begin{bmatrix}K_{\psi x}&K_{\psi\psi}\end{bmatrix}\bar{\Psi}_X\right\|_F^2,
\end{aligned}
\label{eq:row_decoupling}
\end{equation}
and the same holds for the ridge estimate used in the experiments, whose penalty is also a sum over rows.
Matrix-power prediction relies on both terms because every row of $K$ enters $K^k$; in operator terms, for the coordinate functions $\chi_i(x)\coloneqq e_i^{\mathsf T}x$, it iterates the projected Koopman operator, $\hat{x}_{k,i}^{\mathrm{lin}} = \left(\mathcal{K}_{\mathcal{V}}^{k}\chi_i\right)(x_0) = \left(\left(P_{\mathcal{V}}\mathcal{K}\right)^{k}\chi_i\right)(x_0)$.
Coordinate reprojection, by contrast, uses only the state rows $BK^\star=Y\bar{\Psi}_X^{\dagger}$, which solve the first term of Eq.~\eqref{eq:row_decoupling} alone:
\begin{equation}
\hat{F} = \underset{G\in\mathcal{V}_{\bar{\psi}}^{\,n}}{\operatorname{arg\,min}} \, \sum_{m=1}^{M} \left\|y_m - G(x_m)\right\|_2^2,
\label{eq:reproj_function_regression}
\end{equation}
where $\mathcal{V}_{\bar{\psi}}^{\,n}$ denotes $n$-tuples of functions in $\mathcal{V}_{\bar{\psi}}$.
This resembles discrete-time sparse identification of nonlinear dynamics without the sparsity step\cite{vangoorReprojectionMethodsKoopmanBased2023,bruntonDiscoveringGoverningEquations2016,buzhardt2025relationship}, and in operator terms iterates the projected flow map $\hat{F}=P_{\mathcal{V}}F$: $\hat{x}_{k,i}^{\mathrm{cp}} = \left(\mathcal{K}_{\hat{F}}^{k}\chi_i\right)(x_0)$.

When the dictionary $\bar{\psi}_\theta=\begin{bmatrix}x^{\mathsf T}&\psi_\theta^{\mathsf T}\end{bmatrix}^{\mathsf T}$ is learned jointly with $K$, the same row decoupling reduces the reprojected predictor to a standard one-step neural surrogate with a linear skip connection, while the Koopman-specific closure term acts only as an auxiliary regularizer whose minimizing matrix is discarded at prediction time.
Specifically, inserting Eq.~\eqref{eq:row_decoupling} into the closure loss of Eq.~\eqref{eq:closure_loss} yields
\begin{equation}
\mathcal{L}_{\mathrm{cl}}(\theta) = \mathcal{L}_{x}(\theta) + \mathcal{L}_{\psi}(\theta),
\label{eq:loss_split}
\end{equation}
with
\begin{equation}
\begin{aligned}
\mathcal{L}_{x}(\theta) &= \min_{C'} \left\|Y - C'\bar{\Psi}_X(\theta)\right\|_F^2, \\
\mathcal{L}_{\psi}(\theta) &= \min_{K_{\psi\bullet}} \left\|\Psi_Y(\theta) - K_{\psi\bullet}\bar{\Psi}_X(\theta)\right\|_F^2.
\end{aligned}
\label{eq:loss_terms}
\end{equation}
Under coordinate reprojection, the trained model is evaluated solely through
\begin{equation}
\hat{F}_\theta(x) = K_{xx}x + K_{x\psi}\psi_\theta(x),
\label{eq:neural_surrogate}
\end{equation}
so $\mathcal{L}_x$ is its supervised one-step regression loss and $\mathcal{L}_\psi$ never enters the predictor directly\cite{buzhardt2025relationship}.
Moreover, $\mathcal{L}_\psi$ admits a trivial minimizer: if all learned observables collapse to constants, $\mathcal{L}_\psi=0$, and so is Eq.~\eqref{eq:closure_residual}.
We therefore measure closure by the centered residual of the nonlinear observables,
\begin{equation}
\varepsilon_{\mathrm{cl},\psi} \coloneqq \frac{\left\|\Psi_Y - K_{\psi\bullet}^{\star}\bar{\Psi}_X\right\|_F}{\left\|\Psi_Y - m_Y\mathbf{1}^{\mathsf T}\right\|_F},
\label{eq:centered_closure}
\end{equation}
where $K_{\psi\bullet}^{\star}$ minimizes $\mathcal{L}_\psi$, $m_Y$ is the column mean of $\Psi_Y$, $\mathbf{1}\in\mathbb{R}^{M}$ is the vector of ones, and the row of the constant element is excluded; it is undefined, rather than zero, under collapse.
Because this Frobenius ratio is not invariant under invertible linear transformations $T\psi$ of the observables, it depends on feature scaling and can weight a few high-variance directions more heavily than low-variance directions that still enter $BK^k$; we therefore report it together with the effective rank and the condition number of the feature Gram matrix for every selected model.

\subsection{Spectral Interpretation and Consequences for Evaluation}
Spectral analysis based on the eigenvalues, eigenfunctions, and Koopman modes of $K$ characterizes the matrix-power model directly, not the reprojected predictor.
This follows from the structure established above: matrix-power trajectories evolve linearly through $K^k$ and decompose exactly into the eigenpairs of $K$, Eq.~\eqref{eq:kmd_prediction}, whereas coordinate reprojection discards the lower block row $K_{\psi\bullet}$ at every step and instead iterates the nonlinear state-space map $\hat{F}$, Eqs.~\eqref{eq:surrogate_map}--\eqref{eq:pred_reproj}.
Because the dynamics of the reprojected model are governed by $\hat{F}$ rather than by $K$, the stability of a fixed point $x^\star=\hat{F}(x^\star)$ is determined by the surrogate Jacobian
\begin{equation}
D\hat{F}(x^\star) = K_{xx} + K_{x\psi}\,D\psi(x^\star),
\label{eq:surrogate_jacobian}
\end{equation}
whose eigenvalues are in general unrelated to the spectrum of $K$ except under exact closure.
Moreover, $\hat{F}$ can possess multiple fixed points and chaotic trajectories to which the linear obstructions of Eq.~\eqref{eq:exponential_polynomial} do not apply, so reporting the spectrum of $K$ alongside reprojected forecast errors mixes properties of two distinct models.
This qualifies the observation that a reprojected model still provides a Koopman matrix whose eigenvalues, eigenfunctions, and modes can be inspected\cite{buzhardt2025relationship}: $K$ remains available, but accurate reprojected predictions certify $\hat{F}$, not the spectrum of $K$, which must be tested on its own (Sec.~\ref{sec:res_spectral}).

In particular, whenever the vector field lies in the dictionary, the one-step error of $\hat{F}$ is $\mathcal{O}(\Delta t^2)$ whether or not the dictionary is invariant\cite{vangoorReprojectionMethodsKoopmanBased2023}.
In the experiments below, we therefore separate the two evaluations: matrix-power rollouts, the closure residual Eq.~\eqref{eq:centered_closure}, and comparisons against independently known Koopman eigenvalues assess the Koopman representation, whereas reprojected rollouts and one-step state errors assess the flow-map surrogate.

\section{Experimental Setup}
\label{sec:methods}

To test the theoretical implications of Sec.~\ref{sec:koopman_prediction} empirically, we evaluate five dictionary families—three classical fixed bases and two neural networks—across seven dynamical systems under both matrix-power prediction and coordinate reprojection.
All dictionaries use the state-inclusive structure of Eq.~\eqref{eq:state_inclusive_dictionary}, with the constant function included so that $\lambda=1$ is represented, and we match the lifted dimension $N=\dim\bar{\psi}=n+d$ within each system class while reporting trainable parameter counts separately.

\subsection{Systems and data}
\label{sec:setup}

We consider seven autonomous systems spanning three classes of dynamics: three planar oscillators ($N=25$, giving $22$ nonlinear observables)—the single- and double-well damped Duffing oscillators \cite{duffing1918erzwungene} and the Van der Pol oscillator \cite{vanderpol1926relaxation}; three three-dimensional chaotic attractors ($N=26$, $22$ nonlinear observables)—the Lorenz-63 \cite{lorenz1963deterministic}, R\"ossler \cite{rossler1976equation}, and weakly chaotic Thomas \cite{thomas1999deterministic} systems; and the spatially extended Kuramoto--Sivashinsky equation \cite{sivashinsky1977nonlinear,kuramoto1978diffusion} discretized on $n=50$ grid points ($N=101$, $50$ nonlinear observables), evaluated in the non-chaotic transient regime ($\alpha=16$) where trajectories relax toward a traveling wave.
The double-well Duffing oscillator and the Kuramoto--Sivashinsky equation reproduce the two benchmarks of Ref.~\onlinecite{liExtendedDynamicMode2017} at their original learned dimensions ($N=25$ and $N=101$).
Governing equations, parameter values, sampling intervals, trajectory counts, and methodological differences from Ref.~\onlinecite{liExtendedDynamicMode2017} are collected in App.~\ref{app:systems}.

Initial conditions are sampled uniformly from prescribed ranges and split by trajectory into training, validation, and test sets so that no test trajectory enters training or model selection.
Chaotic trajectories start after a discarded warm-up transient, so their snapshots sample the physical invariant measure $\mu$ on which the Koopman operator is unitary.
By contrast, the planar and Kuramoto--Sivashinsky snapshots sample short transients from bounded initial-condition boxes, a non-invariant distribution whose support trajectories can leave.
Because EDMD converges in the large-data limit to the $L_2(\mu)$ projection of $\mathcal{K}$ for the sampling distribution $\mu$ \cite{kordaConvergenceExtendedDynamic2018}, the two groups probe the operator with respect to different measures.
Models are fitted on the designated training window and scored over the selection horizon, while long-horizon diagnostics use the full generated trajectories.

For the planar oscillators, we also test out-of-distribution generalization in two settings.
First, in the transient extrapolation setting, models trained in-distribution are evaluated on initial conditions outside the training box (Fig.~\ref{fig:trans_ood} in App.~\ref{app:details}).
Second, in the held-out-region setting, we remove all training and validation snapshot pairs with either endpoint inside a masked region, retrain with the in-distribution hyperparameters, and evaluate on unmasked test trajectories crossing that gap; region definitions and removal fractions are given in the supplementary material.

\subsection{Dictionaries and Koopman estimation}

In every experiment, we either prescribe a fixed dictionary or learn one from data, and then estimate the Koopman matrix $K$ from training snapshot pairs by regularized least squares (ridge regression),
\begin{equation}
K=A(G+\gamma I)^{-1},\qquad
\gamma=\gamma_{\mathrm{rel}}\frac{\operatorname{tr}(G)}{N},
\label{eq:relative_ridge}
\end{equation}
where $G=\bar{\Psi}_X\bar{\Psi}_X^{\mathsf T}$ and $A=\bar{\Psi}_Y\bar{\Psi}_X^{\mathsf T}$ are the empirical Gram and cross-correlation matrices.
Scaling the regularization by $\operatorname{tr}(G)/N$ stabilizes ill-conditioned dictionaries and makes the dimensionless ridge parameter $\gamma_{\mathrm{rel}}$ comparable across feature scales.

For fixed dictionaries, we compare tensor-product Hermite polynomials against two radial basis function (RBF) families—thin-plate splines (TPS) and Gaussian RBFs—whose centers are selected from training states.
On the 50-dimensional Kuramoto--Sivashinsky state, fixed features are built from leading proper orthogonal decomposition (POD) coefficients to avoid the curse of dimensionality (POD-Hermite, POD-TPS, and POD-Gaussian).
Explicit kernel formulas, polynomial degrees, and POD constructions are given in App.~\ref{app:dict_details}.

As learned alternatives to fixed bases, we evaluate two neural architectures.
First, following EDMD with dictionary learning \cite{liExtendedDynamicMode2017}, a multilayer perceptron (MLP) maps the state to nonlinear observables whose depth, width, activation function, and learning rate are tuned on validation data.
Second, because generic activations such as ReLU or $\tanh$ can approximate trigonometric, exponential, or multiplicative structure inefficiently, we test MixFunn \cite{fariasMixFunnNeuralNetwork2025}: a single-layer mixed-function network whose features combine elementary functions (trigonometric, exponential, and algebraic) evaluated at learned linear or quadratic pre-activations, used here strictly as a feature generator without a physics-informed loss (activation banks in App.~\ref{app:details}).
Both learned dictionaries are trained jointly with $K$ by minimizing the one-step closure loss,
\begin{equation}
\|\bar{\Psi}_Y(\theta)-K\bar{\Psi}_X(\theta)\|_F^2,
\label{eq:learned_closure}
\end{equation}
using Adam with mini-batches of 512 snapshot pairs, alternating closed-form ridge updates of $K$ via Eq.~\eqref{eq:relative_ridge} with two passes updating $\theta$ at fixed $K$, and restoring the best validation checkpoint.
Every fitted dictionary and matrix $K$ is then evaluated under both matrix-power prediction, Eq.~\eqref{eq:pred_linear}, and coordinate reprojection, Eq.~\eqref{eq:pred_reproj}.

\subsection{Model selection and evaluation metrics}
\label{sec:selection}

All dictionaries are tuned strictly on validation data, separately for each prediction protocol, and evaluated once on the test set (search spaces in App.~\ref{app:selection}).
To enforce protocol-specific stability, a configuration is eligible for matrix-power prediction only if all three seeds give finite validation errors with $\max_j|\lambda_j(K)|\leq 1.02$, whereas coordinate reprojection requires finite errors and bounded rollouts over the full validation trajectories (without screening on the spectrum of $K$, which does not govern reprojected dynamics).
Among eligible configurations, we select the lowest mean validation RMSE across three seeds.

Prediction accuracy is measured by the test RMSE pooled over trajectories, state components, and time steps, alongside the normalized error
\begin{equation}
e_k=\frac{\|\hat{x}_k-x_k\|_2}{\sigma},\qquad
\sigma^2=\frac{1}{|\mathcal{D}|}
\sum_{x\in\mathcal{D}}\|x-\bar{x}\|_2^2,
\label{eq:normalized_error}
\end{equation}
where $\mathcal{D}$ is the training-state set and $\bar{x}$ its mean.
For chaotic systems and Kuramoto--Sivashinsky, valid prediction time (VPT) is the first step with $e_k>0.5$, averaged over trajectories (in Lyapunov times for Lorenz-63 and R\"ossler).
We benchmark against two no-skill references—the mean predictor $\hat{x}_k=\bar{x}$ and persistence $\hat{x}_k=x_0$—and, for multistable and limit-cycle systems, report the fraction of test trajectories that settle on the correct attractor over their final $10\%$ of steps (within $0.3$ of the target equilibrium for Duffing, or within $10\%$ of the median limit-cycle radius for Van der Pol).

To diagnose what each fitted model has learned beyond rollout RMSE, we evaluate the test closure residuals separately for the state rows and the nonlinear-observable rows via Eq.~\eqref{eq:centered_closure}: the state-row residual measures the one-step accuracy of the surrogate $\hat{F}$, whereas the nonlinear-row residual measures how far the evolved observables leave their span under $K$.
To verify that learned features do not collapse onto a low-dimensional degenerate subspace, we also report the entropy-based effective rank of the normalized feature matrix \cite{roy2007effective} and the condition number of the correlation-normalized Gram matrix.

\section{Results}
\label{sec:results}

All results are test-set results for configurations selected on validation data (Sec.~\ref{sec:selection}), reported as mean $\pm$ standard deviation over three seeds.
We first compare the protocols and their implications for dictionary rankings, then examine structural failure modes, generalization, spectral verifiability and the functional inductive bias.
Spectral diagnostics, further diagnostics and ablations are given in Apps.~\ref{app:spectral} and~\ref{app:supp}, with full generalization tables in the supplementary material.

\subsection{The protocol determines the ranking}
\label{sec:res_ranking}

\begin{figure}[t]
\centering
\includegraphics[width=\linewidth]{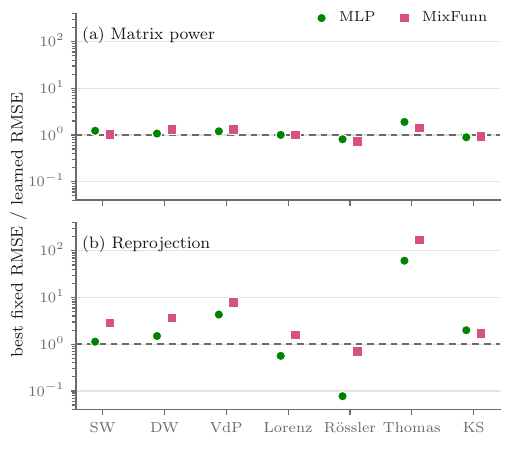}
\caption{Ratio of the test RMSE of the best fixed dictionary to that of each learned dictionary, per system, under (a) matrix-power prediction and (b) coordinate reprojection, each with the configurations selected for that protocol (Table~\ref{tab:main}).
Values above one favor the learned dictionary.
Under matrix-power prediction the ratios cluster near one; under reprojection they span three orders of magnitude.
SW and DW: single- and double-well Duffing oscillators; VdP: Van der Pol oscillator; KS: Kuramoto--Sivashinsky equation.}
\label{fig:ratio}
\end{figure}

Table~\ref{tab:main} and Fig.~\ref{fig:ratio} summarize test RMSE across all seven systems under both prediction protocols, revealing two main findings.
First, coordinate reprojection is substantially more accurate than matrix-power prediction for nearly every model—typically by an order of magnitude (median factor \testgapMedian; \testgapLearnedMin{}--\testgapLearnedMax{} for learned dictionaries).
Second, the prediction protocol determines whether learned dictionaries beat classical bases: under matrix-power prediction, the best fixed and best learned dictionaries perform within a factor of two on every system (ratio \testratioMPFixedLearnedMin{}--\testratioMPFixedLearnedMax, geometric mean \testratioMPFixedLearnedGeoMean), with no family consistently dominant (Fig.~\ref{fig:ratio}a).
Under coordinate reprojection, rankings diverge sharply across systems (ratio \testratioRPFixedLearnedMin{}--\testratioRPFixedLearnedMax, Fig.~\ref{fig:ratio}b): MixFunn and MLP lead strongly on the planar oscillators, Thomas, and Kuramoto--Sivashinsky, whereas degree-two Hermite matches them on Lorenz-63 and R\"ossler while lagging MixFunn by \testratioRPHermiteMixFunnPlanarMin{}--\testratioRPHermiteMixFunnPlanarMax{} on the planar systems despite containing their vector fields.

\begin{table*}[t]
\caption{Test RMSE, mean (std) over 3 seeds, over the selection horizon of each system (App.~\ref{app:systems}), under matrix-power prediction (MP) and coordinate reprojection (RP), of the dictionary configuration selected for each protocol on validation data, and valid prediction time (VPT, first step with $e_k>0.5$, Eq.~\eqref{eq:normalized_error}, mean over test trajectories and seeds) for the chaotic attractors (in Lyapunov times for Lorenz-63 and R\"ossler, $\lambda_{\max}=\anLyapLorenz$ and \anLyapRossler; in time units for Thomas, $\lambda_{\max}=\anLyapThomas$) and Kuramoto--Sivashinsky (in steps, capped at $99$).
For Kuramoto--Sivashinsky, Gaussian, Hermite, and TPS denote the POD variants; Hermite is deterministic (one seed).
Mean predictor and persistence give the no-skill references on the same trajectories; $\dagger$: RMSE above that of the mean predictor.
Bold: best dictionary per row; underlined: RMSE within the seed spread of the best; $\geq$: some trajectories remain valid at the end of the data; --: no eligible configuration.}
\label{tab:main}
\centering
\footnotesize
\resizebox{\linewidth}{!}{
\begin{tabular}{lllccccccc}
\toprule
System & & & Gaussian & Hermite & TPS & MLP & MixFunn & Mean predictor & Persistence \\
\midrule
\multirow{2}{*}{Duffing single well} & \multirow{2}{*}{RMSE} & MP & $0.0197\,(0.00095)$ & $0.0450$ & $0.0355\,(0.0017)$ & $\mathbf{0.0159\,(0.0021)}$ & $\underline{0.0190\,(0.0027)}$ & \multirow{2}{*}{$0.871$} & \multirow{2}{*}{$1.42$} \\
 &  & RP & $1.82\,(0.097)\times 10^{-3}$ & $6.47\times 10^{-3}$ & $0.0285\,(0.00053)$ & $1.61\,(0.22)\times 10^{-3}$ & $\mathbf{6.40\,(0.99)\times 10^{-4}}$ & &  \\
\midrule
\multirow{2}{*}{Duffing double well} & \multirow{2}{*}{RMSE} & MP & $0.170\,(0.0062)$ & $0.165$ & $0.192\,(0.00079)$ & $\underline{0.154\,(0.027)}$ & $\mathbf{0.125\,(0.0079)}$ & \multirow{2}{*}{$0.900$} & \multirow{2}{*}{$1.21$} \\
 &  & RP & $4.26\,(0.45)\times 10^{-3}$ & $0.0159$ & $0.0756\,(0.0042)$ & $2.84\,(0.71)\times 10^{-3}$ & $\mathbf{1.16\,(0.16)\times 10^{-3}}$ & &  \\
\midrule
\multirow{2}{*}{Van der Pol} & \multirow{2}{*}{RMSE} & MP & $0.268\,(0.0098)$ & $0.370$ & $0.260\,(0.0047)$ & $0.217\,(0.0016)$ & $\mathbf{0.198\,(0.011)}$ & \multirow{2}{*}{$1.50$} & \multirow{2}{*}{$1.75$} \\
 &  & RP & $0.0192\,(0.0010)$ & $0.0792$ & $0.207\,(0.0049)$ & $\underline{4.45\,(1.7)\times 10^{-3}}$ & $\mathbf{2.45\,(0.40)\times 10^{-3}}$ & &  \\
\midrule
\multirow{4}{*}{Lorenz-63} & \multirow{2}{*}{RMSE} & MP & $5.07\,(0.0035)$ & $5.34$ & $\underline{4.92\,(0.0078)}$ & $\mathbf{4.89\,(0.062)}$ & $\underline{4.96\,(0.060)}$ & \multirow{2}{*}{$8.46$} & \multirow{2}{*}{$10.1$} \\
 &  & RP & $1.62\,(0.023)$ & $\underline{0.341}$ & $3.92\,(0.011)$ & $0.604\,(0.085)$ & $\mathbf{0.219\,(0.14)}$ & &  \\
 & \multirow{2}{*}{VPT ($\lambda_{\max}^{-1}$)} & MP & $0.47$ & $0.36$ & $0.51$ & $0.54$ & $\mathbf{0.54}$ & &  \\
 &  & RP & $2.9$ & $\mathbf{5.2}$ & $1.2$ & $3.9$ & $5.1$ & &  \\
\midrule
\multirow{4}{*}{R\"ossler} & \multirow{2}{*}{RMSE} & MP & $\mathbf{0.461\,(0.0094)}$ & $0.766$ & $0.709\,(0.0082)$ & $0.568\,(0.029)$ & $0.627\,(0.063)$ & \multirow{2}{*}{$4.36$} & \multirow{2}{*}{$5.63$} \\
 &  & RP & $0.105\,(0.0047)$ & $\mathbf{1.40\times 10^{-3}}$ & $0.219\,(0.017)$ & $0.0182\,(0.00094)$ & $\underline{2.01\,(0.64)\times 10^{-3}}$ & &  \\
 & \multirow{2}{*}{VPT ($\lambda_{\max}^{-1}$)} & MP & $\mathbf{0.64}$ & $0.39$ & $0.53$ & $0.56$ & $0.50$ & &  \\
 &  & RP & $\geq 1.7$ & $\geq \mathbf{4.3}$ & $0.99$ & $\geq 3.6$ & $\geq 4.2$ & &  \\
\midrule
\multirow{4}{*}{Thomas} & \multirow{2}{*}{RMSE} & MP & $0.642\,(0.0066)$ & $0.594$ & $0.671\,(0.013)$ & $\mathbf{0.313\,(0.0049)}$ & $0.416\,(0.017)$ & \multirow{2}{*}{$2.00$} & \multirow{2}{*}{$1.14$} \\
 &  & RP & $0.244\,(0.0032)$ & -- & \textcolor{worse}{$2.03\,(0.0015)$} & $3.96\,(1.1)\times 10^{-3}$ & $\mathbf{1.44\,(0.30)\times 10^{-3}}$ & &  \\
 & \multirow{2}{*}{VPT (time)} & MP & $5.6$ & $6.3$ & $6.2$ & $\mathbf{8.6}$ & $8.0$ & &  \\
 &  & RP & $19$ & -- & $0.48$ & $\geq 105$ & $\geq \mathbf{137}$ & &  \\
\midrule
\multirow{4}{*}{Kuramoto--Sivashinsky} & \multirow{2}{*}{RMSE} & MP & $\mathbf{1.20\,(0.025)}$ & $1.44$ & $1.28\,(0.016)$ & $1.35\,(0.031)$ & $1.29\,(0.028)$ & \multirow{2}{*}{$1.76$} & \multirow{2}{*}{$2.07$} \\
 &  & RP & $1.18\,(0.024)$ & $0.907$ & $1.66\,(0.0016)$ & $\mathbf{0.455\,(0.24)}$ & $\underline{0.533\,(0.32)}$ & &  \\
 & \multirow{2}{*}{VPT (steps)} & MP & $\mathbf{55}$ & $25$ & $47$ & $39$ & $42$ & &  \\
 &  & RP & $56$ & $\geq 79$ & $12$ & $\geq \mathbf{95}$ & $\geq 89$ & &  \\
\bottomrule
\end{tabular}
}
\end{table*}

\subsection{What each protocol measures}
\label{sec:res_measures}

\begin{figure}[t]
\centering
\includegraphics[width=\linewidth]{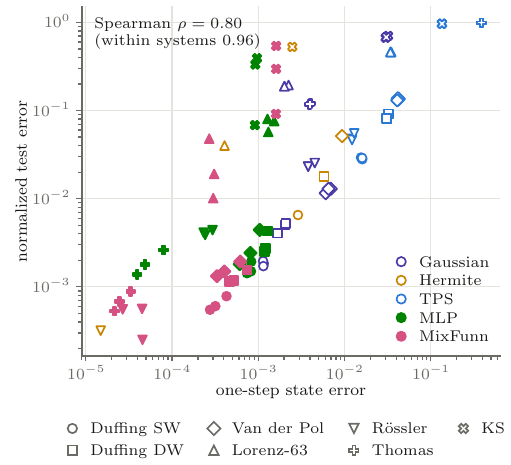}
\caption{Reprojected test error against the one-step state error on the test pairs, one marker per system, dictionary and seed of the configurations selected for reprojection.
Errors are normalized by Eq.~\eqref{eq:normalized_error}; hollow markers are fixed dictionaries, filled markers learned ones; Spearman $\rho$ over all models and with the ranks taken within each system.}
\label{fig:measures}
\end{figure}

Section~\ref{sec:koopman_prediction} implies that reprojection accuracy should track one-step flow-map error, Eq.~\eqref{eq:reproj_function_regression}, whereas matrix-power accuracy depends on multi-step invariance over the full horizon.
Figure~\ref{fig:measures} confirms the reprojection half directly: multi-step reprojected error correlates tightly with one-step state error across all models (Spearman $\rho=\anRhoRPOneStep$, and $\anRhoRPOneStepWithin$ within systems), meaning reprojection behaves primarily as a one-step flow-map emulator rather than a test of observable closure (which correlates much less strongly, $\rho=\anRhoRPClosure$).
By contrast, matrix-power error correlates only weakly with one-step closure residuals ($\rho=\anRhoMPClosure$, Fig.~\ref{fig:measures_mp} in App.~\ref{app:diagnostics}), because non-normal powers $K^{k-1-j}$ in Eq.~\eqref{eq:protocol_divergence} amplify small one-step errors over time.

The Hermite dictionary makes this mechanism concrete: because the Lorenz-63 and R\"ossler vector fields are quadratic, degree-two Hermite matches MixFunn under reprojection at small time steps \cite{vangoorReprojectionMethodsKoopmanBased2023} (\testRPLorenzHermite{} vs.\ \testRPLorenzMixFunn{} on Lorenz-63; \testRPRosslerHermite{} vs.\ \testRPRosslerMixFunn{} on R\"ossler), yet produces the worst matrix-power predictions on both systems because quadratic observables generate higher-degree terms that break finite-dimensional closure.
Conversely, on Thomas—whose sine vector field has no finite polynomial representation—Hermite is inadmissible under reprojection despite being the best fixed dictionary under matrix power.
Finally, zeroing the lower block row $K_{\psi\bullet}$ of $K$ leaves every reprojected prediction unchanged to machine precision while degrading matrix-power error by a median factor of \anAblationMPFactorMedian, directly verifying that only matrix power uses the lifted linear dynamics.

\subsection{Where matrix-power prediction must fail}
\label{sec:res_failures}

Three structural limitations predicted in Sec.~\ref{sec:koopman_prediction} appear cleanly across the long-horizon experiments.

\begin{figure*}[tbp]
\centering
\includegraphics[width=\linewidth]{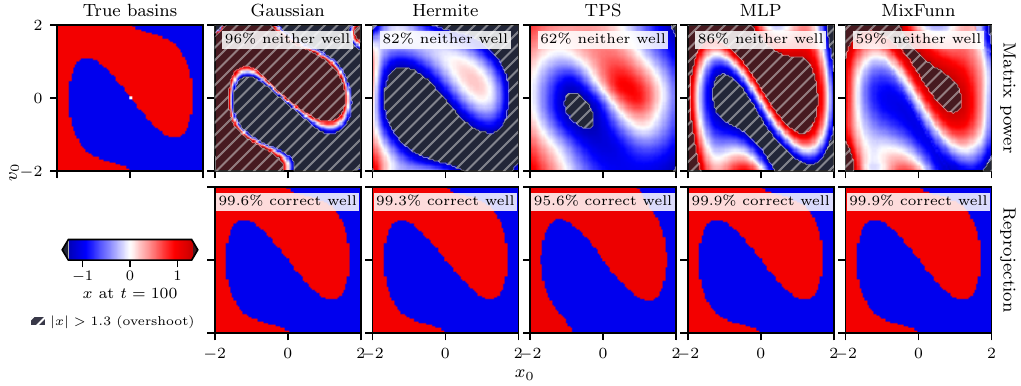}
\caption{Predicted asymptotic state of the double-well Duffing oscillator as a function of the initial condition: mean of $x$ over the last $10\%$ of $400$ steps ($t=100$) for the true flow and for each dictionary under matrix-power prediction (top) and reprojection (bottom), seed $0$ of each protocol's selected configuration.
The color scale spans $[-1.3,1.3]$ (the outer edge of the $\pm0.3$ settling band around $x=\pm1$); hatched regions mark $|x|>1.3$, where matrix-power models with $\max_j|\lambda_j(K)|\in(1,1.02]$ (notably Gaussian, median $|x|=4.2$ on seed $0$) overshoot both wells over $400$ steps rather than settling.
The percentages, means over seeds, are the shares of the grid attributed to neither well (top) and to the true well (bottom).
The matrix-power limit is continuous in $x_0$ and cannot reproduce the discontinuity at the separatrix; the reprojected surrogate can.}
\label{fig:limitmap}
\end{figure*}

First, on multistable systems, a convergent matrix-power limit $BK_\infty\bar{\psi}(x_0)$ is continuous in $x_0$ and cannot reproduce a discontinuous basin boundary.
Figure~\ref{fig:limitmap} shows this directly on the double-well Duffing oscillator at $t=100$: under matrix power (top row), \anLimitMPNeitherMin\%--\anLimitMPNeitherMax\% of initial conditions fail to settle in either well (either blurring across the separatrix or overshooting), whereas coordinate reprojection (bottom row) recovers \anLimitRPCorrectMin\%--\anLimitRPCorrectMax\% of the true basins across all five dictionary families.

\begin{table*}[tbp]
\caption{Generalization of the planar systems: test RMSE over the full rollout ($50$ steps for Duffing, $40$ for Van der Pol, and $70$ for the transient OOD frames; App.~\ref{app:systems}), median over seeds, under matrix-power prediction and reprojection.
No hole: models trained on all the training trajectories; hole rows: the same dictionaries retrained without the region of Table~\ref{tab:holdouts} of the supplementary material and tested on the same IID test trajectories; transient OOD: the no-hole models on initial conditions outside the training region (App.~\ref{app:systems}).
The mean predictor is evaluated on the trajectories of its row; $\dagger$: larger than the error of the mean predictor.
Bold: lowest per row and protocol among the dictionaries whose trajectories all stay bounded.
In parentheses: percentage of trajectories that diverge, excluded from the RMSE.
All models are trained over the whole generated time span, so the no-hole errors differ from those of Table~\ref{tab:main}.}
\label{tab:generalization}
\centering
\footnotesize
\setlength{\tabcolsep}{4pt}
\resizebox{\linewidth}{!}{
\begin{tabular}{llrrrrrcrrrrrr}
\toprule
 & & \multicolumn{5}{c}{Matrix power} & & \multicolumn{5}{c}{Reprojection} & Mean \\
\cmidrule(lr){3-7}\cmidrule(lr){9-13}
System & Training data / test & Gauss. & Her. & TPS & MLP & MixF. & & Gauss. & Her. & TPS & MLP & MixF. & predictor \\
\midrule
\multirow{5}{*}{Double well} & No hole & $0.39$ & $\mathbf{0.38}$ & $0.43$ & $0.42$ & $0.40$ & & $0.084$ & $0.10$ & $0.21$ & $6.8\times 10^{-3}$ & $\mathbf{4.3\times 10^{-3}}$ & $0.73$ \\
 & Around $x=+1$ & $0.46$ & $0.42$ & $0.42$ & $0.42$ & $\mathbf{0.40}$ & & $0.11$ & $0.092$ & $0.31$ & $8.7\times 10^{-3}$ & $\mathbf{6.1\times 10^{-3}}$ & $0.73$ \\
 & Both wells & $0.53$ & $0.48$ & $0.41$ & $0.41$ & $\mathbf{0.40}$ & & $0.043$ & $0.098$ & $0.37$ & $7.4\times 10^{-3}$ & $\mathbf{4.0\times 10^{-3}}$ & $0.73$ \\
 & Saddle & $0.39$ & $\mathbf{0.37}$ & $0.44$ & $0.44$ & $0.41$ & & $0.12$ & $0.10$ & $0.17$ & $\mathbf{5.7\times 10^{-3}}$ & $9.8\times 10^{-3}$ & $0.73$ \\
\cmidrule(l){2-14}
 & Transient OOD & \textcolor{worse}{$4.7$} & \textcolor{worse}{$399$} & \textcolor{worse}{$\mathbf{2.8}$} & \textcolor{worse}{$4.9$} & \textcolor{worse}{$11$} & & $1.5$ & $1.3$\,($47$\%) & $1.6$\,($12$\%) & $\mathbf{1.4}$ & $1.6$ & $1.8$ \\
\midrule
\multirow{5}{*}{Single well} & No hole & $\mathbf{0.017}$ & $0.071$ & $0.045$ & $0.019$ & $0.031$ & & $3.8\times 10^{-3}$ & $5.6\times 10^{-3}$ & $0.035$ & $7.9\times 10^{-4}$ & $\mathbf{2.1\times 10^{-4}}$ & $0.48$ \\
 & Equilibrium, $\pm0.15$ & $0.019$ & $0.073$ & $0.036$ & $\mathbf{0.018}$ & $0.019$ & & $2.8\times 10^{-3}$ & $5.8\times 10^{-3}$ & $0.028$ & $9.3\times 10^{-4}$ & $\mathbf{2.1\times 10^{-4}}$ & $0.48$ \\
 & Equilibrium, $\pm0.30$ & $0.024$ & $0.080$ & $0.044$ & $\mathbf{0.019}$ & $0.024$ & & $2.4\times 10^{-3}$ & $6.7\times 10^{-3}$ & $0.028$ & $1.1\times 10^{-3}$ & $\mathbf{6.2\times 10^{-4}}$ & $0.48$ \\
 & Shell & $0.036$ & $0.071$ & $0.068$ & $\mathbf{0.022}$ & $0.024$ & & $3.6\times 10^{-3}$ & $5.0\times 10^{-3}$ & $0.039$ & $1.2\times 10^{-3}$ & $\mathbf{5.2\times 10^{-4}}$ & $0.48$ \\
\cmidrule(l){2-14}
 & Transient OOD & \textcolor{worse}{$3.1$} & \textcolor{worse}{$11$} & \textcolor{worse}{$\mathbf{2.3}$} & \textcolor{worse}{$4.5$} & \textcolor{worse}{$7.1$} & & $1.4$ & $0.79$\,($62$\%) & $0.42$\,($80$\%) & $\mathbf{0.73}$ & $1.5$\,($<\!1$\%) & $1.8$ \\
\midrule
\multirow{4}{*}{Van der Pol} & No hole & $0.53$ & $0.64$ & $0.56$ & $0.46$ & $\mathbf{0.42}$ & & $0.053$ & $0.20$ & $0.40$ & $0.011$ & $\mathbf{5.0\times 10^{-3}}$ & $1.4$ \\
 & Cycle arc & $0.87$ & \textcolor{worse}{$1158$} & \textcolor{worse}{$1.9$} & $\mathbf{0.49}$ & $1.2$ & & \textcolor{worse}{$35$} & $0.32$ & $1.2$ & $\mathbf{0.034}$ & $0.31$ & $1.4$ \\
 & Interior & $0.55$ & $0.63$ & $0.57$ & $0.46$ & $\mathbf{0.45}$ & & $0.16$ & $0.22$ & $0.40$ & $0.034$ & $\mathbf{0.032}$ & $1.4$ \\
\cmidrule(l){2-14}
 & Transient OOD & \textcolor{worse}{$\mathbf{2.1}$} & \textcolor{worse}{$29$} & \textcolor{worse}{$2.6$} & \textcolor{worse}{$5.3$} & \textcolor{worse}{$9.5$} & & \textcolor{worse}{$3421$} & $1.5$\,($62$\%) & \textcolor{worse}{$2.1$} & $\mathbf{0.98}$ & $1.4$\,($2$\%) & $2.1$ \\
\bottomrule
\end{tabular}
}
\end{table*}

Second, on limit cycles, persistent oscillations require eigenvalues of modulus exactly one [Eq.~\eqref{eq:exponential_polynomial}].
On Van der Pol, every selected model places an eigenvalue of $K$ within \anVdpEigDistMax{} of the limit-cycle harmonic $e^{i\omega_0\Delta t}$, but small modulus errors (\anVdpEigModMin{}--\anVdpEigModMax{}) compound over long rollouts, leaving only \anVdpSettledMPMin\%--\anVdpSettledMPMax\% of trajectories settled by step $50$ under matrix power versus \anVdpSettledRPMin\% for every dictionary under reprojection.

\begin{figure}[t]
\centering
\includegraphics[width=\linewidth]{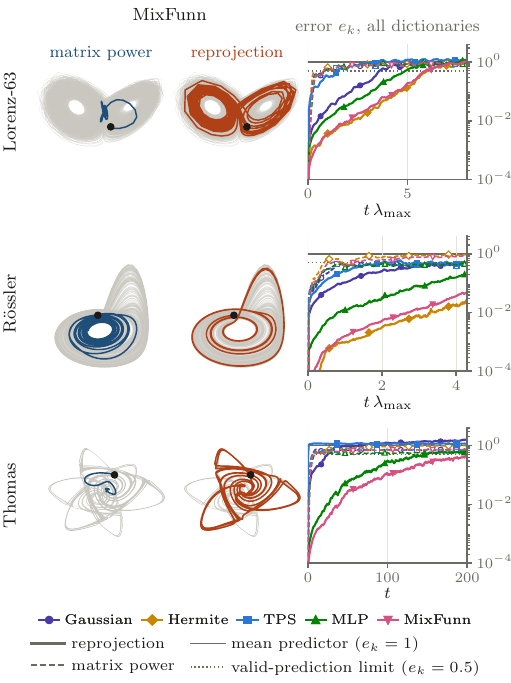}
\caption{Chaotic attractors under the two protocols.
Left and middle: one MixFunn model (the configuration selected for reprojection, seed $0$), run with the same dictionary and matrix $K$ from one test initial condition (black dot) under matrix-power prediction and under reprojection, over the full length of the test trajectory, on the true attractor (gray: every third test trajectory); the trajectory shown has the median reprojected error.
Right: normalized error $e_k$, Eq.~\eqref{eq:normalized_error}, of every dictionary under each protocol's selected configuration, median over test trajectories and seeds.
The mean predictor has $e_k\approx1$, which matrix power approaches as any forecast from a fixed finite-dimensional subspace does for a mixing system (Sec.~\ref{sec:res_failures}), and $e_k=0.5$ defines the valid prediction time.}
\label{fig:attractors}
\end{figure}

\begin{figure*}[tbp]
\centering
\includegraphics[width=\linewidth]{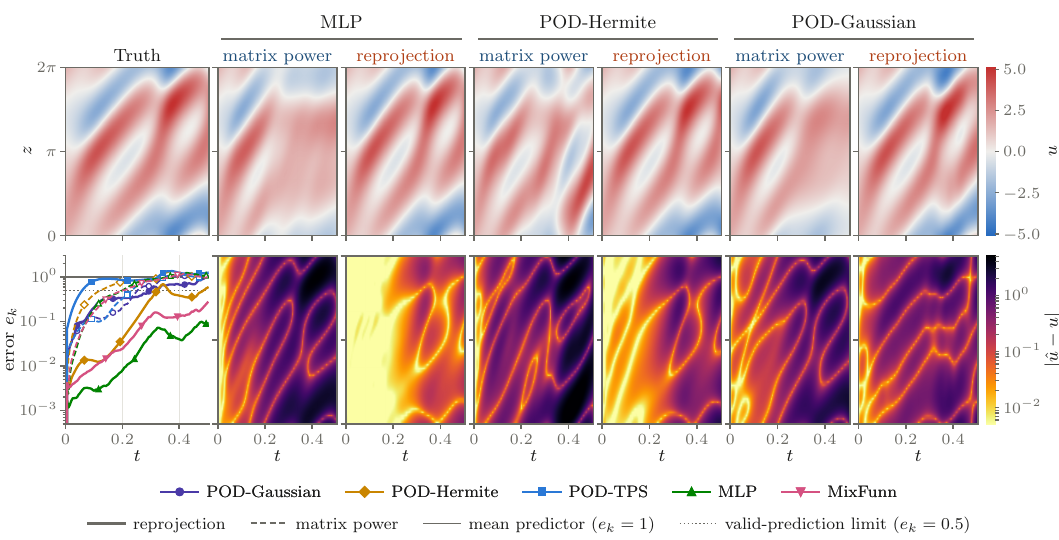}
\caption{Kuramoto--Sivashinsky equation under the two protocols.
Top: $u(z,t)$ on one test trajectory (the median reprojected error of the MLP): truth, then the MLP, POD-Hermite and POD-Gaussian dictionaries, each with the configuration selected for reprojection (seed $0$), under matrix-power prediction and under reprojection with the same dictionary and matrix $K$.
Bottom left: normalized error $e_k$ of every dictionary under each protocol's selected configuration, median over test trajectories and seeds; the mean predictor has $e_k\approx1$, and $e_k=0.5$ defines the valid prediction time.
Bottom: absolute error of each prediction above it (logarithmic color scale).}
\label{fig:ks}
\end{figure*}

Third, on chaotic attractors, any fixed finite-dimensional projection $P_{\mathcal{V}}\mathcal{K}^{k}f$ of a mixing system relaxes toward the mean of $f$ as $k$ grows.
Figure~\ref{fig:attractors} illustrates this contrast: matrix-power trajectories collapse toward the mean predictor ($e_k\approx 1$), losing skill within \anVptMPMaxLyap{} Lyapunov times on Lorenz-63 and R\"ossler (Table~\ref{tab:main}), whereas reprojection keeps trajectories on the attractor and remains valid for up to \anVptRPMaxLyap{} Lyapunov times (and from at most \anVptThomasMPMax{} to at least \anVptThomasRPMax{} time units on weakly chaotic Thomas).
Even on the non-chaotic Kuramoto--Sivashinsky transient (Fig.~\ref{fig:ks}), matrix power smooths the field and loses skill within \anVptKSMPMax{} of $99$ steps, while learned reprojected models stay valid for at least \anVptKSRPLearnedMin{} steps.
Matrix power does retain partial skill on weak quantities—autocorrelation errors on Lorenz-63 and R\"ossler stay below the mean predictor beyond the pathwise horizon, consistent with $L_2(\mu)$ convergence \cite{kordaConvergenceExtendedDynamic2018}—though reprojection still yields more accurate autocorrelations, power spectra, and ensemble means at fixed $N$ (Sec.~\ref{sm:weak} of the supplementary material).

\subsection{Generalization}
\label{sec:res_generalization}

Table~\ref{tab:generalization} compares models trained with and without each held-out region, and evaluates the latter on transient initial conditions outside the training region.

For the Duffing and Van der Pol systems, removing a region changes the error only modestly: across holes and dictionaries, RMSE increases by at most a factor of \genHoleFactorMPMax{} under matrix power and \genHoleFactorRPMax{} under reprojection, even when a hole removes more than half the training pairs.
Radial dictionaries, whose centers lie on the training states, do not degrade more than globally supported dictionaries; under reprojection, both radial dictionaries degrade more than Hermite, MLP and MixFunn on \genRadialWorseRP{} of eight holes, and under matrix power on \genRadialWorseMP{}.

The ranking also persists: under reprojection, a learned dictionary outperforms the best fixed dictionary on every hole by factors of \genRatioHoleRPMin{}--\genRatioHoleRPMax{}.
Under matrix power, the best-fixed-to-best-learned error ratio ranges from \genRatioHoleMPMin{} to \genRatioHoleMPMax.

The main exception is the hole removing an arc of the Van der Pol limit cycle.
Under reprojection, Gaussian RBF error rises from \genRMSERPVdPNoHoleGaussian{} to \genRMSERPVdPArcGaussian{}, above the mean-predictor error, and only \genSettledRPVdPArcGaussian\% of trajectories settle. TPS settles on the cycle for \genSettledRPVdPArcTPS\% of trajectories, while MixFunn's error increases from \genRMSERPVdPNoHoleMixFunn{} to \genRMSERPVdPArcMixFunn{} but every trajectory still settles. Under matrix power, Hermite diverges (RMSE \genRMSEMPVdPArcHermite).

Transient extrapolation is harder than the held-out-region tests: every dictionary's error grows by at least a factor of \genGrowthTransientMin{} over its IID error.
Under matrix power, no dictionary beats the mean predictor on any transient frame, and at most \genSettledTransientMPMax\% of double-well and Van der Pol trajectories settle.
Under reprojection, among bounded trajectories, MLP and MixFunn outperform the mean predictor on all three frames, with errors no greater than \genSkillTransientRPLearnedMax{} times the baseline and at most \genDivergedTransientRPLearnedMax\% diverging.
Gaussian RBF beats the baseline on both Duffing frames but not on Van der Pol; Hermite and TPS diverge on up to \genDivergedTransientRPFixedMax\% of trajectories.

\subsection{Spectral tests}
\label{sec:res_spectral}

Prediction accuracy alone does not verify the Koopman eigenpairs underlying it, and which eigenvalues a test can confirm depends on the function space \cite{kordaConvergenceExtendedDynamic2018}.
On the chaotic attractors the data sample an invariant measure $\mu$, on which the Koopman operator is unitary, so in the large-data limit every eigenpair of $K$ has an $L_2(\mu)$ residual, Eq.~\eqref{eq:eigenfunction_residual}, of at least $1-|\lambda|$. Consequently, a ResDMD test in $L_2(\mu)$\cite{colbrookResidualDynamicMode2023} rejects every eigenvalue inside the unit disc whatever the dictionary, including decay rates that are meaningful only in spaces of smoother functions.

\begin{figure*}[tbp]
\centering
\includegraphics[width=\linewidth]{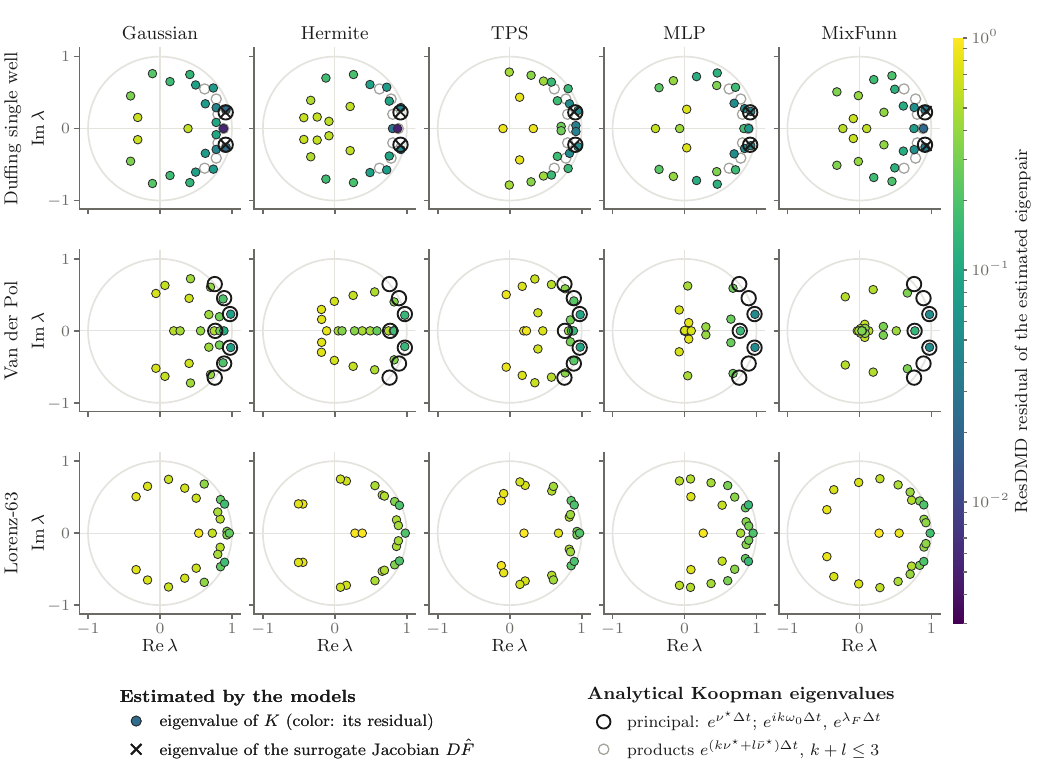}
\caption{Spectra of the models selected for matrix-power prediction (seed $0$): eigenvalues of $K$ for the single-well Duffing oscillator, the Van der Pol oscillator and Lorenz-63 (rows) and each dictionary (columns), colored by the ResDMD residual of the eigenpair on the test pairs, Eq.~\eqref{eq:eigenfunction_residual}, with no threshold.
Analytical Koopman eigenvalues: for the single well, the principal eigenvalues $e^{\nu^\star\Delta t}$ of the stable equilibrium and their products $e^{(k\nu^\star+l\bar{\nu}^\star)\Delta t}$, $k+l\leq3$, which are also Koopman eigenvalues; for the Van der Pol oscillator, the harmonics $e^{ik\omega_0\Delta t}$, $|k|\leq3$, of the limit cycle and its Floquet eigenvalue $e^{\lambda_F\Delta t}$.
On $L_2(\mu)$, Lorenz-63 has no eigenvalue other than one, so its residuals are at least $1-|\lambda|$ and do not test the dictionaries.
Crosses: eigenvalues of the Jacobian $D\hat{F}$ of the reprojected surrogate at its fixed point near the equilibrium, Eq.~\eqref{eq:surrogate_jacobian}.}
\label{fig:spectra}
\end{figure*}

We therefore test the spectrum of $K$ against eigenvalues known independently: the principal eigenvalues of the Duffing equilibria, as an indicative test (App.~\ref{app:principal}), and the frequency and Floquet exponent of the Van der Pol limit cycle (Table~\ref{tab:spectral_principal}).
No dictionary family is consistently closer to them: the nearest eigenvalue of $K$ is closest for the MLP on the single-well oscillator, for Hermite on the double well, and for MixFunn or the Gaussian dictionary at the Van der Pol frequency, so the more accurate spectra reported for learned dictionaries \cite{liExtendedDynamicMode2017} do not carry over to tuned fixed dictionaries of the same dimension.
At the Duffing equilibria, the Jacobian of the reprojected surrogate, Eq.~\eqref{eq:surrogate_jacobian}, reproduces the principal eigenvalues more closely than $K$ for every dictionary (Fig.~\ref{fig:spectra}), as expected since these eigenvalues depend only on the linearization at the equilibrium, which a model accurate near it reproduces without an invariant subspace.
The same matrix $K$ is thus a less accurate spectral model of the equilibrium than the surrogate it defines under reprojection.

\subsection{Functional inductive bias}
\label{sec:res_inductive}

We compare MLP and MixFunn, which were trained and tuned identically.
Under reprojection, MixFunn is more accurate beyond the seed spread on both Duffing systems, Lorenz-63, R\"ossler and Thomas, and within the spread on Van der Pol; on Kuramoto--Sivashinsky, MLP is more accurate within the spread.
The geometric mean of the MixFunn/MLP error ratio is \testratioRPMixFunnMLPGeoMean.
Under matrix power, the dictionaries are within the seed spread on five systems; MixFunn performs better on Van der Pol and MLP on Thomas, with geometric-mean ratio \testratioMPMixFunnMLPGeoMean.

The one-factor ablation identifies second-order neurons as the most consequential component under reprojection, changing test error by up to a factor of \ablRPThomasNoSecond\ on Thomas. The activation bank also matters on Van der Pol and R\"ossler.
However, removing second-order neurons also removes quadratic pre-activations and reduces planar-model parameters from \ablParamsDuffingDWBase\ to \ablParamsDuffingDWNoSecond, so this ablation confounds functional structure with model capacity.

MixFunn uses \paramMixFunnPlanar{} parameters on planar systems and \paramMixFunnAttractors{} on the three-dimensional attractors, compared with \paramMLPRangeMin{}--\paramMLPRangeMax{} for the selected MLPs, except for the R\"ossler reprojection model (\paramMLPRosslerRP).
For Kuramoto--Sivashinsky, MixFunn uses \paramMixFunnKS{} parameters versus \paramMLPKS{} for MLP. The selected MixFunn model omits second-order neurons, whose pairwise products would increase its parameter count to \paramMixFunnKSSecond.

Neither learned dictionary collapses, but both use relatively few effective directions: their nonlinear features have effective rank \anErankLearnedMin{}--\anErankLearnedMax{}, with median \anErankLearnedMedian, out of $22$ or $50$.


\section{Discussion}
\label{sec:discussion}

\subsection{Protocol choice and reporting standards}

Our central finding is that a learned Koopman dictionary's apparent advantage depends on how it is rolled out.
Under matrix-power prediction, learned dictionaries trained with the one-step closure loss perform within a factor of two of tuned classical bases at matched dimension, with no family consistently best; their large gains arise under coordinate reprojection, where the model acts as a one-step neural flow-map surrogate with a linear skip connection [Eq.~\eqref{eq:neural_surrogate}] and discards the nonlinear-observable rows of $K$.
This separation is sharpest when no simple fixed basis spans the vector field (Thomas, Kuramoto--Sivashinsky) or when the time step is large enough for higher-order flow-map terms to dominate (the planar systems at $\Delta t=0.25$, where degree-four Hermite trails MixFunn in one-step state error by factors of \anOneStepRatioHermiteMixFunnPlanarMin{}--\anOneStepRatioHermiteMixFunnPlanarMax{}, versus \anOneStepRatioHermiteMixFunnLorenz{} on Lorenz-63 and \anOneStepRatioHermiteMixFunnRossler{} on R\"ossler at $\Delta t=0.05$).

These results motivate four reporting practices for data-driven Koopman studies.
First, every evaluation should state the prediction protocol explicitly and include matrix-power results whenever claims concern the Koopman operator, its invariant subspaces, or its spectrum.
Second, one-step state errors should be reported separately from normalized nonlinear-observable closure residuals [Eq.~\eqref{eq:centered_closure}] so that flow-map accuracy is not conflated with observable-space closure or masked by feature collapse.
Third, classical baselines must be tuned with the same validation-based budget and protocol-specific stability rules (spectral-radius bounds for matrix power, bounded rollouts for reprojection) as learned models; in our sweeps, tuning the ridge parameter alone changed validation error by more than an order of magnitude (up to a factor of $45$ for MixFunn on R\"ossler under reprojection).
Fourth, chaotic benchmarks should report no-skill baselines and valid prediction times alongside fixed-horizon RMSE—which otherwise conceals collapse onto the constant mode—and compare protocols beyond the pathwise horizon on weak quantities such as correlation functions, power spectra, and ensemble means.

\subsection{Functional inductive bias and spectral certification}

At fixed dictionary dimension, adding domain-motivated elementary functions helps flow-map regression far more reliably than it helps Koopman closure.
MixFunn achieves lower one-step state error than the MLP on \anMixFunnOneStepLowerMP{} of $7$ systems (matrix-power selection; \anMixFunnOneStepLowerRP{} of $7$ under reprojection), yet exhibits a higher nonlinear-observable closure residual on \anMixFunnClosureHigherMP{} of $7$ systems (\anMixFunnClosureHigherRP{} of $7$ under reprojection; App.~\ref{app:diagnostics}).
Representing the one-step flow map rewards a rich elementary vocabulary, whereas finite-dimensional closure requires compositions and products of all $d$ features under $F$ to remain inside the same $d$-dimensional span—a global structural constraint that expressive activations alone do not enforce.

The spectral tests reinforce the same boundary between forecasting and operator identification: where Koopman eigenvalues are known independently, no dictionary family recovers them consistently better, and near equilibria the Jacobian of the reprojected surrogate is closer than $K$ itself.
Consequently, spectral claims should always specify the underlying function space and test eigenpairs directly in that space—against known eigenvalues, by convergence with dictionary dimension, or via residuals matched to the space—recognizing that $L_2(\mu)$ residuals on a mixing attractor cannot certify eigenvalues inside the unit disc.

\subsection{Limitations}

Several limitations qualify these conclusions. We focused on state-inclusive EDMD with dictionaries trained using one-step closure losses; multi-step Koopman autoencoders and the multi-step objectives in Eqs.~\eqref{eq:multistep_reproj_loss} and~\eqref{eq:multistep_koopman_loss} (App.~\ref{app:extensions}), as well as delay-coordinate or kernel-analog forecasting baselines, may alter the comparison, particularly for matrix-power prediction. We also did not train a standalone $\mathcal{L}_x$-only control without $\mathcal{L}_\psi$, so isolating whether the closure term helps or hinders reprojected surrogates remains open. 
We evaluated one dictionary dimension and one sampling interval per system, so a dimension sweep is needed to quantify compactness directly and to test the claim that learned dictionaries reach a given accuracy with fewer terms \cite{liExtendedDynamicMode2017}, for example through the smallest dimension attaining a prescribed closure residual, and a sweep of $\Delta t$ to test the small-step argument of Sec.~\ref{sec:koopman_prediction}.
We also considered only one functional architecture and activation bank, with scales such as $\eta$ taken from the developers' recommendations rather than tuned, and on Kuramoto--Sivashinsky both the first-stage learned search grid ($8$ versus $24$ configurations) and the dataset ($70$ training and $15$ test trajectories) are smaller than on the ordinary differential equations, contributing to larger seed variance.

Among existing reprojection methods\cite{vangoorReprojectionMethodsKoopmanBased2023}, we evaluated only coordinate projection. 
Model selection used a training window shorter than the horizons used for settled fractions and valid prediction times. 
Finally, all experiments used autonomous, noise-free systems; the conclusions therefore remain to be tested under noise and nonautonomous dynamics.


\section{Conclusion}
\label{sec:conclusion}

The same learned dictionary and Koopman matrix define two distinct predictors: matrix-power prediction evaluates a finite-dimensional linear Koopman model, whereas coordinate reprojection uses the state rows of the matrix to construct a nonlinear surrogate of the flow map. 
We formalized this distinction and derived its consequences for prediction error, training objectives and observable closure.

Across seven systems, learned dictionaries trained with the one-step closure loss offered at most modest advantages over classical dictionaries under matrix-power prediction, with no family consistently best.
Under reprojection, they were substantially more accurate when no simple classical basis represented the relevant dynamics, but offered no consistent advantage on Lorenz-63 and R\"ossler, where a degree-two tensor-product polynomial basis contains the vector field and the sampling step is small.
Generalization tests further showed that held-out regions often had limited impact, while extrapolation remained challenging, especially under matrix-power prediction.

The mixed-function dictionary improved flow-map approximation relative to an MLP more consistently than it improved Koopman closure. 
Likewise, where the Koopman eigenvalues are known, at the Duffing equilibria and on the Van der Pol limit cycle, no dictionary family reproduced them consistently better, and near the equilibria the linearization of the reprojected surrogate was closer than $K$. 
Predictive gains should therefore not be attributed to a learned Koopman model without reporting the prediction protocol, closure diagnostics, and spectral tests in a stated function space.

\section*{Supplementary Material}

See the supplementary material for the validation error of the selected configurations (Sec.~\ref{sm:selection}), the generalization results for every hole, transient frame and protocol (Sec.~\ref{sm:generalization}), the spectra of the double-well and Van der Pol models (Sec.~\ref{sm:spectral}), and the correlation functions, spectra and ensemble forecasts of the chaotic attractors under both protocols (Sec.~\ref{sm:weak}).

\begin{acknowledgments}
This work was supported by the Novo Nordisk Foundation (grant NF23OC0085356).
We thank Alexandre Mauroy for comments and discussions on these themes, and Tiago de Souza Farias for advice on MixFunn.
\end{acknowledgments}

\section*{Author Declarations}
\subsection*{Conflict of Interest}
The authors have no conflicts to disclose.

\subsection*{Author Contributions}
\textbf{J. Böger}: Conceptualization; Methodology; Software; Formal analysis; Investigation; Visualization; Writing -- original draft. \textbf{O. Bohn Lassen}: Software; Data curation; Writing -- review \& editing. \textbf{N. Zagli}: Writing -- review \& editing. \textbf{S. Driscoll}: Writing -- review \& editing. \textbf{F. C. Pereira}: Supervision; Funding acquisition; Writing -- review \& editing.

\section*{Data Availability Statement}

The code, the data and the trained models that support the findings of this study are openly available in Zenodo at \url{https://doi.org/10.5281/zenodo.24783787} (release v1.1)\cite{boger2026revisiting} and in the GitHub repository \url{https://github.com/joaoboger/revisiting-koopman-dictionaries}, with scripts that reproduce every table and figure.

\appendix

\section{Prediction Protocols: Derivations and Extensions}
\label{app:extensions}

This appendix collects the derivations behind Sec.~\ref{sec:koopman_prediction}, the extensions to decoder read-outs, general closest-point projections and multi-step objectives, the comparison with lifted linear identification, and the obstruction for multistable dynamics.

\subsection{State-inclusive dictionary}

Placing the constant in $\psi$ leaves the output matrix $B$ unchanged, and it makes $\lambda=1$ an eigenvalue of $K$ whenever the constant row is fitted exactly.
If the state is not included in the dictionary, a linear reconstruction $B=X\Psi_X^{\dagger}$ can still be fitted by least squares, and including the state amounts to requiring that this reconstruction be exact on the data.

\subsection{Matrix-power prediction as a projected Koopman operator}
\label{app:projected}

By the definition of the finite-dimensional Koopman matrix in Eq.~\eqref{eq:finite-koopman-def}, the lifted state advances by one time step through multiplication by $K$.
Because the lifted evolution is linear, a lifted trajectory of $L$ time steps from an initial state $x_0$ is obtained directly from powers of the Koopman matrix,
\begin{equation}
\hat{z}_k \coloneqq K^k\psi(x_0), \qquad k=0,\ldots,L.
\label{eq:lifted_power}
\end{equation}
If $\mathcal{V}_{\psi}$ is invariant, Eq.~\eqref{eq:finite-koopman-def} holds for every $x\in\mathcal{X}$, and $F(\mathcal{X})\subseteq\mathcal{X}$, then induction on $k$ gives $\hat{z}_k=\psi(x_k)$ for all $k$.
For an approximate dictionary, Eq.~\eqref{eq:lifted_power} is the $k$-step evolution under the finite-dimensional operator $\mathcal{K}_{\mathcal{V}}:\mathcal{V}_{\psi}\rightarrow\mathcal{V}_{\psi}$ induced by $K$,
\begin{equation}
\mathcal{K}_{\mathcal{V}}\left(c^{\mathsf T}\psi\right) \coloneqq c^{\mathsf T}K\psi, \qquad c\in\mathbb{C}^{d},
\label{eq:induced_operator}
\end{equation}
so the prediction of any observable $g=c^{\mathsf T}\psi\in\mathcal{V}_{\psi}$ is $c^{\mathsf T}\hat{z}_k=(\mathcal{K}_{\mathcal{V}}^{k}g)(x_0)$.
When $K=K_\psi^\star$ and $\Psi_X\Psi_X^{\mathsf T}$ is nonsingular, the $i$-th row of $K$ solves the least-squares problem of approximating $\mathcal{K}\psi_i=\psi_i\circ F$ within $\mathcal{V}_{\psi}$ on the data.
Hence $\mathcal{K}_{\mathcal{V}}=P_{\mathcal{V}}\mathcal{K}|_{\mathcal{V}_{\psi}}$, where $P_{\mathcal{V}}$ denotes the orthogonal projection onto $\mathcal{V}_{\psi}$ in $L_2(\mu_M)$ and $\mu_M$ is the empirical measure of $x_1,\ldots,x_M$\cite{vangoorReprojectionMethodsKoopmanBased2023}.
Under the assumptions of Ref.~\onlinecite{kordaConvergenceExtendedDynamic2018}, this projection converges to the corresponding $L_2(\mu)$ projection as $M\rightarrow\infty$, where $\mu$ is the distribution of the sampled states (Sec.~\ref{sec:setup}).

\subsection{Nonlinear reconstruction with a decoder}

If $\psi$ is injective on $\mathcal{X}$, it admits a left inverse on its image $\mathcal{M}_{\psi}\coloneqq\psi(\mathcal{X})\subset\mathbb{R}^{d}$.
Since $d>n$ in general, $\psi$ is not invertible on $\mathbb{R}^{d}$, and when the closure is only approximate the lifted predictions $\hat{z}_k$ generally leave $\mathcal{M}_{\psi}$\cite{vangoorReprojectionMethodsKoopmanBased2023}.
A reconstruction therefore needs a decoder $D:\mathbb{R}^{d}\rightarrow\mathbb{R}^{n}$ that is defined on the whole lifted space and satisfies
\begin{equation*}
D(\psi(x))=x \qquad \forall x\in\mathcal{X},
\end{equation*}
which in practice is typically learned jointly with the dictionary \cite{luschDeepLearningUniversal2018}.
The predicted state trajectory is then
\begin{equation}
\begin{aligned}
\hat{X}^{\mathrm{dec}} &= \begin{bmatrix} \hat{x}_0^{\mathrm{dec}} & \cdots & \hat{x}_L^{\mathrm{dec}} \end{bmatrix}, \\
\hat{x}_k^{\mathrm{dec}} &\coloneqq D\left(K^{k}\psi(x_0)\right).
\end{aligned}
\label{eq:pred_decoder}
\end{equation}
The decoder is used only as a read-out and never feeds back into the recursion, so the lifted evolution remains linear.

\subsection{General closest-point projections}

The projection $\Pi$ of Eq.~\eqref{eq:reproj_lifted} belongs to the family of closest-point projections\cite{vangoorReprojectionMethodsKoopmanBased2023}.
For a symmetric positive semi-definite $W\in\mathbb{R}^{N\times N}$, define
\begin{equation}
\pi_W(z) \coloneqq \underset{p\in\mathcal{M}_{\bar{\psi}}}{\operatorname{arg\,min}} \, \|z-p\|_W,
\label{eq:closest_point}
\end{equation}
where $\|u\|_W^2 \coloneqq u^{\mathsf T}Wu$.
The map $\Pi$ in Eq.~\eqref{eq:reproj_lifted} is the coordinate projection $\pi_C$ obtained with the singular weight
\begin{equation*}
C = \begin{bmatrix} I_n & 0_{n\times d} \\ 0_{d\times n} & 0_{d\times d} \end{bmatrix},
\end{equation*}
see Prop.~6 of Ref.~\onlinecite{vangoorReprojectionMethodsKoopmanBased2023}.
A general closest-point projection gives the reprojected recursion
\begin{equation}
\hat{x}_{k+1}^{W} = B\,\pi_W\!\left(K\bar{\psi}(\hat{x}_k^{W})\right),
\label{eq:reproj_general}
\end{equation}
which reduces to Eq.~\eqref{eq:pred_reproj} for $W=C$, since $B\pi_C(z)=Bz$.
A geometric projection based on a maximum-likelihood argument is obtained with $W=\Sigma^{-1}$, where $\Sigma$ is the covariance of the lifted one-step residual $K\bar{\psi}(x)-\bar{\psi}(F(x))$\cite{vangoorReprojectionMethodsKoopmanBased2023}.
In contrast to the coordinate projection, a general $\pi_W$ requires only that the dictionary be injective, and not that the state be included in it, in which case $B$ is replaced by the inverse of the dictionary on $\mathcal{M}_{\bar{\psi}}$\cite{vangoorReprojectionMethodsKoopmanBased2023}.

For a general $\pi_W$ with nonsingular $W$, the minimization in Eq.~\eqref{eq:closest_point} depends on all components of $K\bar{\psi}(x)$, so the lower block row $K_{\psi\bullet}$ enters the prediction.
With the coordinate projection it does not, and the regression agrees: $K=\bar{\Psi}_Y\bar{\Psi}_X^{\dagger}$ minimizes the weighted residual $\sum_{m=1}^{M}\|\bar{\psi}(y_m)-K\bar{\psi}(x_m)\|_W^2$ for every symmetric positive semi-definite $W$ (Prop.~8 of Ref.~\onlinecite{vangoorReprojectionMethodsKoopmanBased2023}), and for $W=C$ this residual is $\|Y-BK\bar{\Psi}_X\|_F^2$, which does not depend on the lower block row.

The derivation of Eq.~\eqref{eq:protocol_divergence} applies to a general closest-point projection.
Since $\pi_W$ maps onto $\mathcal{M}_{\bar{\psi}}$, the recursion in Eq.~\eqref{eq:reproj_general} satisfies $\bar{\psi}(\hat{x}_{k+1}^{W})=\pi_W(K\bar{\psi}(\hat{x}_k^{W}))$, and $r$ is replaced by
\begin{equation*}
r_W(x) \coloneqq K\bar{\psi}(x) - \pi_W\!\left(K\bar{\psi}(x)\right),
\end{equation*}
which gives
\begin{equation}
\hat{x}_k^{\mathrm{lin}} - \hat{x}_k^{W} = \sum_{j=0}^{k-1} BK^{k-1-j}\,r_W(\hat{x}_j^{W}).
\label{eq:protocol_divergence_W}
\end{equation}
In contrast to $r$, the state block of $r_W$ does not vanish in general, so the protocols already differ at the first step.
The surrogate map $x\mapsto B\pi_W(K\bar{\psi}(x))$ of Eq.~\eqref{eq:reproj_general} is also nonlinear, so the spectral caveats of Sec.~\ref{sec:koopman_prediction} apply to it as well.

\subsection{Derivation of the protocol divergence}
\label{app:divergence}

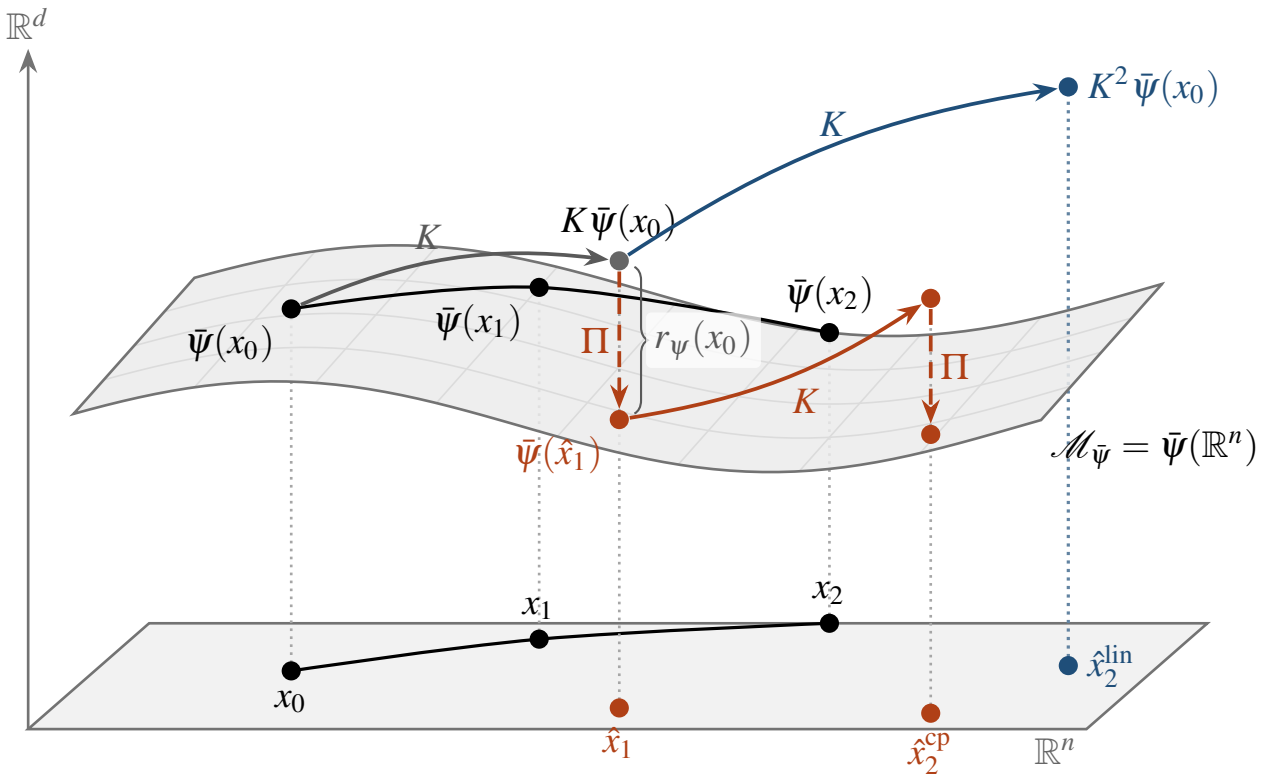
\begin{figure}[t]
\centering
\begin{tikzpicture}[
  font=\footnotesize,
  >={Stealth[length=1.6mm,width=1.2mm]},
  declare function={
    h(\u,\v) = 2.0 + 0.30*sin(55*\u) + 0.2*\v;  
    sx(\u,\v) = \u + 0.8*\v;                       
    sy(\u,\v) = 0.7*\v;
  },
  pt/.style={circle, inner sep=0pt, minimum size=3.6pt},
  tru/.style={pt, fill=black},
  mpS/.style={pt, fill=mpcol},
  rpS/.style={pt, fill=rpcol},
  shS/.style={pt, fill=black!60},
  lab/.style={font=\scriptsize, inner sep=1.5pt},
  drop/.style={black!35, densely dotted, line width=0.5pt},
]
\newcommand{\Pl}[2]{({sx(#1,#2)},{sy(#1,#2)})}
\newcommand{\Lf}[3]{({sx(#1,#2)},{sy(#1,#2)+h(#1,#2)+#3})}
\def\ua{0.3}\def\ub{6.7}
\newcommand{\sheet}{%
  plot[domain=\ua:\ub, samples=60, variable=\u] ({sx(\u,0)},{sy(\u,0)+h(\u,0)})
  -- plot[domain=0:1, samples=8, variable=\v] ({sx(\ub,\v)},{sy(\ub,\v)+h(\ub,\v)})
  -- plot[domain=\ub:\ua, samples=60, variable=\u] ({sx(\u,1)},{sy(\u,1)+h(\u,1)})
  -- plot[domain=1:0, samples=8, variable=\v] ({sx(\ua,\v)},{sy(\ua,\v)+h(\ua,\v)}) -- cycle}

\def\xa{1.3}\def\ya{0.55}
\def\xb{2.7}\def\yb{0.85}
\def\xc{4.5}\def\yc{1.0}
\def\pb{3.75}\def\qb{0.20}
\def\pc{5.85}\def\qc{0.15}
\def\lc{6.4}\def\mc{0.60}
\def\ob{1.05}\def\occ{0.9}\def\olc{1.75}

\fill[black!5] \Pl{0}{0} -- \Pl{7}{0} -- \Pl{7}{1} -- \Pl{0}{1} -- cycle;
\draw[black!55, line width=0.5pt] \Pl{0}{0} -- \Pl{7}{0} -- \Pl{7}{1} -- \Pl{0}{1} -- cycle;
\node[lab, text=black!60, anchor=north east] at \Pl{7}{0} {$\mathbb{R}^{n}$};
\draw[->, black!55, line width=0.5pt] \Pl{0}{0} -- (0,4.5) node[lab, text=black!60, anchor=south] {$\mathbb{R}^{d}$};

\draw[black, line width=0.6pt] plot[smooth, tension=0.6] coordinates {\Pl{\xa}{\ya} \Pl{\xb}{\yb} \Pl{\xc}{\yc}};

\foreach \u/\v in {\xa/\ya,\xb/\yb,\xc/\yc} \draw[drop] \Pl{\u}{\v} -- \Lf{\u}{\v}{0};
\draw[drop] \Pl{\pb}{\qb} -- \Lf{\pb}{\qb}{0};
\draw[drop] \Pl{\pc}{\qc} -- \Lf{\pc}{\qc}{0};
\draw[mpcol!70, densely dotted, line width=0.6pt] \Pl{\lc}{\mc} -- \Lf{\lc}{\mc}{0};

\fill[black!8, opacity=0.85] \sheet;
\foreach \vv in {0.25,0.5,0.75}
  \draw[black!14, line width=0.3pt] plot[domain=\ua:\ub, samples=60, variable=\u] ({sx(\u,\vv)},{sy(\u,\vv)+h(\u,\vv)});
\foreach \uu in {1.1,1.9,...,6}
  \draw[black!14, line width=0.3pt] plot[domain=0:1, samples=8, variable=\v] ({sx(\uu,\v)},{sy(\uu,\v)+h(\uu,\v)});
\draw[black!55, line width=0.5pt] \sheet;
\node[lab, anchor=north west] at \Lf{\ub}{0}{0} {$\mathcal{M}_{\bar{\psi}}=\bar{\psi}(\mathbb{R}^{n})$};

\draw[drop] \Lf{\pb}{\qb}{0} -- \Lf{\pb}{\qb}{\ob};
\draw[drop] \Lf{\pc}{\qc}{0} -- \Lf{\pc}{\qc}{\occ};
\draw[mpcol!70, densely dotted, line width=0.6pt] \Lf{\lc}{\mc}{0} -- \Lf{\lc}{\mc}{\olc};

\draw[black, line width=0.6pt] plot[smooth, tension=0.6] coordinates {\Lf{\xa}{\ya}{0} \Lf{\xb}{\yb}{0} \Lf{\xc}{\yc}{0}};
\node[tru] (x0) at \Pl{\xa}{\ya} {};  \node[tru] (z0) at \Lf{\xa}{\ya}{0} {};
\node[tru] (x1) at \Pl{\xb}{\yb} {};  \node[tru] (t1) at \Lf{\xb}{\yb}{0} {};
\node[tru] (x2) at \Pl{\xc}{\yc} {};  \node[tru] (t2) at \Lf{\xc}{\yc}{0} {};
\node[lab, anchor=north] at (x0.south) {$x_0$};
\node[lab, anchor=south] at (x1.north) {$x_1$};
\node[lab, anchor=south] at (x2.north) {$x_2$};
\node[lab, anchor=north east] at (z0.south west) {$\bar{\psi}(x_0)$};
\node[lab, anchor=north east] at (t1.south west) {$\bar{\psi}(x_1)$};
\node[lab, anchor=south] at (t2.north) {$\bar{\psi}(x_2)$};

\node[shS] (k1) at \Lf{\pb}{\qb}{\ob} {};
\node[rpS] (l1) at \Lf{\pb}{\qb}{0} {};
\node[rpS] (s1) at \Pl{\pb}{\qb} {};
\draw[->, black!65, line width=0.7pt] (z0) to[bend left=15] node[lab, above left] {$K$} (k1);
\draw[->, rpcol, densely dashed, line width=0.7pt] (k1) -- node[lab, left] {$\Pi$} (l1);
\draw[decorate, decoration={brace, amplitude=2.5pt}, black!65]
  ($(k1)+(0.1,-0.04)$) -- node[lab, right=2pt, fill=white, fill opacity=0.75, text opacity=1, rounded corners=1pt] {$r_{\psi}(x_0)$} ($(l1)+(0.1,0.04)$);
\node[lab, anchor=south] at (k1.north) {$K\bar{\psi}(x_0)$};
\node[lab, anchor=north east, text=rpcol] at (l1.south west) {$\bar{\psi}(\hat{x}_1)$};
\node[lab, anchor=north, text=rpcol] at (s1.south) {$\hat{x}_1$};

\node[rpS] (k2) at \Lf{\pc}{\qc}{\occ} {};
\node[rpS] (l2) at \Lf{\pc}{\qc}{0} {};
\node[rpS] (s2) at \Pl{\pc}{\qc} {};
\draw[->, rpcol, line width=0.7pt] (l1) to[bend right=12] node[lab, below right] {$K$} (k2);
\draw[->, rpcol, densely dashed, line width=0.7pt] (k2) -- node[lab, right] {$\Pi$} (l2);
\node[lab, anchor=north, text=rpcol] at (s2.south) {$\hat{x}_2^{\mathrm{cp}}$};

\node[mpS] (k2l) at \Lf{\lc}{\mc}{\olc} {};
\node[mpS] (s2l) at \Pl{\lc}{\mc} {};
\draw[->, mpcol, line width=0.7pt] (k1) to[bend left=12] node[lab, above] {$K$} (k2l);
\node[lab, anchor=west, text=mpcol] at (k2l.east) {$K^{2}\bar{\psi}(x_0)$};
\node[lab, anchor=west, text=mpcol] at (s2l.east) {$\hat{x}_2^{\mathrm{lin}}$};
\end{tikzpicture}
\caption{Geometry of the two prediction protocols for a state-inclusive dictionary, adapted from Fig.~2 of Ref.~\onlinecite{vangoorReprojectionMethodsKoopmanBased2023}.
The state space $\mathbb{R}^{n}$ (lower plane) is lifted by $\bar{\psi}$ onto the manifold $\mathcal{M}_{\bar{\psi}}$, and the vertical axis carries the nonlinear observables.
Black: a true trajectory and its lift.
The first step $K\bar{\psi}(x_0)$ (gray) is shared by both protocols and leaves $\mathcal{M}_{\bar{\psi}}$ by the residual $r_\psi(x_0)$ of Eq.~\eqref{eq:consistency_residual}.
Coordinate reprojection (orange) returns to $\mathcal{M}_{\bar{\psi}}$ by the vertical projection $\Pi$ after every step, while matrix power (blue) keeps propagating off it; dotted lines are the readouts $B$.}
\label{fig:reproj_geometry}
\end{figure}

Let $\hat{z}_k\coloneqq K^{k}\bar{\psi}(x_0)$ denote the lifted matrix-power prediction, so that $\hat{x}_k^{\mathrm{lin}}=B\hat{z}_k$.
The lifted discrepancy $e_k\coloneqq\hat{z}_k-\bar{\psi}(\hat{x}_k^{\mathrm{cp}})$ satisfies $e_0=0$ and
\begin{equation*}
\begin{aligned}
e_{k+1} &= K\hat{z}_k - \bar{\psi}(\hat{F}(\hat{x}_k^{\mathrm{cp}})) \\
&= Ke_k + r(\hat{x}_k^{\mathrm{cp}}),
\end{aligned}
\end{equation*}
and therefore Eq.~\eqref{eq:protocol_divergence}, in which the term $j=k-1$ drops out because $Br=0$.
Figure~\ref{fig:reproj_geometry} shows the first two steps in the lifted space: since $Br=0$, the residual $r$ is the vertical distance from the lifted prediction to the manifold $\mathcal{M}_{\bar{\psi}}$, and $Be_2=BKr(x_0)$ gives $\hat{x}_2^{\mathrm{lin}}-\hat{x}_2^{\mathrm{cp}}=K_{x\psi}\,r_\psi(x_0)$.

\subsection{Collapse of the closure regularizer}
\label{app:collapse}

The regularizer $\mathcal{L}_\psi$ of Eq.~\eqref{eq:loss_terms} admits trivial minimizers.
Including fixed coordinate and constant functions in the dictionary excludes the trivial solution $\bar{\psi}_\theta\equiv 0$\cite{liExtendedDynamicMode2017,teraoExtendedDynamicMode2021}, but it does not prevent the trainable part from collapsing.
If all learned elements of $\psi_\theta$ are constant, then $\psi_\theta(y_m)=\psi_\theta(x_m)$ for every pair, so $\mathcal{L}_\psi=0$ with $K_{\psi x}=0$ and $K_{\psi\psi}=I$, and the same holds for the normalized measure in Eq.~\eqref{eq:closure_residual}.
The centered residual in Eq.~\eqref{eq:centered_closure} excludes the row of the constant element from both norms, since it is reproduced exactly by $K$ and has zero centered norm.
If all learned elements are constant, Eq.~\eqref{eq:centered_closure} is undefined rather than zero, so the degenerate case is detected instead of being scored as perfect closure.

\subsection{Relation to lifted linear identification}

A related, but distinct, route from a lifted linear model to a nonlinear state-space model is taken in Ref.~\onlinecite{mauroyLinearIdentificationNonlinear2016}.
There, the Koopman matrix is identified from snapshot pairs on a monomial basis, the infinitesimal generator is estimated through the matrix logarithm of this matrix, and the polynomial vector field is recovered from the generator by linear least squares.
Because the matrix logarithm mixes all entries of the identified matrix, the resulting vector field depends on the entire lifted linear model.
Coordinate reprojection, in contrast, retains only the state rows of $K$.

\subsection{Multi-step objectives}

Training is also frequently performed with multi-step rollouts.
For multi-step losses, the data consist of trajectory segments $x_0^{(i)},\ldots,x_L^{(i)}$, $i=1,\ldots,S$.
With coordinate reprojection in the rollout, the optimization problem becomes
\begin{equation}
\min_{\theta,C'} \, \sum_{i=1}^{S}\sum_{k=1}^{L} \left\|x_k^{(i)} - \hat{F}_{\theta,C'}^{\circ k}(x_0^{(i)})\right\|_2^2,
\label{eq:multistep_reproj_loss}
\end{equation}
where
\begin{equation*}
\hat{F}_{\theta,C'}(x) = C'\bar{\psi}_\theta(x).
\end{equation*}
This is a nonlinear least-squares problem for a recurrent neural surrogate of $F$, trained by backpropagation through time.
The lower block row of $K$ does not appear at all, and the only remnant of the Koopman matrix is $C'=BK$.
By contrast, a multi-step objective that is consistent with the linear Koopman evolution penalizes the lifted matrix-power predictions,
\begin{equation}
\min_{\theta,K} \, \sum_{i=1}^{S}\sum_{k=1}^{L} \left\|\bar{\psi}_\theta(x_k^{(i)}) - K^{k}\bar{\psi}_\theta(x_0^{(i)})\right\|_2^2,
\label{eq:multistep_koopman_loss}
\end{equation}
in which every block of $K$ contributes to the loss, as in multi-step Koopman autoencoders\cite{luschDeepLearningUniversal2018}.
All experiments in this work use the one-step closure loss of Eq.~\eqref{eq:closure_loss}.

\subsection{Multistable dynamics and exact closure}
\label{app:multistability}

Every fixed point $x^\star$ of $F$ satisfies $K\bar{\psi}(x^\star)=\bar{\psi}(x^\star)$, so all lifted fixed points lie in the eigenspace $E_1$ of $K$ associated with the eigenvalue one.
Linear algebra alone therefore does not exclude multistability, since $E_1$ may have dimension larger than one and intersect $\mathcal{M}_{\bar{\psi}}$ at several points.
The obstruction instead follows from continuity, as for continuous-time linear immersions \cite{liu2025properties}, which must hold at all times $t\geq0$ and allow countably many $\omega$-limit sets; 
here closure is required only at the sampling step, and restricting to fixed points lets the limit $K_\infty$ give a short proof.
Assume that $\bar{\psi}$ is continuous, that $\mathcal{X}$ is connected, and that every trajectory in $\mathcal{X}$ converges to one of finitely many fixed points of $F$.
The subspace $\mathcal{S}\coloneqq\operatorname{span}\{\bar{\psi}(x):x\in\mathcal{X}\}$ is invariant under $K$, since $K\bar{\psi}(x)=\bar{\psi}(F(x))$.
Because $K^{k}\bar{\psi}(x_0)=\bar{\psi}(x_k)$ converges for every $x_0\in\mathcal{X}$, $K^{k}$ converges on $\mathcal{S}$ to a linear map $K_\infty$.
The asymptotic state $\lim_{k\rightarrow\infty}x_k=BK_\infty\bar{\psi}(x_0)$ is therefore a continuous function of $x_0$ that takes values in a finite set, and it is constant on the connected set $\mathcal{X}$.
Since every fixed point is its own limit, $F$ has exactly one fixed point.
In other words, the limit of a linear system depends linearly, and hence continuously, on its initial condition, whereas the limit of a multistable system is discontinuous across the boundaries of the basins of attraction.
The damped, unforced Duffing oscillator on $\mathbb{R}^2$ satisfies these assumptions and therefore admits no exactly closed, continuous, state-inclusive dictionary, the discrete-time counterpart of Example 8 of Ref.~\onlinecite{liu2025properties}.
This is consistent with the observation that matrix-power predictions of this system with a learned dictionary are accurate over finite horizons \cite{teraoExtendedDynamicMode2021,ricardoconstante-amores2024enhancing} while the averaged eigenfunction error remains large \cite{teraoExtendedDynamicMode2021}.
The eigenfunction associated with the eigenvalue one that indicates the basins of attraction, used for basin classification\cite{teraoExtendedDynamicMode2021}, is discontinuous and can therefore only be approximated by a continuous dictionary, and in non-degenerate systems the smooth non-constant eigenfunctions defined on the basin of a stable fixed point blow up at its boundary \cite{haller2026blowup}.
The obstruction disappears if any assumption is relaxed: on a disconnected domain, such as a union of basins that excludes their boundaries; with discontinuous observables, such as the indicator functions of the basins, which are Koopman eigenfunctions with eigenvalue one; or when some trajectories do not converge \cite{arathoon2023koopman}.
The argument carries over to the decoder read-out, Eq.~\eqref{eq:pred_decoder}, when $\psi$ is continuous and injective: the limit of $\psi(x_k)$ is again continuous in $x_0$ and takes finitely many values, which are distinct because $\psi$ is injective.

\section{Spectral Diagnostics}
\label{app:spectral}

This appendix collects the spectral diagnostics that complement the prediction and closure metrics of the main text: residuals of individual eigenpairs of $K$, the principal eigenvalues at stable equilibria, and the corresponding results.

\subsection{Eigenpair residuals}

Each function $\varphi_j=w_j^{*}\psi$ of Eq.~\eqref{eq:kmd_prediction} satisfies
\begin{equation}
\varphi_j(F(x))-\lambda_j\varphi_j(x) = w_j^{*}\left(\psi(F(x))-K\psi(x)\right),
\label{eq:eigenfunction_residual}
\end{equation}
so its eigenfunction residual is a projection of the closure residual in Eq.~\eqref{eq:closure_residual}, and $\varphi_j$ is an exact Koopman eigenfunction when the closure is exact \cite{williams2015data}.

The residual in Eq.~\eqref{eq:eigenfunction_residual} provides a diagnostic of each eigenpair that is independent of prediction accuracy.
For example, Ref.~\onlinecite{teraoExtendedDynamicMode2021} measures it by the normalized eigenfunction error
\begin{equation}
E_j \coloneqq \frac{\left\|\varphi_j\circ F-\lambda_j\varphi_j\right\|_{L_2(\mu)}}{\left\|\varphi_j\right\|_{L_2(\mu)}},
\label{eq:eigenfunction_error}
\end{equation}
estimated with $\mu$ uniform on the domain of initial conditions by quadrature on a uniform grid with $F$ integrated numerically.
The two quantities can differ markedly: for the damped Duffing oscillator, Ref.~\onlinecite{teraoExtendedDynamicMode2021} reports trajectory reconstruction errors below $10^{-2}$ together with an eigenfunction error, averaged over all eigenpairs, close to $0.9$.
Accurate matrix-power predictions therefore do not by themselves imply accurate eigenfunctions.

\subsection{Principal eigenvalues at stable equilibria}
\label{app:principal}

The spectra of the two models can be compared concretely at the equilibria of the true system.
Let $F$ be the flow map, with time step $\Delta t$, of a continuous-time system $\dot{x}=F_{\mathrm{c}}(x)$ with $F_{\mathrm{c}}\in C^2$, and let $x^\star$ be an equilibrium whose Jacobian $J=DF_{\mathrm{c}}(x^\star)$ has $n$ distinct eigenvalues $\nu_1,\ldots,\nu_n$ with strictly negative real parts.
If $x^\star$ is globally asymptotically stable in a connected, compact, forward-invariant set $\mathcal{X}$, the Koopman semigroup admits $n$ eigenfunctions in $C^1(\mathcal{X})$ with the eigenvalues $\nu_1,\ldots,\nu_n$ and with nonvanishing gradients at $x^\star$ (Prop.~2 of Ref.~\onlinecite{mauroyGlobalStabilityAnalysis2016}).
For the flow map, these functions are eigenfunctions of $\mathcal{K}$ with the eigenvalues $e^{\nu_i\Delta t}$, which are the eigenvalues of $DF(x^\star)=e^{J\Delta t}$.
The result requires $x^\star$ to be globally stable in $\mathcal{X}$ and does not apply when $\mathcal{X}$ contains an unstable equilibrium, at which these eigenfunctions are not continuously differentiable.

For multistable systems, the comparison must therefore be performed on forward-invariant subsets of the individual basins of attraction. 
Our sampled regions do not meet these conditions: the planar boxes are not forward-invariant, since single-well Duffing trajectories starting at $(2,2)$ leave the box at once, and the double-well box contains both basins, so the comparison below is indicative. 
It is also a weak test of a Koopman model, since the principal eigenvalues depend only on the linearization at $x^\star$; what is specific to a Koopman model are the eigenfunctions, global coordinates in which the dynamics is linear \cite{mauroyGlobalStabilityAnalysis2016}.

A matrix-power model that approximates a Koopman-invariant subspace containing these eigenfunctions should reproduce the eigenvalues $e^{\nu_i\Delta t}$ in its spectrum.
A reprojected model reproduces them, if at all, through the Jacobian in Eq.~\eqref{eq:surrogate_jacobian} at the fixed point of $\hat{F}$ near $x^\star$, whose eigenvalues approach those of $DF(x^\star)=e^{J\Delta t}$ when $\hat{F}$ approximates $F$ to first order there.

\subsection{Metrics}

For each eigenpair $(\lambda_j,\varphi_j)$ of $K$, with $\varphi_j$ normalized to unit RMS, we compute the residual of Eq.~\eqref{eq:eigenfunction_residual} on held-out snapshot pairs, the test pairs of the training window, which is the residual of ResDMD \cite{colbrookResidualDynamicMode2023}.
For the systems with known equilibria, we also report the distance $|\lambda-e^{\nu\Delta t}|$ in the complex plane between each principal Koopman eigenvalue $e^{\nu\Delta t}$ of App.~\ref{app:principal} and the nearest eigenvalue of $K$.
For the Duffing equilibria, we report the same distance for the Jacobian $D\hat{F}$, Eq.~\eqref{eq:surrogate_jacobian}, at the fixed point of $\hat{F}$ near $x^\star$, taking the worse of the two wells for the double-well.
The double-well models are fitted on both basins of attraction, whereas App.~\ref{app:principal} guarantees these eigenvalues only within one basin and the smooth principal eigenfunctions of each well blow up at the basin boundary \cite{haller2026blowup}, so the double-well distances are indicative.
The target exponents are $\nu=-0.25\pm0.968i$ for the single-well Duffing oscillator, $\nu=-0.25\pm1.392i$ at $x=\pm1$ for the double-well oscillator, and, for the Van der Pol oscillator, the frequency $2\pi/T$ and Floquet exponent of the limit cycle.

\subsection{Results}

Table~\ref{tab:spectral_principal} reports the distances to the principal eigenvalues.
These eigenvalues of $K$ lie at distances from \spPrincipalKMPMin\ to \spPrincipalKRPMax\ from the principal eigenvalues of the Duffing equilibria, whereas the Jacobian of the reprojected surrogate reproduces them more closely for every dictionary, at distances from \spPrincipalJacRPMin\ to \spPrincipalJacMPMax.
Near the equilibrium, the linearization of $\hat{F}$ is the more accurate spectral model although $K$ is the Koopman approximation.
Figure~\ref{fig:spectra} shows the spectra of the models selected for matrix power, and Figs.~\ref{fig:spectral_dw} and~\ref{fig:spectral_vdp} of the supplementary material show both selections of the double-well and Van der Pol models.

\begin{table*}[tp]
\caption{Distance $|\lambda-e^{\nu\Delta t}|$ between each principal Koopman eigenvalue and the nearest eigenvalue of $K$, and, for the Duffing equilibria, the nearest eigenvalue of the Jacobian $D\hat{F}$ of the reprojected surrogate at its fixed point, Eq.~\eqref{eq:surrogate_jacobian}, for the configurations selected for matrix-power prediction (MP) and reprojection (RP), median over seeds; $\nu^\star$: linearization at the stable equilibria. 
$i\omega_0$ and $\lambda_F$: frequency and Floquet exponent of the Van der Pol limit cycle, indicative, since the sampled regions are not forward-invariant (App.~\ref{app:principal}).}
\label{tab:spectral_principal}
\centering
\footnotesize
\begin{tabular}{llrrrrrrrrrr}
\toprule
 & & \multicolumn{2}{c}{Gaussian} & \multicolumn{2}{c}{Hermite} & \multicolumn{2}{c}{TPS} & \multicolumn{2}{c}{MLP} & \multicolumn{2}{c}{MixFunn} \\
\cmidrule(lr){3-4}\cmidrule(lr){5-6}\cmidrule(lr){7-8}\cmidrule(lr){9-10}\cmidrule(lr){11-12}
System & & $K$ & $D\hat{F}$ & $K$ & $D\hat{F}$ & $K$ & $D\hat{F}$ & $K$ & $D\hat{F}$ & $K$ & $D\hat{F}$ \\
\midrule
\multirow{2}{*}{Duffing SW, $\nu^\star$} & MP & 0.034 & 0.0020 & 0.067 & 0.0074 & 0.041 & 0.018 & 0.026 & 0.00096 & 0.033 & 0.0041 \\
 & RP & 0.051 & 0.00054 & 0.067 & 0.0074 & 0.039 & 0.017 & 0.026 & 0.00096 & 0.033 & 0.0041 \\
\addlinespace
\multirow{2}{*}{Duffing DW, $\nu^\star$} & MP & 0.098 & 0.0030 & 0.052 & 0.011 & 0.10 & 0.096 & 0.12 & 0.0031 & 0.12 & 0.0023 \\
 & RP & 0.099 & 0.0030 & 0.052 & 0.011 & 0.10 & 0.089 & 0.062 & 0.0029 & 0.13 & 0.0040 \\
\addlinespace
\multirow{2}{*}{Van der Pol, $i\omega_0$} & MP & 0.0071 & -- & 0.016 & -- & 0.010 & -- & 0.0074 & -- & 0.0059 & -- \\
 & RP & 0.0048 & -- & 0.015 & -- & 0.010 & -- & 0.0063 & -- & 0.0053 & -- \\
\addlinespace
\multirow{2}{*}{Van der Pol, $\lambda_F$} & MP & 0.043 & -- & 0.022 & -- & 0.050 & -- & 0.010 & -- & 0.015 & -- \\
 & RP & 0.022 & -- & 0.018 & -- & 0.050 & -- & 0.035 & -- & 0.026 & -- \\
\bottomrule
\end{tabular}

\end{table*}

\section{Experimental Details}
\label{app:details}

\subsection{Systems}
\label{app:systems}

The five ordinary differential equations are
\begin{equation*}
\begin{aligned}
\text{Van der Pol:}\ \ & \ddot{x}-\mu(1-x^2)\dot{x}+x=0,\\
\text{Duffing:}\ \ & \ddot{x}+\delta\dot{x}+\alpha x+x^3=0,\\
\text{Lorenz-63:}\ \ & \dot{x}=\sigma(y-x),\ \dot{y}=x(\rho-z)-y,\ \dot{z}=xy-\beta z,\\
\text{R\"ossler:}\ \ & \dot{x}=-y-z,\ \dot{y}=x+ay,\ \dot{z}=b+z(x-c),\\
\text{Thomas:}\ \ & \dot{x}=\sin y-bx,\ \dot{y}=\sin z-by,\ \dot{z}=\sin x-bz,
\end{aligned}
\end{equation*}
and the Kuramoto--Sivashinsky equation,
\begin{equation}
u_t+4u_{zzzz}+\alpha\left(u_{zz}+uu_z\right)=0, \qquad z\in[0,2\pi),
\label{eq:ks}
\end{equation}
with periodic boundary conditions.
The parameters are $\delta=0.5$ with $\alpha=1$ (single well) and $\alpha=-1$ (double well) for Duffing; $\mu=1$ for Van der Pol; $\sigma=10$, $\rho=28$, and $\beta=8/3$ for Lorenz-63; $a=b=0.2$ and $c=5.7$ for R\"ossler; $b=0.208186$ for Thomas; and $\alpha=16$ ($L=4\pi$ in standard units, pseudospectral discretization on $50$ grid points) for Kuramoto--Sivashinsky.
Compared with Ref.~\onlinecite{liExtendedDynamicMode2017}, we tune every fixed dictionary at the same lifted dimension under the same validation-based selection rule as the learned models, use POD-based radial and quadratic dictionaries for Kuramoto--Sivashinsky rather than spatial derivatives or Fourier modes, and report RMSE pooled over a fixed horizon rather than per-trajectory reconstruction error, so only rankings can be compared directly.
Table~\ref{tab:systems} gives the sampling intervals, windows, horizons and initial conditions.
The selection horizon is the whole window, except for Lorenz-63, where it is $22$ steps, about one Lyapunov time ($\lambda_{\max}=\anLyapLorenz$).

\subsection{Dictionary details}
\label{app:dict_details}

The planar Hermite dictionary uses degree four in each variable (total degree up to eight), and the three-dimensional dictionary uses degree two in each variable with the highest-total-degree product omitted to match $N=26$ (total degree up to five).
The radial dictionaries place $d-1$ centers on training states (by $k$-means for Gaussian RBFs and by $k$-means or uniform random sampling for TPS) with features
\begin{equation}
\phi_i(x)=r_i^2\ln(r_i+\epsilon),\qquad r_i=\|x-c_i\|,
\end{equation}
for TPS ($\epsilon=10^{-4}$) and
\begin{equation}
\phi_i(x)=\exp\!\left(-\frac{\|x-c_i\|^2}{(ch)^2}\right)
\end{equation}
for Gaussian RBFs, where $h$ is the median nearest-neighbor center distance and $c$ is a width factor; nonlinear inputs may be standardized using training statistics while the state-inclusive block keeps the raw state.
For Kuramoto--Sivashinsky, POD-TPS and POD-Gaussian place $50$ $k$-means centers in the leading $r$ POD coefficients (with $r$ tuned on validation data), and POD-Hermite forms $50$ quadratic products from the first $10$ POD coefficients (all $45$ pairs $a_i a_j$ with $1\leq i\leq j\leq 9$ plus $a_i a_{10}$ for $1\leq i\leq 5$).
Learned training stops after $100$ epochs without improvement in one-step validation error or after $1000$ epochs.

\begin{table*}[tp]
\caption{Systems: sampling interval $\Delta t$, trajectory counts (train/validation/test), training window, full generated span (steps) used for long-horizon diagnostics and Table~\ref{tab:generalization}, selection horizon in steps, initial conditions (shared by the training, validation and IID test sets), and transient out-of-distribution (OOD) test set ($125$ test trajectories over $[0,17.5]$, $70$ steps).
For the Van der Pol oscillator, $r=\sqrt{x_0^2+v_0^2}$ and the points are uniform by area.
The trajectories of the chaotic attractors start after a discarded warm-up $t_{\mathrm{warm}}$, and the Kuramoto--Sivashinsky trajectories are transients from the initial field $u(z,0)=a\sin z+b\exp(\cos z)$, with no warm-up.}
\label{tab:systems}
\centering
\footnotesize
\setlength{\tabcolsep}{3.5pt}
\resizebox{\linewidth}{!}{\begin{tabular}{lccccclc}
\toprule
System & $\Delta t$ & Traj. (tr/va/te) & Window & Full span (steps) & Horizon & Initial conditions & Transient OOD test \\
\midrule
Duffing SW & 0.25 & 1000/125/125 & $[0,2.75]$ & $[0,12.5]$ (50) & 11 & $(x_0,v_0)\in[-2,2]^2$ & $3.5\leq\max(|x_0|,|v_0|)\leq4.5$ \\
Duffing DW & 0.25 & 1000/125/125 & $[0,2.75]$ & $[0,12.5]$ (50) & 11 & $(x_0,v_0)\in[-2,2]^2$ & $3.5\leq\max(|x_0|,|v_0|)\leq4.5$ \\
Van der Pol & 0.25 & 1000/125/125 & $[0,2.75]$ & $[0,10]$ (40) & 11 & $0.2\leq r\leq3.5$ & $5.5\leq r\leq6.0$ \\
Lorenz-63 & 0.05 & 1000/125/125 & $[0,2.55]$ & $[0,20]$ (400) & 22 & $[-20,20]^2\times[0,50]$, $t_{\mathrm{warm}}=20$ & -- \\
R\"ossler & 0.05 & 1000/125/125 & $[0,2.55]$ & $[0,60]$ (1200) & 51 & $[-15,15]^2\times[0,30]$, $t_{\mathrm{warm}}=150$ & -- \\
Thomas & 0.1 & 1000/125/125 & $[0,5.1]$ & $[0,200]$ (2000) & 51 & $[-2,4]^3$, $t_{\mathrm{warm}}=400$ & -- \\
KS & $0.5/99\approx0.005$ & 70/15/15 & $[0,0.5]$ & $[0,0.5]$ (99) & 99 & $(a,b)\in[0.8,1.0]\times[0.5,1.0]$ & -- \\
\bottomrule
\end{tabular}}
\end{table*}

\subsection{MixFunn activation bank}

The full bank of each mixed-function feature consists of $\sin z$, $\cos z$, $e^{-\eta|z|}$, $e^{\eta|z|}$, $\sqrt{0.01+\max(z,0)}$, $\ln(0.1+\max(z,0))$, $z$ and $z/(z^2+10^{-4})$, and a reduced bank of $\sin z$, $\cos z$, $e^{-\eta|z|}$ and $z$ is used as an ablation; the offsets regularize the square root, the logarithm and the reciprocal, and the scale $\eta=10^{-4}$, recommended by the developers of MixFunn, limits the initial contribution of the exponentials and stabilizes training.
On the trained models, $\eta|z|$ stays below $\anExpArgMaxPlanarThomas$ on the planar systems and the Thomas attractor and below $\anExpArgMaxKS$ on the Kuramoto--Sivashinsky equation, so that there the two exponentials act as a constant plus a term proportional to $|z|$, and only on the R\"ossler and Lorenz attractors, where it reaches $\anExpArgMaxRossler$ and $\anExpArgMaxLorenz$, are they nonlinear on part of the data.

\subsection{Search spaces}
\label{app:selection}

For the fixed dictionaries, we search the relative ridge $\gamma_{\mathrm{rel}}\in\{0,10^{-14},10^{-12},10^{-10},10^{-8},10^{-6},10^{-4},10^{-2},1\}$, input standardization, center placement for TPS, the width factor $c\in\{0.5,1,2,4,8,16,32\}$ for the Gaussian ($c\in\{0.25,0.5,1,2,4,8\}$ for POD-Gaussian), and the POD rank $r\in\{2,3,4,6,10,16\}$ for the Kuramoto--Sivashinsky radial dictionaries, with $3$ seeds for every randomized configuration.
For the MLP, a first stage samples $24$ configurations of depth $\{2,3,4\}$, width $\{32,64,128,256\}$, activation $\{\tanh,\mathrm{SiLU},\mathrm{ReLU}\}$, learning rate $\{10^{-4},10^{-3}\}$ and $\gamma_{\mathrm{rel}}\in\{10^{-3},10^{-2},10^{-1}\}$.
It includes the default architecture of Ref.~\onlinecite{liExtendedDynamicMode2017} and parameter-matched networks.
For Kuramoto--Sivashinsky, the first stage has only $8$ configurations: the default, the largest network of the grid and six sampled configurations.
For MixFunn, the first stage is the full factorial of learning rate $\{10^{-3},10^{-2}\}$, $\gamma_{\mathrm{rel}}\in\{10^{-3},10^{-2},10^{-1}\}$, bank $\{\text{full},\text{reduced}\}$ and second-order neurons $\{\text{on},\text{off}\}$, i.e.\ also $24$ configurations, except for Kuramoto--Sivashinsky, where only learning rate $10^{-2}$ and $\gamma_{\mathrm{rel}}\in\{10^{-2},10^{-1}\}$ are used ($8$ configurations).
For both learned dictionaries, the architectures of the default, of the parameter-matched networks (MLP only) and of the three best first-stage configurations per protocol are then extended to $\gamma_{\mathrm{rel}}\in\{10^{-8},10^{-6},10^{-5},10^{-4}\}$.
Finally, the three best configurations per protocol are re-run with two additional seeds.

\subsection{Selected configurations}

Tables~\ref{tab:selection_lifted_power} and~\ref{tab:selection_relift} of the supplementary material give the validation RMSE of the configuration selected for every system and dictionary under the rule of Sec.~\ref{sec:selection}.
Under the uniform rule of Sec.~\ref{sec:selection}, which applies both stability criteria to both protocols, \valUniformDiffN\ of the \valUniformCells\ selections change (Table~\ref{tab:selection_uniform} of the supplementary material).
Each changes to a configuration with a validation RMSE \valUniformRatioMin\ to \valUniformRatioMax\ times higher or, for Hermite under matrix power on Thomas, to none.
The validation RMSE of every configuration of every grid is provided with the code.

\subsection{Transient out-of-distribution trajectories}

\begin{figure*}[tp]
\centering
\includegraphics[width=0.32\linewidth]{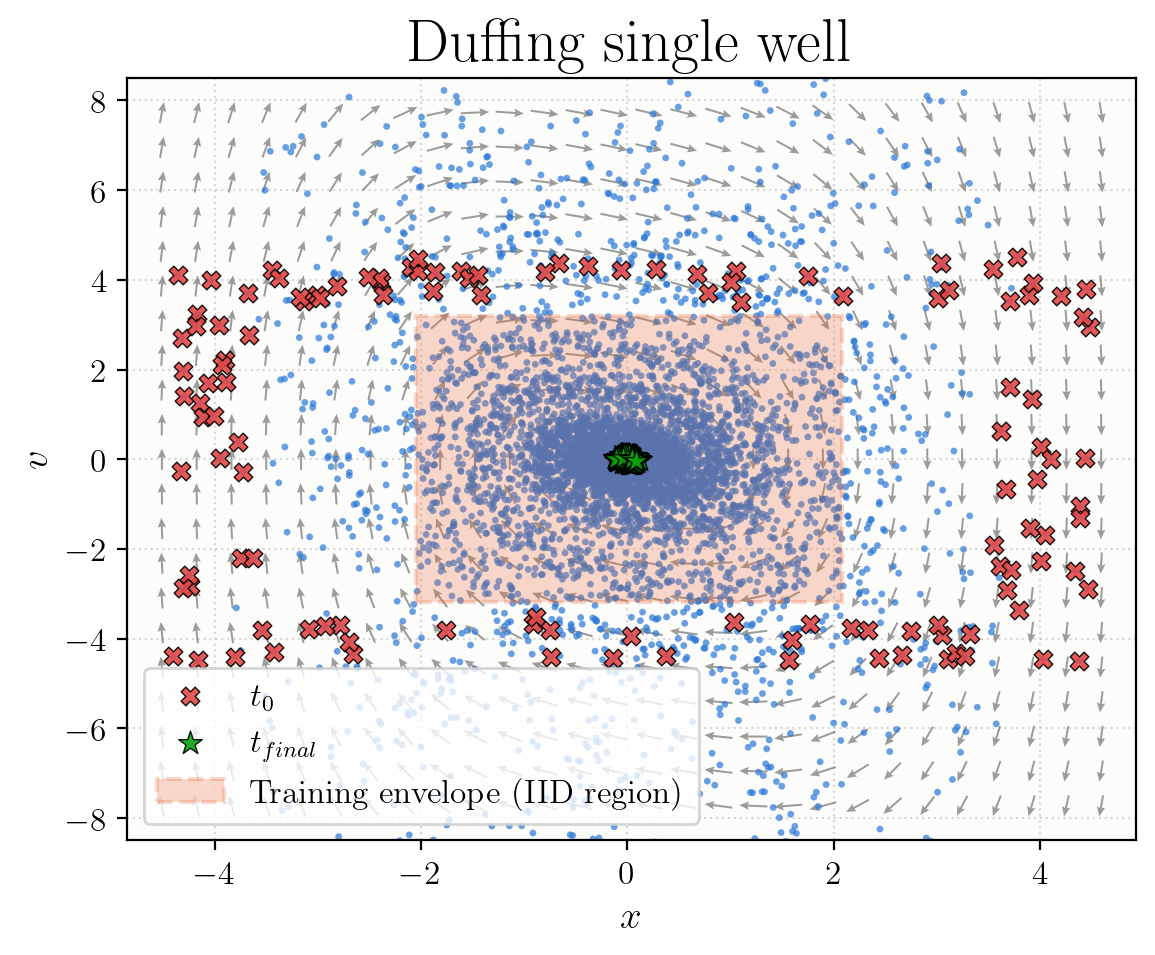}\hfill
\includegraphics[width=0.32\linewidth]{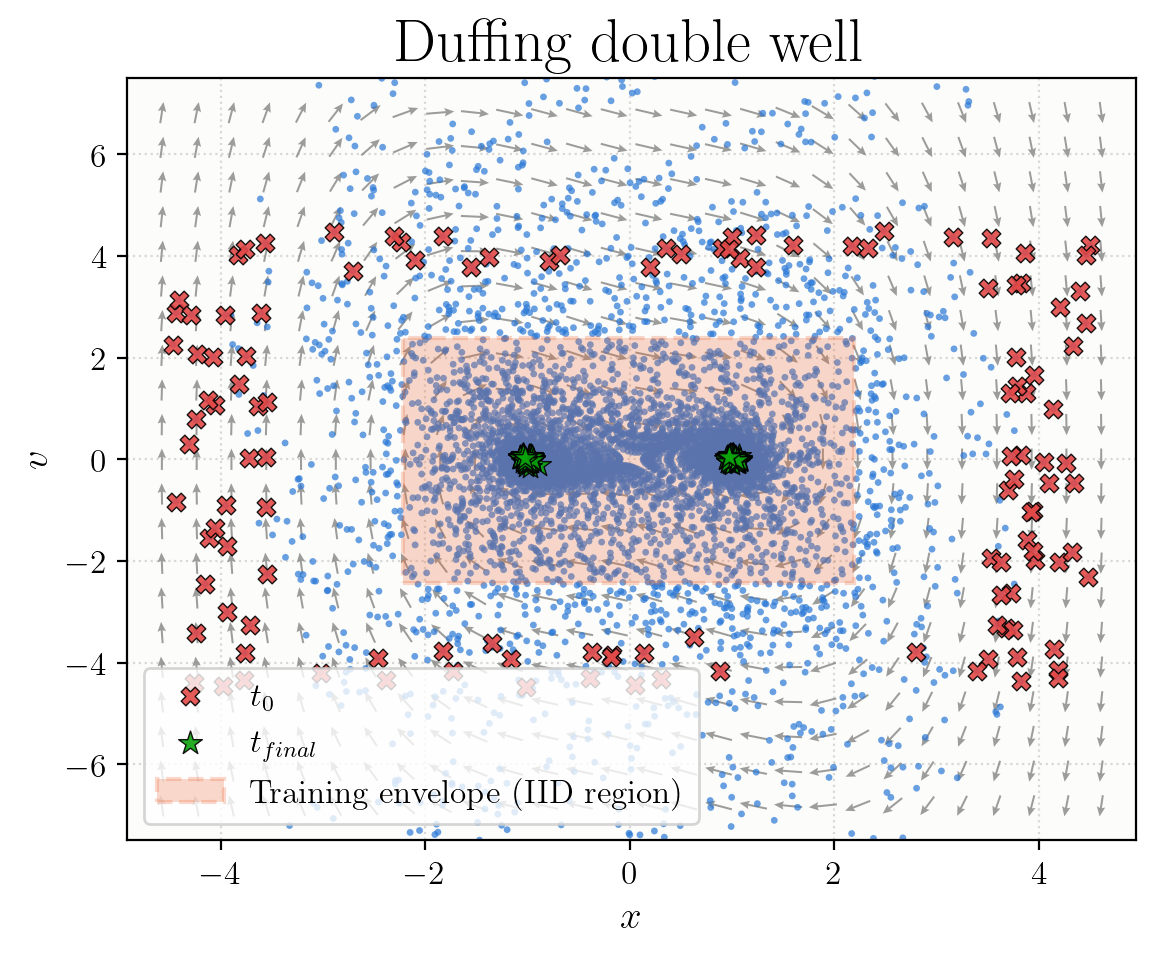}\hfill
\includegraphics[width=0.32\linewidth]{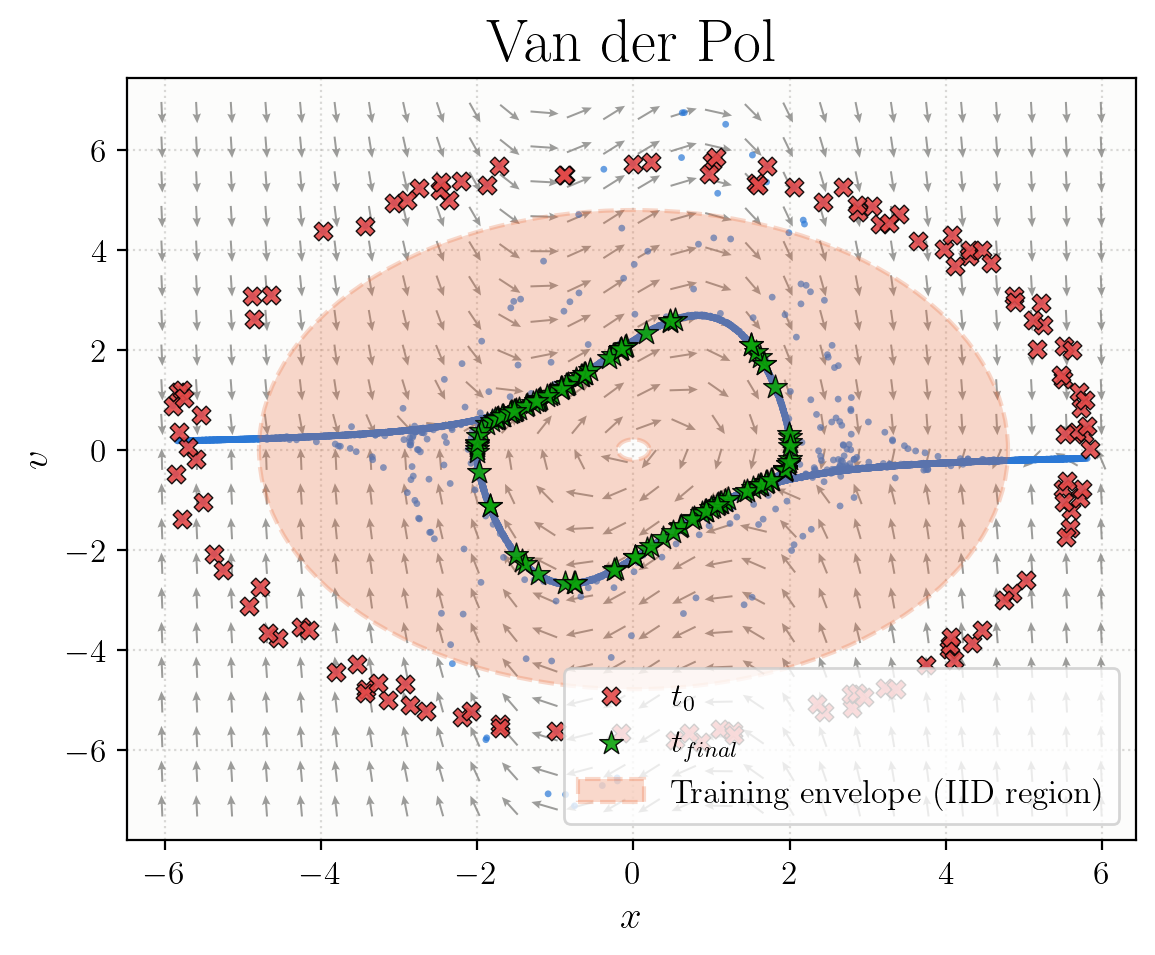}
\caption{Transient out-of-distribution test trajectories of the single-well Duffing (left), double-well Duffing (center) and Van der Pol (right) oscillators, Table~\ref{tab:systems}. The arrows show the direction of the vector field (equal length).}
\label{fig:trans_ood}
\end{figure*}

Figure~\ref{fig:trans_ood} shows the transient out-of-distribution test trajectories of the planar systems.

\section{Diagnostics and Ablation}
\label{app:supp}

\subsection{Diagnostics}
\label{app:diagnostics}

\begin{figure}[!htbp]
\centering
\includegraphics[width=\linewidth]{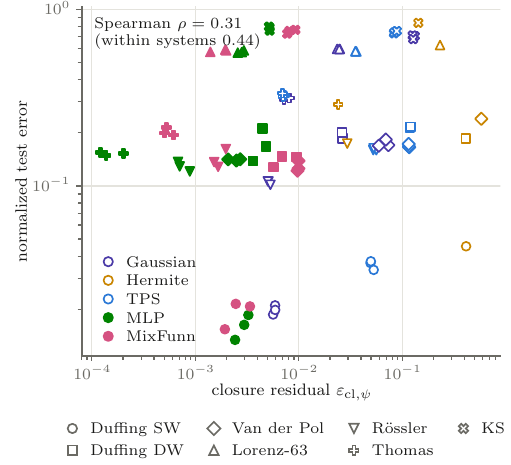}
\caption{Matrix-power test error against the centered closure residual of the nonlinear observables, Eq.~\eqref{eq:centered_closure}, a one-step measure of invariance, on the test pairs, one marker per system, dictionary and seed of the configurations selected for matrix-power prediction; markers and normalization as in Fig.~\ref{fig:measures}.}
\label{fig:measures_mp}
\end{figure}

Tables~\ref{tab:diag_errors} and~\ref{tab:diag_rank} give the one-step diagnostics of Sec.~\ref{sec:res_measures} and the redundancy measures of Sec.~\ref{sec:methods} for the configurations selected for each protocol, and Fig.~\ref{fig:measures_mp} shows the matrix-power counterpart of Fig.~\ref{fig:measures}: the matrix-power test error is only weakly related to the one-step closure residual.

\begin{table*}[tbp]
\caption{One-step state error $\varepsilon_1$ of the surrogate, normalized as in Eq.~\eqref{eq:normalized_error}, and centered closure residual $\varepsilon_{\mathrm{cl},\psi}$ of the nonlinear observables, Eq.~\eqref{eq:centered_closure}, on the test pairs, for the configuration selected for matrix-power prediction (MP) and for reprojection (RP), median over seeds.
For Kuramoto--Sivashinsky, the Gaussian, Hermite and TPS columns are the POD-Gaussian, POD-Hermite and POD-TPS dictionaries; --: no eligible configuration.}
\label{tab:diag_errors}
\centering
\footnotesize
\begin{tabular}{llrrrrrrrrrr}
\toprule
 & & \multicolumn{2}{c}{Gaussian} & \multicolumn{2}{c}{Hermite} & \multicolumn{2}{c}{TPS} & \multicolumn{2}{c}{MLP} & \multicolumn{2}{c}{MixFunn} \\
\cmidrule(lr){3-4}\cmidrule(lr){5-6}\cmidrule(lr){7-8}\cmidrule(lr){9-10}\cmidrule(lr){11-12}
System & & $\varepsilon_1$ & $\varepsilon_{\mathrm{cl},\psi}$ & $\varepsilon_1$ & $\varepsilon_{\mathrm{cl},\psi}$ & $\varepsilon_1$ & $\varepsilon_{\mathrm{cl},\psi}$ & $\varepsilon_1$ & $\varepsilon_{\mathrm{cl},\psi}$ & $\varepsilon_1$ & $\varepsilon_{\mathrm{cl},\psi}$ \\
\midrule
\multirow{2}{*}{Duffing single well} & MP & $0.0011$ & $0.0059$ & $0.0029$ & $0.41$ & $0.016$ & $0.050$ & $0.00082$ & $0.0030$ & $0.00032$ & $0.0025$ \\
 & RP & $0.0011$ & $0.012$ & $0.0029$ & $0.41$ & $0.016$ & $0.050$ & $0.00082$ & $0.0030$ & $0.00032$ & $0.0025$ \\
\addlinespace
\multirow{2}{*}{Duffing double well} & MP & $0.0020$ & $0.026$ & $0.0058$ & $0.41$ & $0.053$ & $0.12$ & $0.0018$ & $0.0045$ & $0.0011$ & $0.0069$ \\
 & RP & $0.0020$ & $0.026$ & $0.0058$ & $0.29$ & $0.031$ & $0.11$ & $0.0012$ & $0.0041$ & $0.00052$ & $0.0048$ \\
\addlinespace
\multirow{2}{*}{Van der Pol} & MP & $0.039$ & $0.069$ & $0.0096$ & $0.58$ & $0.042$ & $0.12$ & $0.00083$ & $0.0025$ & $0.00061$ & $0.0099$ \\
 & RP & $0.0065$ & $0.033$ & $0.0094$ & $0.51$ & $0.042$ & $0.12$ & $0.00081$ & $0.0022$ & $0.00041$ & $0.0048$ \\
\addlinespace
\multirow{2}{*}{Lorenz-63} & MP & $0.035$ & $0.025$ & $0.00035$ & $0.23$ & $0.025$ & $0.035$ & $0.0013$ & $0.0028$ & $0.00056$ & $0.0019$ \\
 & RP & $0.0020$ & $0.0020$ & $0.00041$ & $0.23$ & $0.034$ & $0.034$ & $0.0013$ & $0.0039$ & $0.00030$ & $0.0012$ \\
\addlinespace
\multirow{2}{*}{R\"ossler} & MP & $0.0036$ & $0.0051$ & $0.00051$ & $0.029$ & $0.012$ & $0.053$ & $0.00019$ & $0.00071$ & $0.00010$ & $0.0017$ \\
 & RP & $0.0038$ & $0.0054$ & $0.000015$ & $0.034$ & $0.012$ & $0.092$ & $0.00024$ & $0.00084$ & $0.000045$ & $0.0011$ \\
\addlinespace
\multirow{2}{*}{Thomas} & MP & $0.0050$ & $0.0081$ & $0.011$ & $0.024$ & $0.011$ & $0.0070$ & $0.000049$ & $0.00014$ & $0.000025$ & $0.00053$ \\
 & RP & $0.0040$ & $0.0064$ & -- & -- & $0.39$ & $0.22$ & $0.000049$ & $0.00014$ & $0.000025$ & $0.00053$ \\
\addlinespace
\multirow{2}{*}{Kuramoto--Sivashinsky} & MP & $0.030$ & $0.13$ & $0.0096$ & $0.14$ & $0.018$ & $0.084$ & $0.0015$ & $0.0052$ & $0.0010$ & $0.0081$ \\
 & RP & $0.031$ & $0.13$ & $0.0025$ & $0.13$ & $0.14$ & $0.067$ & $0.00093$ & $0.0044$ & $0.0016$ & $0.017$ \\
\bottomrule
\end{tabular}

\end{table*}

\begin{table*}[tbp]
\caption{Effective rank $r_{\mathrm{eff}}$ of the nonlinear features, out of $22$ ($50$ for Kuramoto--Sivashinsky), and $\log_{10}$ of the condition number $\kappa$ of the correlation-normalized Gram matrix, both on the training features, for the configurations of Table~\ref{tab:diag_errors}, median over seeds.}
\label{tab:diag_rank}
\centering
\footnotesize
\begin{tabular}{llrrrrrrrrrr}
\toprule
 & & \multicolumn{2}{c}{Gaussian} & \multicolumn{2}{c}{Hermite} & \multicolumn{2}{c}{TPS} & \multicolumn{2}{c}{MLP} & \multicolumn{2}{c}{MixFunn} \\
\cmidrule(lr){3-4}\cmidrule(lr){5-6}\cmidrule(lr){7-8}\cmidrule(lr){9-10}\cmidrule(lr){11-12}
System & & $r_{\mathrm{eff}}$ & $\log_{10}\kappa$ & $r_{\mathrm{eff}}$ & $\log_{10}\kappa$ & $r_{\mathrm{eff}}$ & $\log_{10}\kappa$ & $r_{\mathrm{eff}}$ & $\log_{10}\kappa$ & $r_{\mathrm{eff}}$ & $\log_{10}\kappa$ \\
\midrule
\multirow{2}{*}{Duffing single well} & MP & $2.8$ & $13.7$ & $17.0$ & $2.8$ & $5.5$ & $5.8$ & $4.8$ & $8.1$ & $4.0$ & $7.3$ \\
 & RP & $1.5$ & $17.8$ & $18.6$ & $2.5$ & $5.5$ & $5.8$ & $4.8$ & $8.1$ & $4.0$ & $7.3$ \\
\addlinespace
\multirow{2}{*}{Duffing double well} & MP & $3.0$ & $13.3$ & $18.1$ & $2.4$ & $5.8$ & $5.6$ & $4.3$ & $8.7$ & $4.0$ & $8.2$ \\
 & RP & $3.0$ & $13.3$ & $16.2$ & $3.3$ & $5.8$ & $5.6$ & $5.0$ & $7.8$ & $3.9$ & $8.0$ \\
\addlinespace
\multirow{2}{*}{Van der Pol} & MP & $10.2$ & $6.5$ & $15.4$ & $4.1$ & $4.6$ & $6.5$ & $3.8$ & $8.5$ & $5.1$ & $7.1$ \\
 & RP & $4.2$ & $12.0$ & $18.7$ & $1.9$ & $4.6$ & $6.5$ & $4.6$ & $7.7$ & $5.0$ & $7.0$ \\
\addlinespace
\multirow{2}{*}{Lorenz-63} & MP & $8.3$ & $6.5$ & $14.3$ & $6.3$ & $4.9$ & $6.0$ & $3.9$ & $7.4$ & $5.9$ & $7.0$ \\
 & RP & $1.6$ & $17.3$ & $14.3$ & $6.3$ & $4.0$ & $6.9$ & $3.9$ & $7.3$ & $5.3$ & $7.6$ \\
\addlinespace
\multirow{2}{*}{R\"ossler} & MP & $3.5$ & $11.2$ & $13.0$ & $6.2$ & $4.3$ & $6.8$ & $6.8$ & $6.8$ & $7.7$ & $6.6$ \\
 & RP & $3.5$ & $11.2$ & $12.0$ & $5.8$ & $4.5$ & $6.6$ & $5.2$ & $7.1$ & $6.9$ & $6.8$ \\
\addlinespace
\multirow{2}{*}{Thomas} & MP & $7.8$ & $6.7$ & $13.3$ & $3.8$ & $4.4$ & $6.6$ & $5.1$ & $7.8$ & $5.4$ & $7.7$ \\
 & RP & $1.5$ & $15.9$ & -- & -- & $4.4$ & $6.6$ & $5.1$ & $7.8$ & $5.4$ & $7.7$ \\
\addlinespace
\multirow{2}{*}{Kuramoto--Sivashinsky} & MP & $40.5$ & $18.8$ & $40.4$ & $19.4$ & $8.7$ & $18.7$ & $11.9$ & $19.0$ & $7.6$ & $18.4$ \\
 & RP & $40.5$ & $18.8$ & $40.4$ & $19.4$ & $5.5$ & $19.0$ & $11.3$ & $19.5$ & $9.5$ & $18.4$ \\
\bottomrule
\end{tabular}

\end{table*}

\begin{table*}[tbp]
\caption{One-factor ablation of the MixFunn configuration selected for reprojection, retrained for $300$ epochs with three seeds: test RMSE, mean (std) over seeds, under reprojection and matrix power, and its ratio to the selected configuration retrained in the same way ($\times$sel.); $^{*}$: difference larger than the sum of the two standard deviations.
Reduced bank: $\sin z$, $\cos z$, $e^{-\eta|z|}$ and $z$; no exponentials: the full bank without $e^{\pm\eta|z|}$; trig.\ + identity: $\sin z$, $\cos z$ and $z$.
The selected configurations of Lorenz-63 and Kuramoto--Sivashinsky use the reduced bank, and that of Kuramoto--Sivashinsky has no second-order neurons, so their variants restore the full bank instead; the single-well Duffing oscillator is not included.}
\label{tab:ablation}
\centering
\footnotesize
\begin{tabular}{llrrrrr}
\toprule
 & & & \multicolumn{2}{c}{Reprojection} & \multicolumn{2}{c}{Matrix power} \\
\cmidrule(lr){4-5}\cmidrule(lr){6-7}
System & Variant & Params & RMSE & $\times$sel. & RMSE & $\times$sel. \\
\midrule
\multirow{5}{*}{Duffing double well} & selected & 2904 & $0.00159\,(0.00012)$ & -- & $0.132\,(0.019)$ & -- \\
 & reduced bank & 2904 & $0.00197\,(0.00035)$ & $1.24$ & $0.190\,(0.011)$ & $1.43^{*}$ \\
 & no second order & 704 & $0.00235\,(0.00040)$ & $1.48^{*}$ & $0.169\,(0.012)$ & $1.27^{*}$ \\
 & no exponentials & 2904 & $0.00147\,(0.00030)$ & $0.92$ & $0.124\,(0.0022)$ & $0.94$ \\
 & trig.\ + identity & 2904 & $0.00171\,(0.00028)$ & $1.08$ & $0.182\,(0.018)$ & $1.38^{*}$ \\
\addlinespace
\multirow{3}{*}{Van der Pol} & selected & 2904 & $0.00352\,(0.0013)$ & -- & $0.240\,(0.0030)$ & -- \\
 & reduced bank & 2904 & $0.00597\,(0.00048)$ & $1.69^{*}$ & $0.312\,(0.011)$ & $1.30^{*}$ \\
 & no second order & 704 & $0.0114\,(0.0021)$ & $3.25^{*}$ & $0.287\,(0.0075)$ & $1.20^{*}$ \\
\addlinespace
\multirow{3}{*}{Lorenz-63} & selected & 4136 & $0.357\,(0.17)$ & -- & $5.12\,(0.012)$ & -- \\
 & full bank & 4136 & $0.267\,(0.025)$ & $0.75$ & $4.94\,(0.036)$ & $0.97^{*}$ \\
 & no second order & 880 & $0.582\,(0.16)$ & $1.63$ & $5.24\,(0.014)$ & $1.02^{*}$ \\
\addlinespace
\multirow{3}{*}{R\"ossler} & selected & 4136 & $0.00432\,(0.000077)$ & -- & $0.779\,(0.12)$ & -- \\
 & reduced bank & 4136 & $0.0255\,(0.014)$ & $5.90^{*}$ & $0.668\,(0.013)$ & $0.86$ \\
 & no second order & 880 & $0.00586\,(0.0018)$ & $1.36$ & $0.650\,(0.029)$ & $0.83$ \\
\addlinespace
\multirow{3}{*}{Thomas} & selected & 4136 & $0.00238\,(0.00064)$ & -- & $0.417\,(0.0069)$ & -- \\
 & reduced bank & 4136 & $0.00360\,(0.00071)$ & $1.51$ & $0.509\,(0.0074)$ & $1.22^{*}$ \\
 & no second order & 880 & $0.00863\,(0.0026)$ & $3.63^{*}$ & $0.551\,(0.025)$ & $1.32^{*}$ \\
\addlinespace
\multirow{3}{*}{Kuramoto--Sivashinsky} & selected & 20\,800 & $1.06\,(0.15)$ & -- & $1.36\,(0.025)$ & -- \\
 & full bank & 20\,800 & $1.14\,(0.28)$ & $1.08$ & $1.38\,(0.012)$ & $1.01$ \\
 & trig.\ + identity & 20\,800 & $0.877\,(0.47)$ & $0.83$ & $1.29\,(0.014)$ & $0.94^{*}$ \\
\bottomrule
\end{tabular}

\end{table*}

\subsection{Functional inductive bias}
\label{app:inductive}

Table~\ref{tab:ablation} changes one factor at a time in the MixFunn configuration selected for reprojection on six systems.
Every variant and the unchanged reference are retrained with three seeds for $300$ epochs, fewer than in the selection, so these errors are compared only within the table.
Table~\ref{tab:params} gives the parameter counts of the selected MLP and MixFunn dictionaries.
Under reprojection, switching off the second-order neurons increases the test error beyond the seed spread on the double-well, the Van der Pol oscillator and the Thomas attractor, by factors of \ablRPDuffingDWNoSecond, \ablRPVdPNoSecond\ and \ablRPThomasNoSecond, and within the larger spread on Lorenz-63 and R\"ossler.
Switching them off also reduces the number of parameters by a factor of four to five, so this factor mixes functional structure with capacity.
The composition of the bank matters on fewer systems: the reduced bank increases the reprojected error by factors of \ablRPVdPReduced\ on the Van der Pol oscillator and \ablRPRosslerReduced\ on R\"ossler, the two exponential members can be removed without loss on the double-well (\ablRPDuffingDWNoExp), and on Lorenz-63 and Kuramoto--Sivashinsky, whose selected configurations already use the reduced bank, restoring the full bank changes the reprojected error only within the seed spread.
Under matrix power the changes are smaller, at most a factor of \ablMPDuffingDWReduced, within the seed spread on R\"ossler and at the saturated error level on Lorenz-63, so the factors that matter for the reprojected surrogate matter much less for matrix-power prediction.

\begin{table}[htbp]
\caption{Number of parameters of the MLP and MixFunn dictionaries selected for matrix-power prediction (MP) and for reprojection (RP).}
\label{tab:params}
\centering
\footnotesize
\begin{tabular}{lrrrr}
\toprule
 & \multicolumn{2}{c}{MLP} & \multicolumn{2}{c}{MixFunn} \\
\cmidrule(lr){2-3}\cmidrule(lr){4-5}
System & MP & RP & MP & RP \\
\midrule
Duffing single well & 32\,722 & 32\,722 & 2904 & 2904 \\
Duffing double well & 18\,198 & 18\,198 & 2904 & 2904 \\
Van der Pol & 36\,118 & 36\,118 & 2904 & 2904 \\
Lorenz-63 & 32\,822 & 36\,246 & 4136 & 4136 \\
R\"ossler & 18\,262 & 2934 & 4136 & 4136 \\
Thomas & 36\,246 & 36\,246 & 4136 & 4136 \\
Kuramoto--Sivashinsky & 288\,818 & 288\,818 & 20\,800 & 20\,800 \\
\bottomrule
\end{tabular}

\end{table}

\clearpage
\bibliography{references,zenodo,systems}

\clearpage
\onecolumngrid
\begin{center}\large\bfseries Supplementary Material\end{center}\vspace{0.5em}
\makeatletter
\setcounter{section}{0}
\setcounter{table}{0}
\setcounter{figure}{0}
\def\thesection{S\arabic{section}}
\def\thetable{S\arabic{table}}
\def\thefigure{S\arabic{figure}}
\def\@sectioncntformat#1{\csname the#1\endcsname\quad}
\makeatother
\onecolumngrid

This supplementary material gives the validation error of the selected configurations, the generalization results for every hole, transient frame and protocol, the spectra of the double-well and Van der Pol models, and the correlation functions, power spectra and ensemble forecasts of the chaotic attractors under both protocols; equations, figures and tables without the prefix S refer to the main text and its appendices.

\section{Selected Configurations}
\label{sm:selection}

Tables~\ref{tab:selection_lifted_power} and~\ref{tab:selection_relift} give the validation RMSE of the configuration selected for every system and dictionary under the rule of Sec.~\ref{sec:selection}, and Table~\ref{tab:selection_uniform} the selections that change under the uniform rule of App.~\ref{app:details}.

\begin{table}[!htbp]
\centering
\renewcommand{\arraystretch}{1.1}
\setlength{\tabcolsep}{3pt}
\small
\begin{tabular}{lccccc}
\toprule
System & Gaussian & Hermite & TPS & MLP & MixFunn \\
\midrule
Duffing single well & $0.0205\,(0.0011)$ & $0.0527$ & $0.0448\,(0.0018)$ & $\mathbf{0.0174\,(0.0020)}$ & $0.0211\,(0.0027)$ \\
Duffing double well & $0.149\,(0.0033)$ & $0.155$ & $0.175\,(0.00084)$ & $0.140\,(0.020)$ & $\mathbf{0.114\,(0.0057)}$ \\
Van der Pol & $0.314\,(0.0090)$ & $0.346$ & $0.301\,(0.0035)$ & $0.218\,(0.0050)$ & $\mathbf{0.195\,(0.011)}$ \\
Lorenz-63 & $4.99\,(0.013)$ & $5.33$ & $5.02\,(0.012)$ & $\mathbf{4.72\,(0.11)}$ & $4.95\,(0.070)$ \\
R\"ossler & $\mathbf{0.473\,(0.0073)}$ & $0.728$ & $0.704\,(0.0057)$ & $0.543\,(0.026)$ & $0.594\,(0.058)$ \\
Thomas & $0.647\,(0.0067)$ & $0.588$ & $0.671\,(0.0047)$ & $\mathbf{0.328\,(0.0030)}$ & $0.420\,(0.014)$ \\
Kuramoto--Sivashinsky & $1.19\,(0.028)$ & $1.38$ & $\mathbf{1.15\,(0.022)}$ & $1.29\,(0.035)$ & $1.28\,(0.026)$ \\
\bottomrule
\end{tabular}

\caption{Matrix-power validation rollout RMSE of the selected configuration per system and dictionary (mean over 3 seeds, standard deviation in parentheses; Hermite and POD-Hermite are deterministic; for Kuramoto--Sivashinsky the Gaussian, Hermite and TPS columns are the POD-Gaussian, POD-Hermite and POD-TPS dictionaries; --: no eligible configuration). Best per system in bold. Validation data only.}
\label{tab:selection_lifted_power}
\end{table}

\begin{table}[!htbp]
\centering
\renewcommand{\arraystretch}{1.1}
\setlength{\tabcolsep}{3pt}
\small
\begin{tabular}{lccccc}
\toprule
System & Gaussian & Hermite & TPS & MLP & MixFunn \\
\midrule
Duffing single well & $0.00216\,(0.000049)$ & $0.00710$ & $0.0312\,(0.00049)$ & $0.00186\,(0.00021)$ & $\mathbf{0.000830\,(0.00019)}$ \\
Duffing double well & $0.00444\,(0.00082)$ & $0.0143$ & $0.0797\,(0.0029)$ & $0.00245\,(0.00061)$ & $\mathbf{0.000896\,(0.000078)}$ \\
Van der Pol & $0.0277\,(0.0011)$ & $0.0756$ & $0.260\,(0.0078)$ & $0.00402\,(0.0014)$ & $\mathbf{0.00270\,(0.00081)}$ \\
Lorenz-63 & $1.14\,(0.10)$ & $\mathbf{0.0622}$ & $3.22\,(0.11)$ & $0.215\,(0.034)$ & $0.0964\,(0.014)$ \\
R\"ossler & $0.102\,(0.0044)$ & $\mathbf{0.00104}$ & $0.214\,(0.012)$ & $0.0112\,(0.0019)$ & $0.00155\,(0.00040)$ \\
Thomas & $0.229\,(0.0047)$ & -- & $2.11\,(0.0017)$ & $0.00411\,(0.0010)$ & $\mathbf{0.00141\,(0.00023)}$ \\
Kuramoto--Sivashinsky & $1.04\,(0.028)$ & $0.775$ & $1.71\,(0.00038)$ & $\mathbf{0.397\,(0.19)}$ & $0.433\,(0.22)$ \\
\bottomrule
\end{tabular}

\caption{Coordinate-reprojection validation rollout RMSE of the selected configuration per system and dictionary (mean over 3 seeds, standard deviation in parentheses; Hermite and POD-Hermite are deterministic; for Kuramoto--Sivashinsky the Gaussian, Hermite and TPS columns are the POD-Gaussian, POD-Hermite and POD-TPS dictionaries; --: no eligible configuration). Best per system in bold. Validation data only.}
\label{tab:selection_relift}
\end{table}

\begin{table}[!htbp]
\caption{Selections that differ under the uniform rule: validation RMSE of the configuration selected under the protocol-specific rule and under the uniform rule, and their ratio; --: no admissible configuration. For Kuramoto--Sivashinsky, the dictionaries are the POD variants.}
\label{tab:selection_uniform}
\centering
\footnotesize
\begin{tabular}{lllrrr}
\toprule
System & Dictionary & & protocol rule & uniform rule & ratio \\
\midrule
Duffing double well & MLP & RP & $0.00245$ & $0.00339$ & $1.38$ \\
Duffing double well & TPS & MP & $0.175$ & $0.584$ & $3.33$ \\
Duffing double well & TPS & RP & $0.0797$ & $0.620$ & $7.78$ \\
R\"ossler & MLP & MP & $0.543$ & $0.648$ & $1.19$ \\
Thomas & Gaussian & RP & $0.229$ & $0.241$ & $1.05$ \\
Thomas & Hermite & MP & $0.588$ & -- & -- \\
Thomas & TPS & MP & $0.671$ & $1.90$ & $2.84$ \\
Kuramoto--Sivashinsky & POD-TPS & MP & $1.15$ & $1.62$ & $1.41$ \\
Kuramoto--Sivashinsky & POD-Hermite & RP & $0.775$ & $1.79$ & $2.31$ \\
\bottomrule
\end{tabular}

\end{table}

\section{Generalization}
\label{sm:generalization}

Table~\ref{tab:holdouts} defines the holdout regions and the share of the training pairs that each removes.

\begin{table}[!htbp]
\caption{Holdout regions: region in the $(x,v)$ plane, or in the radius $r=\sqrt{x^2+v^2}$, and percentage of the training snapshot pairs removed over the whole generated time span.}
\label{tab:holdouts}
\centering
\footnotesize
\setlength{\tabcolsep}{4pt}
\begin{tabular}{llcc}
\toprule
System & Hole & Region & Pairs removed (\%) \\
\midrule
\multirow{3}{*}{Double well} & Around $x=+1$ & $x\in[0.7,1.3]$, $v\in[-0.3,0.3]$ & $31.6$ \\
 & Around both wells & $x\in[0.7,1.3]$, $v\in[-0.3,0.3]$; $x\in[-1.3,-0.7]$, $v\in[-0.3,0.3]$ & $64.0$ \\
 & Around the saddle & $x\in[-0.3,0.3]$, $v\in[-0.5,0.5]$ & $5.0$ \\
\midrule
\multirow{3}{*}{Single well} & Around the equilibrium & $x\in[-0.15,0.15]$, $v\in[-0.15,0.15]$ & $31.8$ \\
 & Around the equilibrium, larger & $x\in[-0.3,0.3]$, $v\in[-0.3,0.3]$ & $53.7$ \\
 & Shell around the equilibrium & $0.8\leq r\leq1.2$ & $12.6$ \\
\midrule
\multirow{2}{*}{Van der Pol} & Arc of the limit cycle & $x\geq1.3$, $v\in[-1,1]$ & $27.6$ \\
 & Interior of the limit cycle & $r<1.5$ & $4.0$ \\
\bottomrule
\end{tabular}

\end{table}

Tables~\ref{tab:gen_dw}--\ref{tab:gen_vdp} give the generalization results under reprojection and Tables~\ref{tab:gen_lp_dw}--\ref{tab:gen_lp_vdp} under matrix-power prediction, Table~\ref{tab:gen_xneg1} compares the hole around $x=-1$, the mirror image of the one around $x=+1$, with the latter and with the control, and Table~\ref{tab:gen_transient} gives the transient frames, including the three nested double-well frames.

\begin{table}[!htbp]
\caption{Double-well Duffing oscillator under reprojection. Test RMSE, MAE and C-index over the full rollout, and percentage of settled trajectories (mean over seeds, standard deviation in parentheses when there are several). Best per hole in bold.}
\label{tab:gen_dw}
\centering
\footnotesize
\setlength{\tabcolsep}{4pt}
\renewcommand{\arraystretch}{1.05}
\begin{tabular}{llcccc}
\toprule
Hole & Dictionary & RMSE & MAE & C-index & Settled (\%) \\
\midrule
\multirow{5}{*}{No hole} & Hermite & $0.101$ & $0.0280$ & $0.958$ & $99$ \\
 & TPS & $0.217\,(0.040)$ & $0.0801\,(0.0083)$ & $0.907\,(0.0047)$ & $96\,(1.3)$ \\
 & Gaussian & $0.0761\,(0.026)$ & $0.0283\,(0.0066)$ & $0.960\,(0.0089)$ & $99\,(0.38)$ \\
 & MLP & $0.00850\,(0.0024)$ & $0.00283\,(0.00083)$ & $0.996\,(0.0013)$ & $\mathbf{100\,(0.0)}$ \\
 & MixFunn & $\mathbf{0.00460\,(0.0016)}$ & $\mathbf{0.00156\,(0.00065)}$ & $\mathbf{0.998\,(0.00090)}$ & $\mathbf{100\,(0.0)}$ \\
\midrule
\multirow{5}{*}{$x=+1$} & Hermite & $0.0924$ & $0.0254$ & $0.963$ & $99$ \\
 & TPS & $0.311\,(0.0072)$ & $0.115\,(0.0038)$ & $0.874\,(0.0066)$ & $93\,(0.38)$ \\
 & Gaussian & $0.106\,(0.0058)$ & $0.0359\,(0.0015)$ & $0.951\,(0.0021)$ & $99\,(0.0)$ \\
 & MLP & $0.00798\,(0.0023)$ & $0.00299\,(0.00094)$ & $0.996\,(0.0014)$ & $\mathbf{100\,(0.0)}$ \\
 & MixFunn & $\mathbf{0.00473\,(0.0023)}$ & $\mathbf{0.00133\,(0.00040)}$ & $\mathbf{0.998\,(0.00069)}$ & $\mathbf{100\,(0.0)}$ \\
\midrule
\multirow{5}{*}{Both wells} & Hermite & $0.0980$ & $0.0252$ & $0.963$ & $99$ \\
 & TPS & $0.360\,(0.0096)$ & $0.145\,(0.0044)$ & $0.844\,(0.0039)$ & $90\,(0.38)$ \\
 & Gaussian & $0.0564\,(0.025)$ & $0.0194\,(0.0037)$ & $0.974\,(0.0040)$ & $100\,(0.38)$ \\
 & MLP & $0.00905\,(0.0037)$ & $0.00316\,(0.00069)$ & $0.995\,(0.0010)$ & $\mathbf{100\,(0.0)}$ \\
 & MixFunn & $\mathbf{0.00348\,(0.0016)}$ & $\mathbf{0.00125\,(0.00043)}$ & $\mathbf{0.998\,(0.00080)}$ & $\mathbf{100\,(0.0)}$ \\
\midrule
\multirow{5}{*}{Saddle} & Hermite & $0.102$ & $0.0287$ & $0.957$ & $99$ \\
 & TPS & $0.190\,(0.035)$ & $0.0730\,(0.0081)$ & $0.911\,(0.0062)$ & $97\,(1.5)$ \\
 & Gaussian & $0.155\,(0.075)$ & $0.0548\,(0.022)$ & $0.927\,(0.021)$ & $98\,(2.3)$ \\
 & MLP & $\mathbf{0.00761\,(0.0033)}$ & $0.00274\,(0.0011)$ & $0.996\,(0.0018)$ & $\mathbf{100\,(0.0)}$ \\
 & MixFunn & $0.00863\,(0.0018)$ & $\mathbf{0.00226\,(0.00018)}$ & $\mathbf{0.997\,(0.00044)}$ & $\mathbf{100\,(0.0)}$ \\
\bottomrule
\end{tabular}

\end{table}

\begin{table}[!htbp]
\caption{Single-well Duffing oscillator under reprojection. Test RMSE, MAE and C-index over the full rollout, and percentage of settled trajectories (mean over seeds, standard deviation in parentheses when there are several). Best per hole in bold.}
\label{tab:gen_sw}
\centering
\footnotesize
\setlength{\tabcolsep}{4pt}
\renewcommand{\arraystretch}{1.05}
\begin{tabular}{llcccc}
\toprule
Hole & Dictionary & RMSE & MAE & C-index & Settled (\%) \\
\midrule
\multirow{5}{*}{No hole} & Hermite & $0.00558$ & $0.00454$ & $0.993$ & $\mathbf{100}$ \\
 & TPS & $0.0352\,(0.0040)$ & $0.0221\,(0.0035)$ & $0.978\,(0.0051)$ & $\mathbf{100\,(0.0)}$ \\
 & Gaussian & $0.00350\,(0.00059)$ & $0.00228\,(0.00043)$ & $0.998\,(0.00036)$ & $\mathbf{100\,(0.0)}$ \\
 & MLP & $0.000745\,(0.00015)$ & $0.000492\,(0.00015)$ & $0.999\,(0.00018)$ & $\mathbf{100\,(0.0)}$ \\
 & MixFunn & $\mathbf{0.000250\,(0.000099)}$ & $\mathbf{0.000165\,(0.000063)}$ & $\mathbf{1.00\,(0.000074)}$ & $\mathbf{100\,(0.0)}$ \\
\midrule
\multirow{5}{*}{Equilibrium, $\pm0.15$} & Hermite & $0.00581$ & $0.00474$ & $0.993$ & $\mathbf{100}$ \\
 & TPS & $0.0268\,(0.0031)$ & $0.0191\,(0.0024)$ & $0.978\,(0.0028)$ & $\mathbf{100\,(0.0)}$ \\
 & Gaussian & $0.00285\,(0.00013)$ & $0.00184\,(0.000091)$ & $0.998\,(0.000070)$ & $\mathbf{100\,(0.0)}$ \\
 & MLP & $0.000786\,(0.00021)$ & $0.000526\,(0.00016)$ & $0.999\,(0.00021)$ & $\mathbf{100\,(0.0)}$ \\
 & MixFunn & $\mathbf{0.000268\,(0.000076)}$ & $\mathbf{0.000178\,(0.000056)}$ & $\mathbf{1.00\,(0.000094)}$ & $\mathbf{100\,(0.0)}$ \\
\midrule
\multirow{5}{*}{Equilibrium, $\pm0.30$} & Hermite & $0.00674$ & $0.00554$ & $0.991$ & $\mathbf{100}$ \\
 & TPS & $0.0262\,(0.0025)$ & $0.0200\,(0.0024)$ & $0.979\,(0.0049)$ & $\mathbf{100\,(0.0)}$ \\
 & Gaussian & $0.00244\,(0.00021)$ & $0.00160\,(0.00017)$ & $0.999\,(0.00014)$ & $\mathbf{100\,(0.0)}$ \\
 & MLP & $\mathbf{0.00114\,(0.00017)}$ & $0.000799\,(0.00019)$ & $\mathbf{0.999\,(0.00021)}$ & $\mathbf{100\,(0.0)}$ \\
 & MixFunn & $0.00140\,(0.0011)$ & $\mathbf{0.000772\,(0.00049)}$ & $0.998\,(0.0013)$ & $\mathbf{100\,(0.0)}$ \\
\midrule
\multirow{5}{*}{Shell} & Hermite & $0.00502$ & $0.00392$ & $0.995$ & $\mathbf{100}$ \\
 & TPS & $0.0386\,(0.00056)$ & $0.0233\,(0.00077)$ & $0.980\,(0.00088)$ & $\mathbf{100\,(0.0)}$ \\
 & Gaussian & $0.00369\,(0.00016)$ & $0.00266\,(0.00013)$ & $0.998\,(0.00017)$ & $\mathbf{100\,(0.0)}$ \\
 & MLP & $0.00109\,(0.00019)$ & $0.000692\,(0.00014)$ & $0.999\,(0.00018)$ & $\mathbf{100\,(0.0)}$ \\
 & MixFunn & $\mathbf{0.000559\,(0.000059)}$ & $\mathbf{0.000350\,(0.000036)}$ & $\mathbf{1.00\,(0.000036)}$ & $\mathbf{100\,(0.0)}$ \\
\bottomrule
\end{tabular}

\end{table}

\begin{table}[!htbp]
\caption{Van der Pol oscillator under reprojection. Test RMSE, MAE and C-index over the full rollout, and percentage of settled trajectories (mean over seeds, standard deviation in parentheses when there are several). Best per hole in bold.}
\label{tab:gen_vdp}
\centering
\footnotesize
\setlength{\tabcolsep}{4pt}
\renewcommand{\arraystretch}{1.05}
\begin{tabular}{llcccc}
\toprule
Hole & Dictionary & RMSE & MAE & C-index & Settled (\%) \\
\midrule
\multirow{5}{*}{No hole} & Hermite & $0.204$ & $0.0984$ & $0.969$ & $\mathbf{100}$ \\
 & TPS & $0.396\,(0.0018)$ & $0.199\,(0.0012)$ & $0.935\,(0.00036)$ & $\mathbf{100\,(0.0)}$ \\
 & Gaussian & $0.0604\,(0.016)$ & $0.0285\,(0.0041)$ & $0.991\,(0.0014)$ & $\mathbf{100\,(0.0)}$ \\
 & MLP & $0.0100\,(0.0029)$ & $0.00385\,(0.00079)$ & $0.999\,(0.00028)$ & $\mathbf{100\,(0.0)}$ \\
 & MixFunn & $\mathbf{0.00557\,(0.0017)}$ & $\mathbf{0.00216\,(0.00047)}$ & $\mathbf{0.999\,(0.00015)}$ & $\mathbf{100\,(0.0)}$ \\
\midrule
\multirow{5}{*}{Cycle arc} & Hermite & $0.315$ & $0.149$ & $0.952$ & $\mathbf{100}$ \\
 & TPS & $1.16\,(0.036)$ & $0.781\,(0.028)$ & $0.779\,(0.0078)$ & $77\,(1.6)$ \\
 & Gaussian & $43.0\,(19)$ & $15.7\,(6.0)$ & $0.572\,(0.013)$ & $1.9\,(1.0)$ \\
 & MLP & $\mathbf{0.0348\,(0.017)}$ & $\mathbf{0.0223\,(0.012)}$ & $\mathbf{0.994\,(0.0031)}$ & $\mathbf{100\,(0.0)}$ \\
 & MixFunn & $0.320\,(0.11)$ & $0.0954\,(0.038)$ & $0.966\,(0.013)$ & $\mathbf{100\,(0.0)}$ \\
\midrule
\multirow{5}{*}{Interior} & Hermite & $0.219$ & $0.104$ & $0.967$ & $\mathbf{100}$ \\
 & TPS & $0.398\,(0.0039)$ & $0.202\,(0.0027)$ & $0.934\,(0.00083)$ & $\mathbf{100\,(0.0)}$ \\
 & Gaussian & $0.139\,(0.035)$ & $0.0553\,(0.012)$ & $0.982\,(0.0039)$ & $\mathbf{100\,(0.0)}$ \\
 & MLP & $\mathbf{0.0296\,(0.0071)}$ & $\mathbf{0.00737\,(0.0013)}$ & $\mathbf{0.997\,(0.00046)}$ & $\mathbf{100\,(0.0)}$ \\
 & MixFunn & $0.0484\,(0.029)$ & $0.00959\,(0.0044)$ & $0.996\,(0.0016)$ & $\mathbf{100\,(0.0)}$ \\
\bottomrule
\end{tabular}

\end{table}

\begin{table}[!htbp]
\caption{Double-well Duffing oscillator under matrix-power prediction. Test RMSE, MAE and C-index over the full rollout, and percentage of settled trajectories (mean over seeds, standard deviation in parentheses when there are several). Best per hole in bold.}
\label{tab:gen_lp_dw}
\centering
\footnotesize
\setlength{\tabcolsep}{4pt}
\renewcommand{\arraystretch}{1.05}
\begin{tabular}{llcccc}
\toprule
Hole & Dictionary & RMSE & MAE & C-index & Settled (\%) \\
\midrule
\multirow{5}{*}{No hole} & Hermite & $\mathbf{0.379}$ & $0.257$ & $0.750$ & $34$ \\
 & TPS & $0.425\,(0.0011)$ & $0.281\,(0.00023)$ & $0.750\,(0.00084)$ & $36\,(0.75)$ \\
 & Gaussian & $0.394\,(0.011)$ & $0.275\,(0.0080)$ & $0.744\,(0.0026)$ & $27\,(1.4)$ \\
 & MLP & $0.424\,(0.0083)$ & $0.268\,(0.0057)$ & $0.753\,(0.0032)$ & $37\,(0.38)$ \\
 & MixFunn & $0.405\,(0.0058)$ & $\mathbf{0.250\,(0.0012)}$ & $\mathbf{0.761\,(0.00089)}$ & $\mathbf{40\,(0.65)}$ \\
\midrule
\multirow{5}{*}{$x=+1$} & Hermite & $0.421$ & $0.279$ & $0.747$ & $26$ \\
 & TPS & $0.419\,(0.0044)$ & $0.279\,(0.0032)$ & $0.748\,(0.00098)$ & $33\,(2.5)$ \\
 & Gaussian & $0.465\,(0.0035)$ & $0.307\,(0.0022)$ & $0.740\,(0.00048)$ & $26\,(1.4)$ \\
 & MLP & $0.416\,(0.0059)$ & $0.266\,(0.0062)$ & $0.751\,(0.0024)$ & $33\,(3.4)$ \\
 & MixFunn & $\mathbf{0.400\,(0.0089)}$ & $\mathbf{0.246\,(0.0074)}$ & $\mathbf{0.763\,(0.0059)}$ & $\mathbf{41\,(2.0)}$ \\
\midrule
\multirow{5}{*}{Both wells} & Hermite & $0.483$ & $0.313$ & $0.752$ & $18$ \\
 & TPS & $0.410\,(0.0025)$ & $0.271\,(0.0022)$ & $0.750\,(0.0013)$ & $\mathbf{35\,(0.38)}$ \\
 & Gaussian & $0.542\,(0.017)$ & $0.339\,(0.0081)$ & $0.741\,(0.0012)$ & $21\,(1.4)$ \\
 & MLP & $0.413\,(0.0036)$ & $0.267\,(0.0039)$ & $0.747\,(0.0027)$ & $35\,(2.5)$ \\
 & MixFunn & $\mathbf{0.396\,(0.0045)}$ & $\mathbf{0.246\,(0.0027)}$ & $\mathbf{0.762\,(0.0034)}$ & $35\,(3.2)$ \\
\midrule
\multirow{5}{*}{Saddle} & Hermite & $\mathbf{0.370}$ & $\mathbf{0.253}$ & $0.754$ & $35$ \\
 & TPS & $0.438\,(0.0040)$ & $0.284\,(0.0026)$ & $0.753\,(0.0019)$ & $34\,(1.3)$ \\
 & Gaussian & $0.387\,(0.0073)$ & $0.266\,(0.0046)$ & $0.750\,(0.0010)$ & $26\,(0.75)$ \\
 & MLP & $0.434\,(0.0093)$ & $0.274\,(0.0094)$ & $0.752\,(0.0050)$ & $36\,(2.1)$ \\
 & MixFunn & $0.414\,(0.0087)$ & $0.255\,(0.0054)$ & $\mathbf{0.762\,(0.0034)}$ & $\mathbf{38\,(1.0)}$ \\
\bottomrule
\end{tabular}

\end{table}

\begin{table}[!htbp]
\caption{Single-well Duffing oscillator under matrix-power prediction. Test RMSE, MAE and C-index over the full rollout, and percentage of settled trajectories (mean over seeds, standard deviation in parentheses when there are several). Best per hole in bold.}
\label{tab:gen_lp_sw}
\centering
\footnotesize
\setlength{\tabcolsep}{4pt}
\renewcommand{\arraystretch}{1.05}
\begin{tabular}{llcccc}
\toprule
Hole & Dictionary & RMSE & MAE & C-index & Settled (\%) \\
\midrule
\multirow{5}{*}{No hole} & Hermite & $0.0715$ & $0.0577$ & $0.920$ & $\mathbf{100}$ \\
 & TPS & $0.0450\,(0.0037)$ & $0.0311\,(0.0026)$ & $0.965\,(0.0036)$ & $\mathbf{100\,(0.0)}$ \\
 & Gaussian & $0.0194\,(0.0056)$ & $0.0143\,(0.0046)$ & $0.983\,(0.0068)$ & $\mathbf{100\,(0.0)}$ \\
 & MLP & $\mathbf{0.0175\,(0.0020)}$ & $\mathbf{0.0120\,(0.0013)}$ & $\mathbf{0.985\,(0.0017)}$ & $\mathbf{100\,(0.0)}$ \\
 & MixFunn & $0.0302\,(0.0072)$ & $0.0227\,(0.0054)$ & $0.965\,(0.0089)$ & $\mathbf{100\,(0.0)}$ \\
\midrule
\multirow{5}{*}{Equilibrium, $\pm0.15$} & Hermite & $0.0731$ & $0.0591$ & $0.918$ & $\mathbf{100}$ \\
 & TPS & $0.0359\,(0.0010)$ & $0.0248\,(0.0012)$ & $0.973\,(0.0011)$ & $\mathbf{100\,(0.0)}$ \\
 & Gaussian & $0.0185\,(0.0026)$ & $0.0138\,(0.0023)$ & $0.982\,(0.0035)$ & $\mathbf{100\,(0.0)}$ \\
 & MLP & $\mathbf{0.0170\,(0.0020)}$ & $\mathbf{0.0118\,(0.0016)}$ & $\mathbf{0.985\,(0.0019)}$ & $\mathbf{100\,(0.0)}$ \\
 & MixFunn & $0.0197\,(0.0029)$ & $0.0146\,(0.0024)$ & $0.980\,(0.0034)$ & $\mathbf{100\,(0.0)}$ \\
\midrule
\multirow{5}{*}{Equilibrium, $\pm0.30$} & Hermite & $0.0803$ & $0.0650$ & $0.907$ & $\mathbf{100}$ \\
 & TPS & $0.0456\,(0.0028)$ & $0.0356\,(0.0023)$ & $0.953\,(0.0040)$ & $\mathbf{100\,(0.0)}$ \\
 & Gaussian & $0.0243\,(0.0017)$ & $0.0192\,(0.0012)$ & $0.974\,(0.0016)$ & $\mathbf{100\,(0.0)}$ \\
 & MLP & $\mathbf{0.0192\,(0.0030)}$ & $\mathbf{0.0140\,(0.0024)}$ & $\mathbf{0.982\,(0.0038)}$ & $\mathbf{100\,(0.0)}$ \\
 & MixFunn & $0.0225\,(0.0056)$ & $0.0167\,(0.0045)$ & $0.976\,(0.0073)$ & $\mathbf{100\,(0.0)}$ \\
\midrule
\multirow{5}{*}{Shell} & Hermite & $0.0706$ & $0.0555$ & $0.927$ & $\mathbf{100}$ \\
 & TPS & $0.0676\,(0.00029)$ & $0.0502\,(0.00013)$ & $0.928\,(0.00050)$ & $\mathbf{100\,(0.0)}$ \\
 & Gaussian & $0.0352\,(0.0016)$ & $0.0244\,(0.0013)$ & $0.977\,(0.00047)$ & $\mathbf{100\,(0.0)}$ \\
 & MLP & $\mathbf{0.0218\,(0.00066)}$ & $\mathbf{0.0152\,(0.00051)}$ & $\mathbf{0.981\,(0.0024)}$ & $\mathbf{100\,(0.0)}$ \\
 & MixFunn & $0.0280\,(0.0071)$ & $0.0205\,(0.0049)$ & $0.973\,(0.0072)$ & $\mathbf{100\,(0.0)}$ \\
\bottomrule
\end{tabular}

\end{table}

\begin{table}[!htbp]
\caption{Van der Pol oscillator under matrix-power prediction. Test RMSE, MAE and C-index over the full rollout, and percentage of settled trajectories (mean over seeds, standard deviation in parentheses when there are several). Best per hole in bold.}
\label{tab:gen_lp_vdp}
\centering
\footnotesize
\setlength{\tabcolsep}{4pt}
\renewcommand{\arraystretch}{1.05}
\begin{tabular}{llcccc}
\toprule
Hole & Dictionary & RMSE & MAE & C-index & Settled (\%) \\
\midrule
\multirow{5}{*}{No hole} & Hermite & $0.640$ & $0.434$ & $0.882$ & $11$ \\
 & TPS & $0.557\,(0.0040)$ & $0.361\,(0.0018)$ & $0.888\,(0.00069)$ & $\mathbf{26\,(3.3)}$ \\
 & Gaussian & $0.524\,(0.012)$ & $0.356\,(0.0087)$ & $0.893\,(0.0028)$ & $19\,(4.1)$ \\
 & MLP & $0.456\,(0.0087)$ & $0.308\,(0.0076)$ & $0.912\,(0.0022)$ & $15\,(1.0)$ \\
 & MixFunn & $\mathbf{0.438\,(0.044)}$ & $\mathbf{0.294\,(0.032)}$ & $\mathbf{0.915\,(0.0099)}$ & $17\,(5.1)$ \\
\midrule
\multirow{5}{*}{Cycle arc} & Hermite & $1158$ & $206$ & $0.561$ & $0.0$ \\
 & TPS & $1.68\,(0.28)$ & $1.18\,(0.21)$ & $0.698\,(0.049)$ & $3.5\,(0.38)$ \\
 & Gaussian & $0.874\,(0.040)$ & $0.610\,(0.041)$ & $0.820\,(0.010)$ & $0.27\,(0.38)$ \\
 & MLP & $\mathbf{0.486\,(0.016)}$ & $\mathbf{0.339\,(0.0076)}$ & $\mathbf{0.901\,(0.0022)}$ & $\mathbf{14\,(5.2)}$ \\
 & MixFunn & $1.21\,(0.24)$ & $0.594\,(0.13)$ & $0.862\,(0.023)$ & $5.3\,(6.4)$ \\
\midrule
\multirow{5}{*}{Interior} & Hermite & $0.631$ & $0.433$ & $0.881$ & $11$ \\
 & TPS & $0.567\,(0.0031)$ & $0.366\,(0.0015)$ & $0.886\,(0.00052)$ & $\mathbf{33\,(3.1)}$ \\
 & Gaussian & $0.551\,(0.0037)$ & $0.368\,(0.0055)$ & $0.889\,(0.0014)$ & $22\,(1.0)$ \\
 & MLP & $0.458\,(0.0030)$ & $0.302\,(0.0062)$ & $0.912\,(0.00067)$ & $17\,(2.8)$ \\
 & MixFunn & $\mathbf{0.438\,(0.041)}$ & $\mathbf{0.286\,(0.028)}$ & $\mathbf{0.916\,(0.0074)}$ & $23\,(5.2)$ \\
\bottomrule
\end{tabular}

\end{table}

\begin{table}[!htbp]
\caption{Symmetry check, double-well Duffing oscillator: test RMSE over the full rollout without a hole, with the hole around $x=+1$ and with the mirror hole around $x=-1$, for both protocols (mean over seeds, standard deviation in parentheses when there are several).}
\label{tab:gen_xneg1}
\centering
\footnotesize
\setlength{\tabcolsep}{4pt}
\begin{tabular}{llccccc}
\toprule
Protocol & Hole & RMSE (Her.) & RMSE (TPS) & RMSE (Gauss.) & RMSE (MLP) & RMSE (MixFunn) \\
\midrule
Reprojection & No hole & $0.101$ & $0.217\,(0.040)$ & $0.0761\,(0.026)$ & $0.00850\,(0.0024)$ & $0.00460\,(0.0016)$ \\
 & $x=+1$ & $0.0924$ & $0.311\,(0.0072)$ & $0.106\,(0.0058)$ & $0.00798\,(0.0023)$ & $0.00473\,(0.0023)$ \\
 & $x=-1$ & $0.102$ & $0.270\,(0.0071)$ & $0.0992\,(0.0085)$ & $0.0101\,(0.0041)$ & $0.00255\,(0.00091)$ \\
\midrule
Matrix power & No hole & $0.379$ & $0.425\,(0.0011)$ & $0.394\,(0.011)$ & $0.424\,(0.0083)$ & $0.405\,(0.0058)$ \\
 & $x=+1$ & $0.421$ & $0.419\,(0.0044)$ & $0.465\,(0.0035)$ & $0.416\,(0.0059)$ & $0.400\,(0.0089)$ \\
 & $x=-1$ & $0.409$ & $0.417\,(0.0039)$ & $0.441\,(0.0087)$ & $0.430\,(0.013)$ & $0.393\,(0.0031)$ \\
\bottomrule
\end{tabular}

\end{table}

\begin{table}[!htbp]
\caption{Transient out-of-distribution frames, evaluated with the models trained without a hole: settled percentage S and percentage D of trajectories that diverge (means over seeds), test RMSE over the full rollout of the trajectories that stay bounded (median over seeds, since a single diverging seed dominates the mean), and the RMSE of the mean predictor on the same trajectories. The double-well frames I--III are nested in $\max(|x_0|,|v_0|)$; the first three rows are the frames of Tables~\ref{tab:systems} and~\ref{tab:generalization}.}
\label{tab:gen_transient}
\centering
\footnotesize
\resizebox{\linewidth}{!}{
\begin{tabular}{lllrrrrrrrrrrrrrrrr}
\toprule
 & & & \multicolumn{3}{c}{Hermite} & \multicolumn{3}{c}{TPS} & \multicolumn{3}{c}{Gaussian} & \multicolumn{3}{c}{MLP} & \multicolumn{3}{c}{MixFunn} & Mean \\
\cmidrule(lr){4-6}\cmidrule(lr){7-9}\cmidrule(lr){10-12}\cmidrule(lr){13-15}\cmidrule(lr){16-18}
Protocol & System & Frame & S & D & RMSE & S & D & RMSE & S & D & RMSE & S & D & RMSE & S & D & RMSE & predictor \\
\midrule
Matrix power & Single well & $3.5$--$4.5$ & $36$ & $0$ & $11$ & $91$ & $0$ & $2.3$ & $55$ & $0$ & $3.1$ & $38$ & $0$ & $4.5$ & $37$ & $0$ & $7.1$ & $1.8$ \\
 & Van der Pol & $r\in[5.5,6.0]$ & $0$ & $0$ & $29$ & $0$ & $0$ & $2.6$ & $2$ & $0$ & $2.1$ & $2$ & $0$ & $5.3$ & $1$ & $0$ & $9.5$ & $2.1$ \\
 & Double well & $3.5$--$4.5$ & $0$ & $0$ & $399$ & $2$ & $0$ & $2.8$ & $2$ & $0$ & $4.7$ & $3$ & $0$ & $4.9$ & $3$ & $0$ & $11$ & $1.8$ \\
 & Double well, I & $2.5$--$3.0$ & $2$ & $0$ & $10$ & $1$ & $0$ & $1.4$ & $6$ & $0$ & $1.8$ & $7$ & $0$ & $2.1$ & $6$ & $0$ & $3.8$ & $1.0$ \\
 & Double well, II & $3.0$--$3.5$ & $3$ & $0$ & $52$ & $0$ & $0$ & $1.7$ & $6$ & $0$ & $3.1$ & $5$ & $0$ & $2.7$ & $6$ & $0$ & $5.8$ & $1.3$ \\
 & Double well, III & $3.5$--$4.0$ & $0$ & $0$ & $164$ & $1$ & $0$ & $2.5$ & $3$ & $0$ & $4.2$ & $4$ & $0$ & $4.3$ & $3$ & $0$ & $8.8$ & $1.5$ \\
\midrule
Reprojection & Single well & $3.5$--$4.5$ & $38$ & $62$ & $0.79$ & $20$ & $80$ & $0.42$ & $100$ & $0$ & $1.4$ & $100$ & $0$ & $0.73$ & $98$ & $<\!1$ & $1.5$ & $1.8$ \\
 & Van der Pol & $r\in[5.5,6.0]$ & $38$ & $62$ & $1.5$ & $100$ & $0$ & $2.1$ & $67$ & $0$ & $3421$ & $91$ & $0$ & $0.98$ & $91$ & $2$ & $1.4$ & $2.1$ \\
 & Double well & $3.5$--$4.5$ & $36$ & $47$ & $1.3$ & $47$ & $12$ & $1.6$ & $36$ & $0$ & $1.5$ & $42$ & $0$ & $1.4$ & $63$ & $0$ & $1.6$ & $1.8$ \\
 & Double well, I & $2.5$--$3.0$ & $80$ & $0$ & $0.63$ & $50$ & $0$ & $0.93$ & $54$ & $0$ & $0.94$ & $90$ & $0$ & $0.41$ & $87$ & $0$ & $0.44$ & $1.0$ \\
 & Double well, II & $3.0$--$3.5$ & $62$ & $22$ & $0.85$ & $47$ & $0$ & $1.1$ & $41$ & $0$ & $1.2$ & $63$ & $0$ & $0.92$ & $72$ & $0$ & $0.86$ & $1.3$ \\
 & Double well, III & $3.5$--$4.0$ & $47$ & $38$ & $0.95$ & $48$ & $2$ & $1.4$ & $38$ & $0$ & $1.3$ & $51$ & $0$ & $1.2$ & $58$ & $0$ & $1.3$ & $1.5$ \\
\bottomrule
\end{tabular}
}
\end{table}

\FloatBarrier
\section{Spectral Diagnostics}
\label{sm:spectral}

\begin{figure}[!htbp]
\centering
\includegraphics[width=\linewidth]{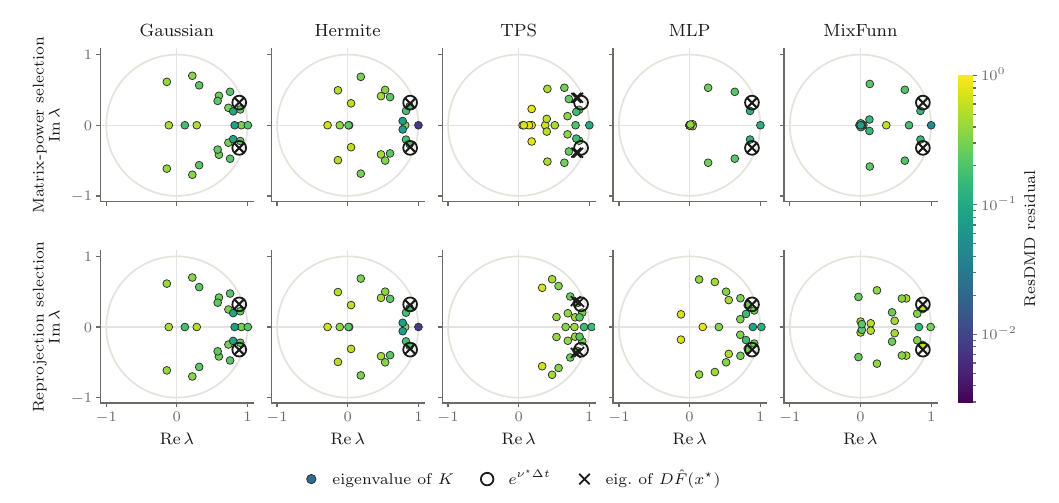}
\caption{Spectra of the selected models of the double-well Duffing oscillator, seed 0 of the configuration selected for each protocol (rows): eigenvalues of $K$ colored by the ResDMD residual of each eigenpair, the principal Koopman eigenvalues $e^{\nu^\star\Delta t}$ of the two stable equilibria (circles) and the eigenvalues of the Jacobian $D\hat{F}$, Eq.~\eqref{eq:surrogate_jacobian}, of the reprojected surrogate at its fixed points near them (crosses), which coincide with the circles when $\hat{F}$ reproduces the linearized flow map.}
\label{fig:spectral_dw}
\end{figure}

\begin{figure}[!htbp]
\centering
\includegraphics[width=\linewidth]{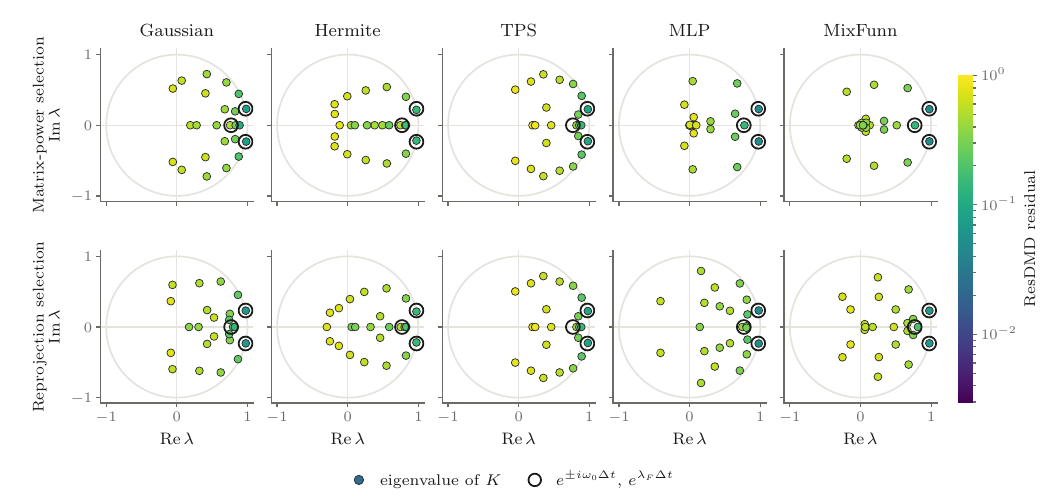}
\caption{Spectra of the selected models of the Van der Pol oscillator, seed 0 of the configuration selected for each protocol (rows): eigenvalues of $K$ colored by the ResDMD residual of each eigenpair, and the principal Koopman eigenvalues $e^{\pm i\omega_0\Delta t}$ and $e^{\lambda_F\Delta t}$ of the limit cycle (circles).}
\label{fig:spectral_vdp}
\end{figure}

Figures~\ref{fig:spectral_dw} and~\ref{fig:spectral_vdp} complement Fig.~\ref{fig:spectra} of Sec.~\ref{sec:res_spectral} for the double-well and Van der Pol oscillators, under both selections.

\section{Correlation Functions, Spectra and Ensembles}
\label{sm:weak}

\begin{figure}[!htbp]
\centering
\includegraphics[width=\linewidth]{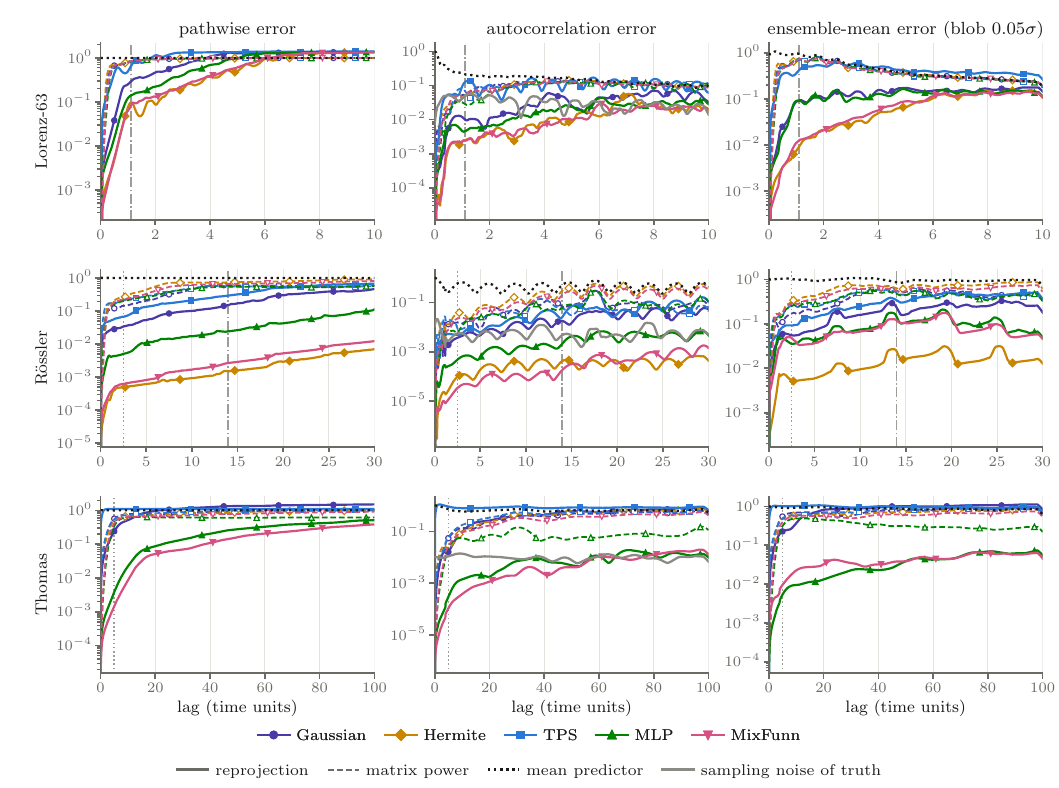}
\caption{Pathwise error $e_k$, Eq.~\eqref{eq:normalized_error} (left), autocorrelation error, the RMS over the state components of $(\hat{C}_f(k)-C_f(k))/C_f(0)$ (middle), and ensemble-mean error for blobs of RMS radius $0.05\sigma$ (right), against the lag, of the configurations selected for each protocol, run under that protocol (solid: reprojection; dashed: matrix power), mean over seeds; dotted: mean predictor; gray: sampling noise of the true autocorrelation; vertical lines: selection horizon and one Lyapunov time.}
\label{fig:weak_vs_strong}
\end{figure}

We ran the models of Lorenz-63, R\"ossler and Thomas selected for each protocol (Sec.~\ref{sec:selection}) under that protocol from 5125 test states per system, over lags of 10, 30 and 100 time units (well beyond the selection horizon). We compared with the truth the autocorrelation $C_f(k)=\langle f(x_k)f(x_0)\rangle-\langle f\rangle^{2}$ of each state component, the power spectrum computed from it, and the mean of 100-member ensembles drawn around 30 test states (Gaussian blobs of RMS radius $0.05\sigma$ in Fig.~\ref{fig:weak_vs_strong} and $0.2\sigma$ in Table~\ref{tab:weak_ratios}).
For every dictionary, the matrix-power pathwise error at mid lags approaches the mean predictor on Lorenz-63 and reaches half of it or more on R\"ossler and Thomas, as Sec.~\ref{sec:res_failures} predicts for any fixed finite-dimensional subspace. Its autocorrelation error at the same lags stays clearly below the mean predictor's on Lorenz-63 and R\"ossler; at long lags on Lorenz-63 it approaches the mean predictor because the models damp the oscillation of $z$, and the matrix-power ensemble means (which average matrix-power forecasts) gain little over single forecasts.
The best reprojection models (Hermite, MLP or MixFunn) are more accurate than every matrix-power model on each of these quantities and reach the sampling noise of the true autocorrelation, whereas TPS on Lorenz-63 and Gaussian and TPS on Thomas are not consistently better under reprojection than under matrix power.
Thomas does not decorrelate on this window ($C_f(k)/C_f(0)\approx0.65$ over 100 time units for each component), so the mixing argument of Sec.~\ref{sec:res_failures} does not apply to it.

\begin{table}[!htbp]
\caption{Error relative to the mean predictor of the configurations selected for each protocol, run under that protocol, mean over seeds: pathwise and autocorrelation error at mid lags (Lorenz-63 2.2--5, R\"ossler 5--15, Thomas 10--50 time units), autocorrelation error at long lags (the second half of the lag range), ensemble-mean error (blobs of $0.2\sigma$) at mid lags, and the total-variation distance between the normalized power spectra computed from the predicted and the true autocorrelation (not a ratio). Hermite has no configuration selected for reprojection on Thomas.}
\label{tab:weak_ratios}
\centering
\resizebox{\linewidth}{!}{
\begin{tabular}{llrrrrrrrrrr}
\toprule
 & & \multicolumn{2}{c}{pathwise, mid} & \multicolumn{2}{c}{autocorrelation, mid} & \multicolumn{2}{c}{autocorrelation, long} & \multicolumn{2}{c}{ensemble mean, mid} & \multicolumn{2}{c}{spectrum} \\
\cmidrule(lr){3-4}\cmidrule(lr){5-6}\cmidrule(lr){7-8}\cmidrule(lr){9-10}\cmidrule(lr){11-12}
System & Dictionary & MP & RP & MP & RP & MP & RP & MP & RP & MP & RP \\
\midrule
\multirow{6}{*}{Lorenz-63} & Gaussian & $0.973$ & $0.950$ & $0.676$ & $0.190$ & $0.944$ & $0.421$ & $0.816$ & $0.321$ & $0.127$ & $0.0559$ \\
 & TPS & $0.969$ & $1.31$ & $0.629$ & $0.602$ & $0.913$ & $1.01$ & $0.767$ & $0.815$ & $0.143$ & $0.137$ \\
 & Hermite & $0.971$ & $0.323$ & $0.674$ & $0.0394$ & $0.931$ & $0.222$ & $0.770$ & $0.217$ & $0.119$ & $0.0186$ \\
 & MLP & $0.970$ & $0.621$ & $0.626$ & $0.0959$ & $0.903$ & $0.273$ & $0.787$ & $0.353$ & $0.105$ & $0.0339$ \\
 & MixFunn & $0.969$ & $0.360$ & $0.644$ & $0.0379$ & $0.897$ & $0.187$ & $0.747$ & $0.212$ & $0.138$ & $0.0194$ \\
 & sampling noise & \multicolumn{2}{c}{--} & \multicolumn{2}{c}{$0.189$} & \multicolumn{2}{c}{$0.222$} & \multicolumn{2}{c}{--} & \multicolumn{2}{c}{--} \\
\addlinespace
\multirow{6}{*}{R\"ossler} & Gaussian & $0.464$ & $0.110$ & $0.152$ & $0.0279$ & $0.240$ & $0.0833$ & $0.550$ & $0.237$ & $0.109$ & $0.0230$ \\
 & TPS & $0.480$ & $0.224$ & $0.148$ & $0.0612$ & $0.200$ & $0.166$ & $0.466$ & $0.309$ & $0.104$ & $0.0400$ \\
 & Hermite & $0.699$ & $0.00105$ & $0.405$ & $0.000718$ & $0.770$ & $0.000872$ & $0.687$ & $0.0245$ & $0.197$ & $0.000305$ \\
 & MLP & $0.456$ & $0.0186$ & $0.112$ & $0.00402$ & $0.248$ & $0.0109$ & $0.556$ & $0.220$ & $0.0960$ & $0.00275$ \\
 & MixFunn & $0.588$ & $0.00184$ & $0.284$ & $0.000289$ & $0.608$ & $0.00180$ & $0.817$ & $0.131$ & $0.157$ & $0.000289$ \\
 & sampling noise & \multicolumn{2}{c}{--} & \multicolumn{2}{c}{$0.0142$} & \multicolumn{2}{c}{$0.0135$} & \multicolumn{2}{c}{--} & \multicolumn{2}{c}{--} \\
\addlinespace
\multirow{6}{*}{Thomas} & Gaussian & $0.825$ & $1.10$ & $0.537$ & $0.616$ & $0.824$ & $1.06$ & $0.748$ & $0.874$ & $0.238$ & $0.278$ \\
 & TPS & $0.887$ & $1.09$ & $0.689$ & $1.30$ & $0.881$ & $1.30$ & $0.819$ & $1.13$ & $0.309$ & $1.09$ \\
 & Hermite & $0.786$ & -- & $0.587$ & -- & $0.979$ & -- & $0.737$ & -- & $0.249$ & -- \\
 & MLP & $0.615$ & $0.162$ & $0.124$ & $0.00935$ & $0.129$ & $0.0201$ & $0.580$ & $0.0785$ & $0.0806$ & $0.00676$ \\
 & MixFunn & $0.706$ & $0.0872$ & $0.396$ & $0.00423$ & $0.682$ & $0.0202$ & $0.675$ & $0.233$ & $0.176$ & $0.00363$ \\
 & sampling noise & \multicolumn{2}{c}{--} & \multicolumn{2}{c}{$0.0154$} & \multicolumn{2}{c}{$0.0153$} & \multicolumn{2}{c}{--} & \multicolumn{2}{c}{--} \\
\bottomrule
\end{tabular}
}
\end{table}

\end{document}